\documentclass[a4paper,11pt]{article}
\usepackage{jheppub} 

\usepackage[english]{babel}

\usepackage{amsmath}
\usepackage{graphicx}

\usepackage{amssymb}
\usepackage{amsthm}
\usepackage{braket}
\usepackage{tikz, pgfplots}
\usetikzlibrary{decorations, positioning, snakes}
\usetikzlibrary{shapes.geometric}

\usepackage{setspace}

\pgfdeclaredecoration{complete sines}{initial}
{
    \state{initial}[
        width=+0pt,
        next state=sine,
        persistent precomputation={\pgfmathsetmacro\matchinglength{
            \pgfdecoratedinputsegmentlength / int(\pgfdecoratedinputsegmentlength/\pgfdecorationsegmentlength)}
            \setlength{\pgfdecorationsegmentlength}{\matchinglength pt}
        }] {}
    \state{sine}[width=\pgfdecorationsegmentlength]{
        \pgfpathsine{\pgfpoint{0.25\pgfdecorationsegmentlength}{0.5\pgfdecorationsegmentamplitude}}
        \pgfpathcosine{\pgfpoint{0.25\pgfdecorationsegmentlength}{-0.5\pgfdecorationsegmentamplitude}}
        \pgfpathsine{\pgfpoint{0.25\pgfdecorationsegmentlength}{-0.5\pgfdecorationsegmentamplitude}}
        \pgfpathcosine{\pgfpoint{0.25\pgfdecorationsegmentlength}{0.5\pgfdecorationsegmentamplitude}}
}
    \state{final}{}
}

\title{Berends--Giele currents of self-dual Yang--Mills and gravity in AdS$_4$}
\author{Chanon Hasuwannakit}
\author[1]{and Kirill Krasnov\note{Corresponding author.}}
\affiliation{School of Mathematical Sciences, University of Nottingham, NG7 2RD, UK}
\emailAdd{chanon.hasuwannakit@nottingham.ac.uk}

\emailAdd{kirill.krasnov@nottingham.ac.uk}

\abstract{
In flat space, the tree-level Berends--Giele currents of self-dual Yang--Mills theory and self-dual gravity are known in closed form at all multiplicities: a Parke--Taylor-type formula and a sum over spanning trees, respectively. We obtain their counterparts in Euclidean AdS$_4$. In the Poincar\'e patch and in a holomorphic, light-cone type gauge, both theories reduce to a scalar with a cubic vertex. The mechanism that makes the flat-space recursions solvable continues to work: at each step, the vertex produces a numerator proportional to the $\Box$ of the current, by the same flat-space identity, which cancels the final propagator. In AdS$_4$, propagation also produces ``merged'' terms coming from the boundary, in which a group of particles behaves as a single on-shell particle with the total boundary momentum. For Yang--Mills theory, the current is a sum of Parke--Taylor-type chains in which the merged groups enter as single particles, with coefficients given by sums over planar rooted trees. In gravity, the explicit dependence of the vertex on the radial coordinate is handled by commuting first-order differential operators in the spinor variables, which replace the square brackets on the edges of the flat-space spanning trees and commute with the propagator, so that the same cancellation operates. We also obtain the boundary correlators with one negative-helicity particle at all multiplicities, and discuss their relation to the recently found single-minus amplitudes.
}

\pgfplotsset{compat=1.18}
\begin{document}

\maketitle

\flushbottom

\section{Introduction}\label{sec:Intro}

Self-dual Yang--Mills theory (SDYM) and self-dual gravity (SDGR) are the best-known examples of integrable field theories in four dimensions. Ward showed that solutions of the self-dual Yang--Mills equations correspond to holomorphic vector bundles over twistor space \cite{Ward:1977ta}, and Belavin and Zakharov wrote the same equations as the compatibility condition of a Lax pair \cite{Belavin:1978pv}. In gravity, Penrose's non-linear graviton construction identifies self-dual Einstein metrics with deformations of the complex structure of twistor space \cite{Penrose}, while Pleba\'nski reduced the self-dual Einstein equations to a single scalar equation, the second heavenly equation \cite{Plebanski:1975wn}. In light-cone gauge both theories become theories of one scalar field with a single cubic vertex \cite{Chalmers:1996rq,Plebanski:1975wn}, a form that also makes the kinematic algebra underlying colour-kinematics duality manifest \cite{Monteiro:2011pc}.

In flat space, integrability has a well-understood perturbative counterpart, namely solvability. We first recall the relevant flat-space facts: the tree-level amplitudes of the self-dual theories vanish beyond three points. This can be derived using the technology of Berends--Giele (BG) currents, the sums of tree diagrams with one off-shell leg. For Yang--Mills theory, Berends and Giele obtained the current with all external gluons of positive helicity explicitly \cite{Berends:1987me}. This all positive helicity current already exhibits most of the non-trivial features of the Parke--Taylor formula for MHV amplitudes \cite{Parke:1986gb}. This solution for the all plus helicity BG current was later recognised as the perturbiner, the generating solution, of self-dual Yang--Mills theory \cite{Bardeen:1995gk,Cangemi:1996rx,Rosly:1996vr}. Its most striking feature is the absence of any multi-particle propagator poles: the denominator of every internal propagator cancels against the numerators produced by the vertices. In gravity the corresponding all-plus current is again free of multi-particle poles, and is given by a sum over spanning trees of the complete graph on the external particles \cite{Krasnov:2016emc,Krasnov:2013wsa,Delfino:2014xea}. This is closely related to the tree formula for MHV graviton amplitudes \cite{Nguyen:2009jk}. Berends and Giele also solved the recursion for the current with all but one external gluon of positive helicity. This current turns out to be proportional to the all-plus one, and its on-shell limit yields the Parke--Taylor formula for MHV amplitudes \cite{Parke:1986gb,Berends:1987me}. The analogous programme for gravity was carried out in \cite{Hasuwannakit:2025gmv}. There the all-but-one-plus graviton current was found in closed form, again as a sum over spanning trees, which gives a direct derivation of the MHV graviton amplitude from the gravitational Feynman rules. For other derivations and representations of this amplitude see \cite{Hodges:2012ym,Miller:2024oza,guevara2025generatinghodgesgravitonmhv}.

Integrability of the self-dual sector, however, does not rely on flatness. Yang--Mills theory is conformally invariant, and the non-linear graviton construction extends to self-dual Einstein metrics with a cosmological constant \cite{Penrose}. Twistor descriptions of gravity with a cosmological constant, including twistor actions and tree-level formulae, have also been developed \cite{AdamoMason:2013,Adamo:2015}. It is therefore natural to expect that the perturbative solvability described above survives in four-dimensional (anti-)de Sitter space. There the natural observables are boundary correlators in AdS, or coefficients of the late-time wavefunction in de Sitter space, which are related to each other by analytic continuation \cite{MaldacenaPimentel:2011,ArkaniHamed:2015cc,ArkaniHamed:2017cp,ArkaniHamed:2018boot,Baumann:2020spin}. This expectation is the motivation of the present paper, and we show that it is borne out. Working in the Poincar\'e patch of Euclidean AdS$_4$, we obtain closed-form expressions for the BG currents of both SDYM and SDGR at arbitrary multiplicity, together with their corresponding boundary correlators.

Our work builds on a number of recent developments. Light-cone actions for the self-dual theories in AdS$_4$ and their boundary correlators were studied in \cite{Lipstein:2023pih,Chowdhury:2024dcy}, and the scalar parametrisation of self-dual gravity with a cosmological constant, a version of Pleba\'nski's second heavenly equation, was derived from the pure connection formalism in \cite{Krasnov:2024qkh}. There the vertex of self-dual gravity was identified as a Poisson bracket dressed by the conformal factor, making a double-copy relation to self-dual Yang--Mills manifest \cite{Lipstein:2023pih}. All-order self-dual correlators have also been studied using symmetries \cite{ChowdhuryNagy:2026}, and colour-kinematics duality in AdS$_4$ more broadly in \cite{Farrow:2018yni,Armstrong:2020woi}. The most immediate predecessor of the present paper is the work of Gomez, Lipinski Jusinskas, Lipstein and Lopez-Arcos \cite{Gomez:2026sd}, whose motivation is very similar to ours. Building on an amplitude expansion of gluon correlators in AdS$_4$ \cite{Gomez:2026amp}, they set up the BG recursion for the scalar theories that encode SDYM and SDGR in AdS$_4$. They showed that the correlators organise into flat-space-like amplitudes depending on ``merged'' external data, and evaluated the recursion explicitly at low multiplicity. For gravity they proposed an all-multiplicity expression in terms of operators involving derivatives with respect to energies, whose ordering must be tracked because they do not commute. The recursion relations of \cite{Gomez:2026sd} are precisely the ones that we solve here.

Let us now describe our results in more detail. We work in the Poincar\'e patch of EAdS$_4$, $ds^2=(dz^2+d\Vec x^2)/z^2$, in which the background enters every formula only through the radial coordinate $z$ and a constant bispinor $\Upsilon_{AA'}=-\partial_{AA'}z$, minus the unit normal to the boundary. After a rescaling of the fields by powers of the conformal factor, the kinetic terms of both self-dual theories become the flat-space ones on the half-space $z>0$. We fix the gauge by requiring that the connection be aligned with a fixed reference spinor $q$, which we call the holomorphic gauge since it sets to zero the $(0,1)$-part of the connection with respect to the complex structure defined by $q$. This is a covariant version of light-cone gauge. In Yang--Mills theory the connection then takes the form $A_{MM'}=q_M\partial_{M'}\phi$, with $\partial_{M'}:=q^M\partial_{MM'}$, and in gravity the connection perturbation takes the form $a_{ABCA'}=q_Aq_Bq_C\partial_{A'}\phi$. Both theories reduce to a scalar $\phi$ and a Lagrange multiplier $\psi$ with the actions
\begin{equation}\label{intro:actions}
    S_{SDYM}=\int\psi\big(\Box\phi+\{\phi,\phi\}\big),\qquad S_{SDGR}=\int\psi\Big(\Box\phi+\frac{\Omega}{2}V[\phi,\phi]\Big),
\end{equation}
where $\{f,g\}=\partial_{M'}f\,\partial^{M'}g$ is the Poisson bracket of the kinematic algebra and $\Omega=1/z$ is the conformal factor. The gravitational vertex is the same Poisson bracket, dressed by powers of the conformal factor,
\begin{equation}\label{intro:GR-vertex}
    V[\phi,\phi]=\Omega^{-6}\,\big\{\Omega^2\,\partial_{M'}\phi,\;\Omega^2\,\partial^{M'}\phi\big\}.
\end{equation}
Since $\partial_{M'}\Omega=\Omega^2\,\Upsilon_{M'}$, with $\Upsilon_{M'}:=q^M\Upsilon_{MM'}$, expanding the bracket gives the vertex of Pleba\'nski's second heavenly equation, $\Omega^{-2}\,\partial_{M'}\partial_{N'}\phi\;\partial^{M'}\partial^{N'}\phi$, corrected by terms linear in $\Upsilon$; the term quadratic in $\Upsilon$ vanishes because $\Upsilon_{M'}\Upsilon^{M'}=0$. In flat space, $\Omega=1$, \eqref{intro:GR-vertex} reduces to the familiar Poisson bracket of $\partial_{M'}\phi$ with $\partial^{M'}\phi$, which makes the double-copy relation with the Yang--Mills vertex $\{\phi,\phi\}$ manifest \cite{Monteiro:2011pc,Lipstein:2023pih}. The Yang--Mills action is the flat-space one as a consequence of conformal invariance, while the gravitational action depends explicitly on $z$ through the factors of $\Omega$.

The external states are plane waves that decay into the bulk, $\mathcal E_i=e^{i\Vec k_i\cdot\Vec x-k_iz}$, where $k_i=|\Vec k_i|$ is the energy. Since momentum is not conserved in the radial direction, a product of plane waves carries the total boundary momentum $\sum_i\Vec k_i$, but decays with the sum of the energies $\sum_ik_i$, which is larger than the energy of an on-shell particle with this momentum. We denote by $k_{1,2,\dots}=k_1+k_2+\dots$ such \emph{unmerged} energies, and by $k_{12\dots}=|\Vec k_1+\Vec k_2+\dots|$ the \emph{merged} energy of the corresponding on-shell particle. This comes with its own spinors $|12\dots\rangle$, $|12\dots]$. The propagator $G_f$ that we use is the general one compatible with regularity in the bulk, with a boundary condition on $\phi$ parametrised by a function $f(\Vec k)$ of the boundary momentum, so that $f=-1$ is the Dirichlet condition. Its essential property is that, when it acts on an unmerged plane wave $\mathcal E_{P_1,\dots,P_N}$ built from groups of particles $P_1,\dots,P_N$, it produces, besides the flat-space term, a plane wave with the merged energy of all the particles involved:
\begin{equation}\label{intro:prop-action}
    -\Box_{P_1,\dots,P_N}\int_0^\infty dz'\,G_f(z,z')\,\mathcal E_{P_1,\dots,P_N}(z')=\mathcal E_{P_1,\dots,P_N}+w_f\,\mathcal E_{P},
\end{equation}
with the merging weight
\begin{equation}
    w_f=-\frac{(1+f)\,k_{P_1,\dots,P_N}+(1-f)\,k_P}{2k_P},
\end{equation}
where $P$ is the union of the groups and $\Box_{P_1,\dots,P_N}=k_{P_1,\dots,P_N}^2-k_P^2$ is the flat-space $\Box$ of the unmerged plane wave. We call the second term \emph{merging}: after propagation, the group $P$ behaves in part as a single on-shell particle. The merging weight $w_f$ is the only place where the boundary condition enters, and for the Dirichlet condition it is simply $w_{-1}=-1$.

\paragraph{Yang--Mills theory.} In flat space, the solvability of the all-plus recursion rests on a cancellation: the numerator produced by the vertices is always proportional to the $\Box$ of the current, which cancels the final propagator. In EAdS$_4$ this mechanism survives. The factor $-\Box_{P_1,\dots,P_N}$ on the left-hand side of \eqref{intro:prop-action} is not put there by hand. The vertex always produces a source $-\Box_{P_1,\dots,P_N}\,\mathcal E_{P_1,\dots,P_N}$, where $\Box_{P_1,\dots,P_N}$ is the flat-space $\Box$ of the plane wave on which the propagator then acts. This follows from the same identity as in flat space; see Section~\ref{sec:YM-general}. The propagator therefore always acts on a source of exactly the form shown in \eqref{intro:prop-action}, and the result contains no inverse power of $\Box$. Hence the final propagator is cancelled, as in flat space, and only the merged term with its weight $w_f$ is new. 

We show that the BG currents are sums over the \emph{splits} of the colour-ordered word $W$ into consecutive groups, each group being a single particle or a merged group:
\begin{equation}\label{intro:YM-current}
    \phi_W=\prod_{i\in W}\hat\Phi(i)\sum_{\text{splits }(P_1,\dots,P_N)}\chi(P_1,\dots,P_N)\prod_{j=1}^NS(P_j)\;\mathcal E_{P_1,\dots,P_N},
\end{equation}
with the chain
\begin{equation}
    \chi(P_1,\dots,P_N)=\prod_{i=1}^{N-1}Q^{-1}_{P_i,P_{i+1}},\qquad Q_{P_i,P_j}=\frac{\braket{P_iP_j}}{\braket{qP_i}\braket{P_jq}},
\end{equation}
and the normalisations $\hat\Phi(i)=1/(\braket{qi}\braket{iq})$ of the external states. The product in \eqref{intro:YM-current} runs over the individual particles $i$ in $W$, not over the groups: the same overall factor $\prod_{i\in W}\hat\Phi(i)$ multiplies every term, whatever the split, and the merged groups enter only through the chain $\chi$, with their own spinors, and through their coefficients $S(P_j)$. Thus the whole current is the product of the external normalisations and an expression built from the factors $Q^{-1}$ alone. For the split into single particles, $\chi(1,\dots,n)\prod_i\hat\Phi(i)=1/(\braket{q1}\braket{12}\cdots\braket{nq})$ is the Parke--Taylor-type factor, and this term is the flat-space current. In the other terms, the merged groups enter the chain exactly like single particles, with their own spinors $|P\rangle$, and each merged group carries a coefficient $S(P)$, with $S(i)=1$. The fully merged term of each current, $\prod_i\hat\Phi(i)\,S(W)\,\mathcal E_W$, is the only new datum at each multiplicity, and its coefficient is determined by the recursion
\begin{equation}\label{intro:YM-a}
    S(W)=\sum_{\substack{\text{splits }(P_1,\dots,P_N)\\ N\ge2}}w_f(P_1,\dots,P_N)\,\chi(P_1,\dots,P_N)\prod_{j=1}^NS(P_j).
\end{equation}
This recursion can be solved explicitly:
\begin{equation}\label{intro:S-trees}
    S(P)=\sum_{T\in\mathcal T(P)}\ \prod_{v\in T_{\rm int}}w_f(v_1,\dots,v_m)\,\chi(v_1,\dots,v_m).
\end{equation}
Here $\mathcal T(P)$ is the set of planar rooted trees whose leaves are the particles of $P$ in their colour order and whose internal vertices have at least two children each, and $T_{\rm int}$ denotes the set of internal vertices of $T$; equivalently, these are the nested bracketings of the word $P$ into consecutive groups, such as $((1,2),3)$ or $(1,(2,3))$. Each internal vertex $v$ stands for the consecutive group of leaves below it, and its children $v_1,\dots,v_m$ form a split of this group. The factor $w_f(v_1,\dots,v_m)\,\chi(v_1,\dots,v_m)$ is the amplitude for the groups $v_1,\dots,v_m$ to merge into a single gluon $v$: the chain of the children, as in the unmerged terms, times the merging weight. A tree is thus a history of successive merging events, ending with the merging of all of $P$ at the root, and $S(P)$ is the sum over all such histories. Each term is a product of factors $Q^{-1}$, built from the spinors of the particles and of the intermediate merged groups, and of merging weights, through which alone the boundary condition enters. For example, $S(12)=w_f(1,2)\,\chi(1,2)$, while for three particles there are three trees, $(1,2,3)$, $((1,2),3)$ and $(1,(2,3))$, and
\begin{align}
    S(123)=w_f(1,2,3)\,\chi(1,2,3)&+w_f(12,3)\,\chi(12,3)\,w_f(1,2)\,\chi(1,2)\nonumber\\
    &+w_f(1,23)\,\chi(1,23)\,w_f(2,3)\,\chi(2,3).
\end{align}
For the Dirichlet condition all the weights are $-1$, and $S(P)$ is a signed sum of products of factors $Q^{-1}$ alone. The numbers of trees are the little Schr\"oder numbers, $1,1,3,11,45,197$ for $n=1,\dots,6$; see Section~\ref{sec:YM-general} for the proof and further examples, and \eqref{eq:YM-3current} for the 3-current. The proof that \eqref{intro:YM-current} solves the field equations uses only the flat-space identity of Berends and Giele and the property \eqref{intro:prop-action}. 

The boundary correlators with $n$ positive-helicity gluons and one negative-helicity gluon $0$ follow by the AdS analogue of LSZ reduction, and the $\Box$ cancellation operates once more:
\begin{equation}\label{intro:YM-correlator}
    \mathcal A_{0;1\dots n}=\braket{q0}^2\prod_{i=1}^n\hat\Phi(i)\sum_{\substack{\text{splits }(P_1,\dots,P_N)\\ N\ge2}}\frac{\Box_{P_1,\dots,P_N}}{k_{0,P_1,\dots,P_N}}\,\chi(P_1,\dots,P_N)\prod_{j=1}^NS(P_j),
\end{equation}
where $k_0=k_{1\dots n}$. The denominator $k_{0,P_1,\dots,P_N}=k_0+k_{P_1,\dots,P_N}$ is the total energy of each term, which comes from the integral over $z$. For the split into single particles it is the total energy $E_T=k_{0,1,\dots,n}$, and the residue at $E_T=0$ gives the flat-space limit. Since $\Box_{P_1,\dots,P_N}=(k_{P_1,\dots,P_N}-k_0)(k_{P_1,\dots,P_N}+k_0)$, each term can also be written as $(k_{P_1,\dots,P_N}-k_0)\,\chi(P_1,\dots,P_N)\prod_jS(P_j)$, so that the correlator has the same form as the recursion \eqref{intro:YM-a}, with the merging weight replaced by $k_{P_1,\dots,P_N}-k_0$. In contrast to flat space, these correlators do not vanish. Their flat-space limit vanishes for generic momenta, but not on the half-collinear locus where the recently found single-minus amplitudes are supported \cite{Guevara:2026gluon,Heuveline:2026sdym}. We come back to this point in the Discussion section. Also unlike in flat space, the correlators depend on the reference spinor $q$, because the boundary condition is imposed on the scalar $\phi$ of the holomorphic gauge, which is not gauge invariant. This is discussed in Section~\ref{sec:Discussion} as well. 

\paragraph{Gravity.} The new difficulty in gravity is the explicit factor of $z$ in the vertex, which leads to currents with polynomials in $z$ multiplying the plane waves. The key new ingredient that allows us to deal with them is the \emph{edge operator}
\begin{equation}\label{intro:edge}
    D_{i,j}=\Upsilon_{AA'}\bar j^{A'}\frac{\partial}{\partial i_A}-\Upsilon_{AA'}\bar i^{A'}\frac{\partial}{\partial j_A},\qquad D_{i,j}\,\mathcal E_{\dots,i,\dots,j,\dots}=-z\,[ij]\,\mathcal E_{\dots,i,\dots,j,\dots},
\end{equation}
a first-order differential operator in the unprimed spinors of two particles. It changes their momenta only in the radial direction, so it preserves the boundary momentum and changes only the energies. It acting on a plane wave produces a factor of $z$ together with the square bracket $[ij]$, which appears on the edges of the flat-space spanning-tree formula. Since it acts only on kinematic data, it commutes with all operations in spacetime, in particular with the integral over $z$, and different edge operators commute with one another. The edge operator can be motivated by twistor theory, and a closely related operator appears in the operator-valued Hodges matrix of Adamo and Mason for MHV graviton amplitudes with a cosmological constant \cite{AdamoMason:2013}. The key observation is that the gravitational vertex, with its factor of $z$, can be written as a sum of edge operators acting on $z$-independent expressions. As a result, the gravitational currents are
\begin{equation}\label{intro:GR-current}
    \phi_W=\sum_{\text{splits }(P_1,\dots,P_N)}\ \sum_{T}\ D_T\bigg[W_T\prod_{i=1}^N\frac{1}{\braket{qP_i}^4}\;\mathcal E_{P_1,\dots,P_N}\bigg]\prod_{i=1}^Na(P_i),
\end{equation}
with the edge factors
\begin{equation}
    W_T=\prod_{\langle m,n\rangle\in T}\frac{\braket{qP_m}^2\braket{P_nq}^2}{\braket{P_mP_n}},
\end{equation}
where the splits are now unordered partitions of the set $W$, the second sum is over the spanning trees $T$ on the groups of the split, and $D_T$ is the product of the edge operators of the edges of $T$. The edge factors $W_T$ are those of the flat-space spanning-tree formula, and in flat space the edge operators would be replaced by the square brackets. The edge operators act on everything inside the square brackets, generating the powers of $z$ from the plane wave, while the coefficients $a(P_i)$ of the merged groups multiply the result. Here, because the edge operators act on the normalisations $1/\braket{qP_i}^4$ of the groups, it is convenient to normalise a merged group by the single-particle normalisation of its total momentum, so that $a(P)$ is its amplitude relative to that of a single external graviton with the same momentum, with $a(i)=1$. These relative amplitudes are determined by a recursion analogous to \eqref{intro:YM-a},
\begin{equation}\label{intro:GR-a}
    a(W)=\braket{qW}^4\sum_{\substack{\text{splits }(P_1,\dots,P_N)\\ N\ge2}}\ \sum_{T}\ D_T\bigg[W_T\prod_{i=1}^N\frac{1}{\braket{qP_i}^4}\;w_f(P_1,\dots,P_N)\bigg]\prod_{i=1}^Na(P_i),
\end{equation}
which can be solved explicitly as a sum over nested partitions; see \eqref{eq:GR-a-trees} in Section~\ref{sec:GR-general}. The relative amplitude of a merged pair is given explicitly in \eqref{eq:GR-a12}, and the 3-current, with $a(123)$ written out explicitly, in \eqref{eq:GR-3current} and below it. The gravitational currents therefore involve two levels of trees: nested partitions describing the merging of groups of particles, and spanning trees with edge operators describing their interactions. The proof again rests on a flat-space identity, now for spanning trees, together with \eqref{intro:prop-action}, and on the fact that the edge operators commute with the propagator. 

The correlators are
\begin{equation}\label{intro:GR-correlator}
    \mathcal A_{0;1\dots n}=\braket{q0}^4\sum_{\substack{\text{splits }(P_1,\dots,P_N)\\ N\ge2}}\ \sum_{T}\ D_T\bigg[W_T\prod_{i=1}^N\frac{1}{\braket{qP_i}^4}\;\frac{\Box_{P_1,\dots,P_N}}{k_{0,P_1,\dots,P_N}}\bigg]\prod_{i=1}^Na(P_i),
\end{equation}
the gravitational counterpart of \eqref{intro:YM-correlator}. As there, the denominator is the total energy of each term, and the total-energy denominator can be cancelled against $\Box_{P_1,\dots,P_N}$, which gives the form with $k_{P_1,\dots,P_N}-k_0$. The edge operators also act on the denominator, so that the correlator has poles at $E_T=0$ of order up to $1/E_T^{n}$; see Section~\ref{sec:GR-correlator}.

All of these results hold for an arbitrary boundary condition $f$ on the scalar $\phi$, and the formulas are simplest for the Dirichlet condition, for which the merged terms simply cancel the boundary values of the unmerged ones.

\paragraph{Comparison with previous results.} The recursion relations that we solve were set up in \cite{Gomez:2026sd}. There, the unmerged coefficients are expressed through nested Berends--Giele-type sums containing the factors $1/\Box$ of the intermediate plane waves, which were evaluated explicitly at low multiplicity, and for gravity an all-multiplicity expression was proposed, built from multi-particle operators defined recursively with the same factors $1/\Box$. The main new element of the present paper is the observation that these factors cancel: at every step of the recursion, the vertex produces exactly the $\Box$ of the plane wave on which the propagator acts, by the same flat-space identities, \eqref{YM-identity} and \eqref{GR-identity}, that make the flat-space recursions solvable. In gravity this requires, in addition, the edge operators, which allow the explicit factors of $z$ in the vertex to be handled without spoiling the cancellation. It is this cancellation that allows us to solve the recursions in closed form, at all multiplicities, for any boundary condition $f$ and any reference spinor $q$, to prove the resulting formulas, and to obtain the correlators as sums over trees with explicit local factors. The contrast between the two representations is also instructive. In \cite{Gomez:2026sd}, the powers of $z$ are traded for derivatives with respect to the energies, which do not commute with the energy-dependent coefficients, so that their ordering must be tracked. Our edge operators commute, and our formulas contain no energy denominators at all, the poles at vanishing total energy being hidden in the spinor brackets. 

We have verified our formulas against the explicit three- and four-point correlators of \cite{Gomez:2026sd}, with which they agree. These checks were numerical, at randomly chosen kinematic points, and they necessarily test our formulas in the setting of \cite{Gomez:2026sd} with the Dirichlet condition $f=-1$ on the scalar, and the fixed reference spinor of their light-cone gauge. Our formulas hold for any $q$, and we evaluated them at the value of $q$ for which our brackets $X_{i|j}$ coincide with those of \cite{Gomez:2026sd} built from their light-cone components; the boundary momenta of \cite{Gomez:2026sd} are then identified with minus ours, $\Vec k_i\to-\Vec k_i$. This overall sign of all the boundary momenta is a difference of conventions, and it does not change the energies $k_i=|\Vec k_i|$. After removing the normalisations of the external states, the correlators agree up to an overall sign, in Yang--Mills theory at four points and in gravity at three and four points, where the edge operators were evaluated by finite differences. 

The relation of these results to the full Yang--Mills and Einstein theories in (A)dS$_4$ is more subtle than in flat space, because the boundary conditions intervene. We discuss it in Section~\ref{sec:Discussion}, together with recent constructions that organise the full theories around their self-dual sectors \cite{Adamo:2026mhv,He:2026allplus,Huang:2026sde}.

\paragraph{Organisation of the paper.} In Section~\ref{sec:Spinor-Helicity} we review the spinor-helicity formalism in the Poincar\'e patch of EAdS$_4$, introduce the plane waves and the merged and unmerged energies, and show how the kinetic operators of the self-dual theories reduce to flat-space ones after field redefinitions. Section~\ref{sec:SDYM} treats SDYM: we discuss the linearised solutions and their boundary conditions, introduce the holomorphic gauge, derive the propagator and the merging property \eqref{intro:prop-action}, and then compute the 2-current, prove the general formula \eqref{intro:YM-current}, and derive the correlators. Section~\ref{sec:SDGR} does the same for SDGR, after translating the chiral connection formulation of self-dual gravity into spinor language and introducing the edge operator. We conclude in Section~\ref{sec:Discussion} with a discussion, including the relation of our results to the full Yang--Mills and Einstein theories.

\section{Spinor-helicity formalism in EAdS$_4$}\label{sec:Spinor-Helicity}

\subsection{Poincar\'e patch and conformal flatness}

In this paper, we use the Poincar\'e patch of Euclidean AdS$_4$
\begin{align}
    ds^2 = \frac{dz^2 + d\Vec{x}^2}{z^2} = \Omega^2 dx_\mu dx^\mu,
\end{align}
where the conformal factor is given by $\Omega(z) = 1/z$ and we set the AdS radius to one. Here $\Vec{x}\in\mathbb R^3$ are the boundary coordinates and $x^\mu=(\Vec x,z)$. The metric is conformally flat, so every field equation can be written on the flat half-space $\mathbb R^4_+=\{z>0\}$, with the conformal factor appearing only as explicit powers of $z$. The boundary is at $z=0$. Since translations along the boundary are isometries, the boundary momentum is conserved, and we can Fourier transform along the boundary directions, $\Vec{x} \rightarrow \Vec{k}$. Momentum is not conserved in the radial direction $z$, and this is the source of all the differences from flat space that we encounter below.

Throughout, we work at tree level and in Euclidean signature. Boundary correlators in Lorentzian AdS$_4$, and coefficients of the late-time wavefunction in de Sitter space, are obtained from the Euclidean results by analytic continuation \cite{MaldacenaPimentel:2011,ArkaniHamed:2018boot}.

The spinor-helicity formalism is available in any four-dimensional space, because we have the group of local frame rotations $SO(4)$, whose double cover is $SU(2)\times SU(2)$. Every tensor index can be traded for a pair of spinor indices, one unprimed and one primed. A spinor-helicity formalism for AdS$_4$ was developed in \cite{Nagaraj:2018nxq}; see also \cite{MaldacenaPimentel:2011}. Here we use a version adapted to the Poincar\'e patch, in which the background enters only through $z$ and a single constant bispinor.

\subsection{Soldering form, spin connection and covariant derivative}

We denote the indices of the first factor of $SU(2)\times SU(2)$ by unprimed capital letters $A,B,\dots$ and those of the second by primed letters $A',B',\dots$. In Euclidean signature, unprimed and primed spinors are independent objects, not related by complex conjugation. Below we allow all spinor-helicity variables to be complex whenever convenient.

The only background quantity besides $z$ is the gradient of the conformal factor,
\begin{equation}\label{eq:Ups}
\Upsilon_{AA'}:= \Omega^{-2}\partial_{AA'}\Omega=-\partial_{AA'}z ,
\end{equation}
so that $\Upsilon$ is minus the unit normal to the slices $z=\text{const}$, i.e.\ it points towards the boundary. In the Poincar\'e patch $\Upsilon$ is \emph{constant}. This is what makes the formalism work: in every formula the background enters only through $z$ and the constant bispinor $\Upsilon_{AA'}$. The bispinor $\Upsilon$ breaks the Euclidean group $SU(2)\times SU(2)$ to the diagonal $SU(2)$ of rotations of the boundary $\mathbb R^3$. We can use the bispinor $\Upsilon$ to convert primed spinors into unprimed ones and vice versa. This is the object denoted $\epsilon_{AA'}$ in \cite{Skvortsov:2026dnm1,Skvortsov:2026dnm2}. For later use, we note that \eqref{eq:Ups} implies
\begin{align}\label{eq:dz}
    \partial_{AA'}z = -\Upsilon_{AA'} .
\end{align}

The soldering form is given by
\begin{align}
    e_\mu^{AA'} = \Omega \sigma_\mu^{AA'},
\end{align}
where $\sigma_\mu^{AA'}$ is the soldering form of flat $\mathbb R^4$. This is used to convert spacetime index into spinor indices. The flat partial derivative is $\partial_{AA'}=\sigma^\mu_{AA'}\partial_\mu$.
In this work, we follow Penrose's notation for raising and lowering spinor indices
\begin{align}
    z^A = \epsilon^{AB}z_B, \quad z_A = z^B\epsilon_{BA}, \quad \epsilon_{AB}\epsilon^{AB} = 2,
\end{align}
and similarly for primed indices. A consequence of these conventions is that moving a contracted index pair up and down changes the sign $z_A w^A = -z^A w_A$,
and the same for primed indices. We define the index-free notation for the contractions of unprimed and of primed spinors as
\begin{align}
    \braket{ij} = i_A j^A = \epsilon^{AB}i_Aj_B, \qquad
    [ij] = \Bar{i}_{A'}\Bar{j}^{A'}=\epsilon^{A'B'}\Bar i_{A'}\Bar j_{B'} .
\end{align}
Both brackets are antisymmetric, $\braket{ij}=-\braket{ji}$ and $[ij]=-[ji]$, and they satisfy the Schouten identity $\braket{ij}\braket{kl}+\braket{ik}\braket{lj}+\braket{il}\braket{jk}=0$. Note that, with these conventions, $\braket{qi}=q_Ai^A=-q^Ai_A$.
We use this convention throughout. It is the origin of the minus signs in formulas where a derivative contracted with $q^A$ acts on a plane wave, such as $\partial_{M'}\mathcal E_i=-\braket{qi}\bar i_{M'}\mathcal E_i$ for the plane wave $\mathcal E_i$ of \eqref{eq:pw-single} in Section~\ref{sec:momentum}.

We will also need ``sandwiches'' of bispinors between spinors. For any bispinor $M_{AA'}$, null or not, we define
\begin{align}\label{eq:sandwich}
    \bra{q|M}j] := q_A\, M^{A}{}_{A'}\,\Bar j^{A'} = -q^A M_{AA'}\Bar j^{A'} , \qquad
    \braket{q|M|N|q} := q_A\, M^{A}{}_{A'}\, N_B{}^{A'}\, q^B ,
\end{align}
so that both expressions are linear in $M$ (and $N$). When a label $i$ of a particle appears inside a sandwich, it stands for the null momentum bispinor of that particle, $i_{AA'}\equiv i_A\Bar i_{A'}$ (introduced for the decaying modes in Section~\ref{sec:momentum} below), and the definitions reduce to
\begin{align}
    \bra{q|i}j] = \braket{qi}[ij], \qquad \braket{q|i|j|q} = \braket{qi}[ij]\braket{jq} .
\end{align}
For a sum of momenta, or for a merged group of particles, the sandwich is obtained by linearity; for example $\braket{q|I|J|q}=\sum_{i\in I,j\in J}\braket{q|i|j|q}$. The bispinor $M$ can also be the background bispinor $\Upsilon_{AA'}$ introduced above. Then $\bra{q|\Upsilon}j]=-q^A\Upsilon_{AA'}\Bar j^{A'}$, which is the combination that appears in the gravitational vertex and in the action of the edge operator in Section~\ref{sec:SDGR}.

Finally, we note that the rule for the covariant derivative is given by
\begin{align}
    &\nabla_{AA'}z_B = \Omega^{-1}\partial_{AA'}z_B + \frac{1}{2}(\epsilon_{AC}\Upsilon_{BA'} + \epsilon_{AB}\Upsilon_{CA'})z^C, \label{Cov-unprimed}
    \\
    &\nabla_{AA'}z_{B'} = \Omega^{-1}\partial_{AA'}z_{B'} + \frac{1}{2}(\epsilon_{A'C'}\Upsilon_{AB'} + \epsilon_{A'B'}\Upsilon_{AC'})z^{C'},\label{Cov-primed}
\end{align}
where $\partial_{AA'}$ is the flat partial derivative contracted with the flat soldering form. The terms proportional to $\Upsilon$ are the spin connection of the Poincar\'e patch, written in the frame defined by $e_\mu^{AA'}$.

\subsection{Momentum space and spinor-helicity variables}\label{sec:momentum}

We are interested in the decaying modes of EAdS$_4$, that is, solutions that decay as $z\to\infty$ and are therefore regular in the interior. For a single plane wave along the boundary we have
\begin{align}
    \partial_{AA'} e^{-kz}e^{i\Vec{k}\cdot\Vec{x}} = (\Vec{k}_{AA'} + \Upsilon_{AA'}k)e^{-kz}e^{i\Vec{k}\cdot\Vec{x}}, \quad k = |\Vec{k}| ,
\end{align}
where $\Upsilon$ acts as the normal direction to the boundary of EAdS$_4$, and $\Vec{k}_{AA'}$ denotes the bispinor of the boundary momentum (we absorb the factor of $i$ coming from the derivative into its definition). The bispinor on the right-hand side is null, because $k=|\Vec k|$: its determinant equals $k^2-|\Vec k|^2=0$. It can therefore be factorised, and we define
\begin{align}
    k_A \Bar{k}_{A'} = \Vec{k}_{AA'} + \Upsilon_{AA'}k.
\end{align}
The spinors $k_A,\bar k_{A'}$ are defined up to the rescaling $k_A\to t k_A$, $\bar k_{A'}\to t^{-1}\bar k_{A'}$. All the quantities we compute below are invariant under this ``little group'' rescaling once the external-state factors are included. Contracting with $\Upsilon$ recovers the energy:
\begin{align}\label{eq:energy-spinor}
    \bra{k|\Upsilon}k] = -2k .
\end{align}

\paragraph{Plane waves.} We work in momentum space along the boundary, but keep the dependence on the boundary coordinates explicit. For particle $i$ we denote the corresponding decaying plane wave by
\begin{align}\label{eq:pw-single}
    \mathcal E_i(x):=e^{i\Vec k_i\cdot\Vec x-k_iz},\qquad \partial_{AA'}\mathcal E_i=i_A\Bar i_{A'}\,\mathcal E_i .
\end{align}
Products of such plane waves are again plane waves, for instance $\mathcal E_1\mathcal E_2=e^{i(\Vec k_1+\Vec k_2)\cdot\Vec x-(k_1+k_2)z}$, but their decay rate in $z$ is no longer the magnitude of their boundary momentum. All the fields we encounter below are sums of terms of the form (polynomial in $z$)$\times$(such a plane wave). Partial derivatives then act on the plane wave as multiplication by its bispinor $K_{AA'}$, and on powers of $z$ through \eqref{eq:dz}:
\begin{align}\label{eq:d-zm}
    \partial_{AA'}\big(z^m\,\mathcal E\big) = \big(K_{AA'}\,z^m - m\,\Upsilon_{AA'}\,z^{m-1}\big)\mathcal E .
\end{align}
The integral over the boundary coordinates in a correlator produces the delta function of boundary momentum conservation; this delta function is omitted throughout. Propagators act only on the $z$-dependence at fixed boundary momentum, and when we write such one-dimensional integrals over $z$ we strip off the common factor $e^{i\Vec k\cdot\Vec x}$.

\paragraph{Merged and unmerged energies.} A central role below is played by two different notions of energy for a group of particles. For a set of particles $I=\{1,2,\dots\}$, the total boundary momentum $\Vec k_I=\sum_{i\in I}\Vec k_i$ is conserved, but the energy is not. We use the notation
\begin{align}
    k_{1,2,\dots}:=k_1+k_2+\dots\ \ (\text{unmerged}), \qquad k_{12\dots}:=|\Vec k_1+\Vec k_2+\dots|\ \ (\text{merged}).
\end{align}
The commas indicate that the energies of the individual particles are added; the absence of commas indicates that the particles are \emph{merged} into a single on-shell particle carrying their total boundary momentum. More generally, for a collection of groups $P_1,\dots,P_N$ we write $k_{P_1,\dots,P_N}=\sum_i k_{P_i}$, where each $k_{P_i}$ is a merged energy. A merged group $P$ comes with its own null bispinor and spinors,
\begin{align}
    P_A\bar P_{A'}:=\Vec k_P+\Upsilon_{AA'}k_P,
\end{align}
and we use the notation $\braket{q|P}\equiv\braket{qP}$ and $\braket{P_iP_j}$ for brackets of such spinors. For example, for $P=12$ the spinor $\braket{q|12}$ is built from the null bispinor $\Vec k_1+\Vec k_2+\Upsilon k_{12}$. Since $\Vec k_i=i_A\Bar i_{A'}-\Upsilon_{AA'}k_i$, this bispinor equals
\begin{align}\label{eq:merged-bispinor}
    (12)_A\overline{(12)}_{A'}=1_A\Bar 1_{A'}+2_A\Bar 2_{A'}-(k_{1,2}-k_{12})\,\Upsilon_{AA'} ,
\end{align}
that is, the unmerged sum of the two null momenta, corrected by a multiple of $\Upsilon$ which makes it null. Contracting with $q^A$ and with an arbitrary primed spinor $\Bar r^{A'}$, and using \eqref{eq:sandwich}, gives
\begin{align}\label{eq:q12}
    \braket{q|12}\,[12\,r]=\braket{q1}[1r]+\braket{q2}[2r]-(k_{1,2}-k_{12})\,\bra{q|\Upsilon}r] .
\end{align}
The spinor $\braket{q|12}$ by itself is defined only up to the little-group rescaling. The relation \eqref{eq:q12} determines it completely once the normalisation of $\overline{(12)}_{A'}$ is fixed, and all the expressions in which it appears below are invariant under this rescaling. The same construction applies to any merged group $P=i_1i_2\dots$, with $k_{1,2}-k_{12}$ replaced by $k_{i_1,i_2,\dots}-k_{i_1i_2\dots}$. By the triangle inequality, $k_{1,2,\dots}\ge k_{12\dots}$, with equality only when all the boundary momenta are parallel.

The comma notation carries over to plane waves. For a collection of groups $P_1,\dots,P_N$ with total boundary momentum $\Vec k_N=\sum_i\Vec k_{P_i}$ we define
\begin{align}\label{eq:pw-groups}
    \mathcal E_{P_1,\dots,P_N}(x):=\prod_{i=1}^N\mathcal E_{P_i}(x)=e^{i\Vec k_N\cdot\Vec x-k_{P_1,\dots,P_N}z},\qquad
    \mathcal E_{P}(x):=e^{i\Vec k_P\cdot\Vec x-k_Pz},
\end{align}
where in the first expression each $\mathcal E_{P_i}$ is the plane wave of a single particle or of a merged group. For example, $\mathcal E_{1,2}$ and $\mathcal E_{12}$ carry the same boundary momentum $\Vec k_1+\Vec k_2$, but decay as $e^{-(k_1+k_2)z}$ and $e^{-|\Vec k_1+\Vec k_2|z}$ respectively. Derivatives act on them as
\begin{align}\label{eq:K-groups}
    \partial_{AA'}\mathcal E_{P_1,\dots,P_N}=\sum_{i=1}^N (P_i)_A(\Bar P_i)_{A'}\,\mathcal E_{P_1,\dots,P_N}=\big(\Vec k_{N,AA'}+\Upsilon_{AA'}\,k_{P_1,\dots,P_N}\big)\,\mathcal E_{P_1,\dots,P_N},
\end{align}
and $\partial_{AA'}\mathcal E_P=P_A\Bar P_{A'}\,\mathcal E_P$, with a null bispinor. Products of plane waves combine according to $\mathcal E_{P_1,\dots,P_i}\,\mathcal E_{P_{i+1},\dots,P_N}=\mathcal E_{P_1,\dots,P_N}$.

We define the wave operator as
\begin{align}
    \Box = \partial_z^2 + \partial^2_{\Vec{x}} = \frac{1}{2}\partial_{AA'}\partial^{AA'} ,
\end{align}
which appears as the pole of the propagator integral. Acting on a plane wave, it becomes multiplication by a kinematic invariant, half the square of the bispinor in \eqref{eq:K-groups}, which we denote by $\Box$ with subscripts:
\begin{align}\label{eq:Box-def}
    \Box\,\mathcal E_{P_1,\dots,P_N}=\Box_{P_1,\dots,P_N}\,\mathcal E_{P_1,\dots,P_N}.
\end{align}
The two forms of the bispinor in \eqref{eq:K-groups} give two useful expressions for this invariant:
\begin{align}\label{eq:Box-forms}
    \Box_{P_1,\dots,P_N} = \sum_{1\le i<j\le N} \braket{P_iP_j}[P_iP_j] ~=~ k_{P_1,\dots,P_N}^2 - k_{P_1\dots P_N}^2 .
\end{align}
The first form follows from the sum of null bispinors, since each term is null and
\begin{align}
    (P_i)_A(\Bar P_i)_{A'}(P_j)^A(\Bar P_j)^{A'}=\braket{P_iP_j}[P_iP_j] .
\end{align}
The second follows from the form $\Vec k_N+\Upsilon k_{P_1,\dots,P_N}$, since $\Upsilon$ is orthogonal to the boundary bispinors and $\frac12\Upsilon_{AA'}\Upsilon^{AA'}=1$, while $\frac12\Vec k_{N,AA'}\Vec k_N^{AA'}=-|\Vec k_N|^2=-k^2_{P_1\dots P_N}$. For a single particle, or a single merged group, the bispinor is null and
\begin{align}
    \Box\,\mathcal E_i = 0,\qquad \Box\,\mathcal E_P=0,
\end{align}
which simply says that these plane waves solve the free wave equation. For two particles,
\begin{align}
    \Box\,\mathcal E_{i,j} = \braket{ij}[ij]\,\mathcal E_{i,j} = (k_{i,j}^2 - k_{ij}^2)\,\mathcal E_{i,j} .
\end{align}
In this way, on plane waves the operator $\Box$ becomes a function of the kinematic variables instead of a derivative in spacetime. The invariant $\Box_{1,\dots,n}$ is the flat-space Mandelstam variable, as noted in \cite{Gomez:2026sd}, evaluated on the null momenta $i_A\Bar i_{A'}$. Unlike in flat space, $\Box_{1,\dots,n}$ does not vanish when all external states are on-shell, because energy is not conserved. For real Euclidean kinematics, the triangle inequality gives $\Box_{1,\dots,n}\ge0$, with equality only when all boundary momenta are parallel. Finally, combining \eqref{eq:d-zm} and \eqref{eq:Box-def}, on terms containing powers of $z$ we have
\begin{align}\label{eq:Box-zm}
    \Box\big(z^m \mathcal E_{N}\big)=\big(\Box_N\,z^m-2m\,k_N\,z^{m-1}+m(m-1)\,z^{m-2}\big)\mathcal E_N,
\end{align}
where $\mathcal E_N\equiv\mathcal E_{P_1,\dots,P_N}$ and $k_N\equiv k_{P_1,\dots,P_N}$. This will be needed for gravity.

\subsection{Simplification of the covariant derivative}\label{sec:simplification}
In this section, we show that the covariant derivative acting on fields with fully symmetric spinor indices reduces to the partial derivative, once the fields are dressed with the appropriate powers of the conformal factor. We want this transformation because determining the equation of motion and its propagators is much easier with partial derivatives than with covariant ones.

The kinetic operator of interest for the self-dual theories is given by
\begin{align}
    \sqrt{g}\psi^{(ABC\dots)}\nabla_{AA'}A_{(BC\dots)}{}^{A'} ,
\end{align}
where the fields $\psi$ and $A$ are symmetric in their unprimed spinor indices. For self-dual Yang--Mills theory, $A$ carries one unprimed index ($n=1$), and for self-dual gravity in the pure connection formalism it carries three ($n=3$); see Sections~\ref{sec:SDYM} and \ref{sec:SDGR}. The benefit of the self-dual theories is that, after an appropriate field redefinition, the covariant derivative $\nabla$ can be replaced by the partial derivative. The equations of motion for this kinetic term are
\begin{align}
    \nabla_{(AA'}A_{BC\dots)}{}^{A'} = 0,
    \\
    \nabla_{AA'}\psi^{(ABC\dots)} = 0.
\end{align}
We start by working out $\nabla_{(AA'}A_{BC\dots)}{}^{A'}$ explicitly using the rules for the covariant derivative, \eqref{Cov-unprimed} and \eqref{Cov-primed}. Each unprimed index of $A$ contributes a connection term proportional to $\Upsilon$, and so does the contracted primed index:
\begin{align}
    \nabla_{(AA'}A_{BC\dots)}{}^{A'} &= \Omega^{-1}\partial_{(AA'}A_{BC\dots)}{}^{A'} - \frac{1}{2}(\Upsilon_{(BA'}A_{AC\dots)}{}^{A'} +\Upsilon_{(CA'}A_{AB\dots)}{}^{A'} + \dots )\nonumber\\
    &\quad + \frac{3}{2}\Upsilon_{(AA'}A_{BC\dots)}{}^{A'}.\nonumber
\end{align}
After symmetrisation all the $\Upsilon$-terms are proportional to $\Upsilon_{(AA'}A_{BC\dots)}{}^{A'}$, with a coefficient linear in $n$. Hence, for $A_{(ABC\dots)A'}$ containing $n$ unprimed spinor indices, we have the relation
\begin{align}
    \nabla_{(AA'}A_{A_{1}\dots A_{n})}{}^{A'} = \Omega^{\frac{n-5}{2}} \partial_{(AA'} \Omega^{\frac{3-n}{2}} A_{A_{1}\dots A_{n})}{}^{A'} .
\end{align}
To see this, expand the right-hand side using $\partial_{AA'}\Omega^{p}=p\,\Omega^{p+1}\Upsilon_{AA'}$, which follows from \eqref{eq:Ups}. We can therefore redefine the field, $\Omega^{(3-n)/2}A_{(ABC\dots) A'} \rightarrow A_{(ABC\dots) A'}$, so that it satisfies the equation of motion $\partial_{(AA'}A_{BC\dots)}{}^{A'} = 0$ instead. 

For completeness, we can determine $\nabla_{AA'}\psi^{(ABC\dots)}$ explicitly as well. For $\psi$ with $n+1$ unprimed indices, the index contracted with the derivative contributes a connection term $\frac32\Upsilon_{AA'}\psi^{ABC\dots}$, and each of the remaining $n$ indices contributes $\frac12\Upsilon_{AA'}\psi^{ABC\dots}$, since the other connection terms involve a contraction of two indices of the symmetric spinor $\psi$ and vanish. Hence
\begin{align}
    \nabla_{AA'}\psi^{(ABC\dots)} = \Omega^{-1}\partial_{AA'}\psi^{(ABC\dots)}  + \frac{n+3}{2}\,\Upsilon_{AA'}\psi^{(ABC\dots)}.\nonumber
\end{align}
Therefore, we can simplify the covariant derivative again, in this case for $\psi$ containing $n+1$ unprimed spinor indices, as
\begin{align}
    \nabla_{AA'}\psi^{(A A_1\dots A_{n})} = \Omega^{\frac{-n-5}{2}}\partial_{AA'}\Omega^{\frac{n+3}{2}}\psi^{(A A_1\dots A_{n})} .
\end{align}
Hence, we can rewrite the kinetic term using the partial derivative using $\sqrt{g} = \Omega^4$ as
\begin{align}
    \sqrt{g}\psi^{(ABC\dots)}\nabla_{AA'}A_{(BC\dots)}{}^{A'} &= \Omega^{\frac{n+3}{2}}  \psi^{(ABC\dots)}\partial_{(AA'} \Omega^{\frac{3-n}{2}} A_{BC\dots)}{}^{A'},\label{Action-partial-sqrtg}
\end{align}
from which the equation of motion can be read off directly. The equations of motion generated by this kinetic term are equivalent to the original ones. The usefulness of this transformation is that we now work with the partial derivative instead of the covariant derivative.

The most sensible thing to do now is the field redefinition
\begin{align}
    \Omega^{\frac{n+3}{2}}\psi^{(ABC\dots)} \rightarrow \psi^{(ABC\dots)}, \quad \Omega^{\frac{3-n}{2}} A_{(AB\dots)}{}^{A'} \rightarrow A_{(AB\dots)}{}^{A'},\nonumber
    \\
    \sqrt{g}\psi^{(ABC\dots)}\nabla_{AA'}A_{(BC\dots)}{}^{A'} \rightarrow  \psi^{(ABC\dots)}\partial_{(AA'}  A_{BC\dots)}{}^{A'},\label{Field-redefinition}
\end{align}
where the second line follows directly from the first. The kinetic term of the self-dual theories in AdS$_4$ thus becomes identical to the flat-space one. The equations of motion from the kinetic term become
\begin{align}
    \nabla_{(AA'}A_{BC\dots)}{}^{A'} = 0\rightarrow \partial_{(AA'}A_{BC\dots)}{}^{A'} = 0,
    \\
    \nabla_{AA'}\psi^{(ABC\dots)} = 0 \rightarrow \partial_{AA'}\psi^{(ABC\dots)} = 0,
\end{align}
and finding their solutions, or inverting the kinetic operator, is now simple. The interaction terms do not, in general, have the same simple behaviour under this field redefinition. For Yang--Mills theory the cubic vertex turns out to be invariant (Section~\ref{sec:SDYM}), while for gravity it acquires explicit powers of $\Omega$ (Section~\ref{sec:SDGR}). This concludes our discussion of the spinor-helicity formalism in EAdS$_4$.

\section{Self-dual Yang--Mills theory}\label{sec:SDYM}

\subsection{Action and conformal invariance}
The starting point for the SDYM calculation is the action
\begin{align}
    S_{SDYM}[A,\psi] = \int \sqrt{g}\, \psi^{AB} (\nabla_{AA'}{A_B{}^{A'}} + A_{AA'}A_B{}^{A'}) ,
\end{align}
written in spinor notations. Here $A_{AA'}$ is the Lie-algebra-valued connection, $\psi^{AB}$ is a Lie-algebra-valued field symmetric in its unprimed spinor indices, and a trace over the Lie algebra is implied. Because $\psi^{AB}$ is symmetric, only the symmetric part of the bracket contributes, which is the anti-self-dual part of the field strength. The field $\psi$ is a Lagrange multiplier imposing self-duality. In this paper we consider only the colour-stripped SDYM theory, where we apply the colour ordering directly in the calculation (see Section~\ref{sec:YM-colour}). This can be viewed as the limit of the Chalmers--Siegel action \cite{Chalmers:1996rq} where we take $\xi \rightarrow 0$
\begin{align}
    S_{CS}[A,\psi] = \int \sqrt{g}\,  \psi^{AB} (\nabla_{AA'}{A_B{}^{A'}} + A_{AA'}A_B{}^{A'}) + \frac{\xi}{2}\psi^{AB}\psi_{AB} .
\end{align}
For $\xi\neq0$, integrating out $\psi$ gives back the Yang--Mills action, up to a topological term.

It is clear that both the full Chalmers--Siegel and the SDYM actions are conformally invariant. This can be seen from \eqref{Action-partial-sqrtg}, where we take $n = 1$ and perform the field redefinition accordingly
\begin{align}
    \Omega^2 \psi^{AB} \rightarrow \psi^{AB},\quad \Omega A_{MM'} \rightarrow A_{MM'} .
\end{align}
With $A_{MM'}$ the frame components of the connection, $\Omega A_{MM'}=\sigma^\mu_{MM'}A_\mu$ are its components with respect to the flat soldering form, reflecting the conformal invariance of the one-form $A_\mu dx^\mu$. The quadratic term is invariant as well: it scales as $\Omega^{4}\cdot\Omega^{-2}\cdot\Omega^{-1}\cdot\Omega^{-1}=1$. The action after this field redefinition becomes
\begin{align}
    S_{CS}[A,\psi] = \int  \psi^{AB} (\partial_{AA'}{A_B{}^{A'}} + A_{AA'}A_B{}^{A'}) + \frac{\xi}{2}\psi^{AB}\psi_{AB},
\end{align}
where the self-dual truncation is obtained for $\xi\rightarrow 0$:
\begin{align}
    S_{SDYM}[A,\psi] = \int  \psi^{AB} (\partial_{AA'}{A_B{}^{A'}} + A_{AA'}A_B{}^{A'}) .\label{SDYM-Action}
\end{align}
This is precisely the flat-space SDYM action, now on the half-space $\mathbb R^4_+$.

The simplicity of the calculation partly comes from the fact that we can exchange the covariant derivative for the partial derivative, for which the propagator is easily derived. All the AdS physics of SDYM then comes from the boundary at $z=0$.

\subsection{Linearised solutions}\label{sec:YM-linear}
The solutions to the equations of motion for the kinetic term
\begin{align}
    \partial_{AA'}A_B{}^{A'} = 0, \qquad \partial_{AA'}\psi^{(AB)} = 0
\end{align}
can be worked out directly. For each boundary momentum $\Vec k$ there are two modes, $e^{\pm kz}$, appearing as solutions to these equations:
\begin{align}
    A_{MM'}^+ = \frac{q_M\Bar{k}_{M'}}{\braket{qk}}e^{i\Vec k\cdot\Vec x-kz},\quad A_{MM'}^- = \frac{p_M k_{M'}}{\bra{p|\Upsilon}k]}e^{i\Vec k\cdot\Vec x+kz},\label{gauge-sol}
    \\
    \psi_{AB}^- = k_Ak_B\,e^{i\Vec k\cdot\Vec x-kz}, \quad \psi_{AB}^+ = \Bar{k}_A\Bar{k}_B\,e^{i\Vec k\cdot\Vec x+kz},\label{psi-YM-sol}
\end{align}
for any constant spinors $q_M,p_{M'}$. For the growing modes, the primed spinor $k_{M'}$ and the unprimed spinor $\bar k_A$ are obtained from $k_A$ and $\bar k_{A'}$ by contraction with $\Upsilon$. Changing $q$ or $p$ changes $A$ by a gauge transformation. The labels $\pm$ refer to helicity, defined as in flat space by the little-group rescaling of Section~\ref{sec:momentum}: under $k_A\to tk_A$, $\bar k_{A'}\to t^{-1}\bar k_{A'}$, a state of helicity $h$ scales as $t^{-2h}$. Thus $A^+$ and $\psi^+$ scale as $t^{-2}$, while $A^-$ and $\psi^-$ scale as $t^{2}$. The only difference from flat space is that we now have $\Upsilon$ representing the normal direction to the boundary, which allows us to convert spinors of one type into the other. One can check directly that $\partial_{AA'}A^{+}_B{}^{A'}\propto q_B\, k_A\bar k_{A'}\bar k^{A'}=0$, using $\bar k_{A'}\bar k^{A'}=0$.

We choose the decaying modes as the propagating fields, because they give the regular interior solutions. We can then see that in SDYM theory the gauge field carries one helicity mode, while the auxiliary field $\psi$ carries the other. The regular solutions are the positive-helicity gauge field $A^+$ and the field $\psi^-_{AB}=k_Ak_B\, e^{i\Vec k\cdot\Vec x-kz}$, which has the form of the anti-self-dual part of the field strength of a negative-helicity gluon. The opposite helicities, $A^-$ and $\psi^+$, are carried only by the growing modes.

This feature of the chiral, first-order SDYM theory has important consequences for its boundary value problem, and it is one of the central points of the recent analysis of Adamo, Opreij, Skinner and Surubaru \cite{Adamo:2026mhv}; see also \cite{Skvortsov:2026dnm1,Skvortsov:2026dnm2,Heuveline:2026sdym}. Decompose the boundary value of the gauge field, $a=A|_{z=0}$, and the boundary value $b$ of the field $\psi$ (equivalently, of the anti-self-dual two-form it defines) into helicity components $a^\pm$ and $b^\pm$. The linearised equations of motion evolve $a^+$ and $b^-$ into decaying modes, and $a^-$ and $b^+$ into growing ones, as in \eqref{gauge-sol} and \eqref{psi-YM-sol}. As a consequence, neither of the standard boundary conditions gives a well-posed problem:
\begin{itemize}
\item Prescribing all of $a$ (the Dirichlet condition) generically requires the growing mode $a^-$, so there is no regular solution of the self-dual equations with these data. Non-perturbatively, this is the statement that Dirichlet data with negative Chern--Simons functional admit no self-dual extension into the bulk with finite $L^2$ curvature \cite{Adamo:2026mhv}.
\item Prescribing $b=0$ (the Neumann condition) forces $\psi=0$ throughout, while leaving infinitely many regular self-dual connections $A$.
\end{itemize}
As noted in \cite{Adamo:2026mhv}, the situation is analogous to looking for a holomorphic function and an anti-holomorphic function on a disc: the boundary value of neither of them can be prescribed freely. The well-posed linear problem instead prescribes half of the data: the positive-helicity part $a^+$ of the gauge field and the negative-helicity part $b^-$ of $\psi$. These are exactly the components carried by the regular solutions, and $a^-$ and $b^+$ are then determined as responses. These are the Atiyah--Patodi--Singer (APS) boundary conditions, introduced for first-order elliptic operators of Dirac type on manifolds with boundary in the context of the index theorem \cite{AtiyahPatodiSinger:1975}. Like those, they are non-local on the boundary, being defined through a helicity projection in momentum space.

The appearance of the APS conditions here is not unexpected. The linearised field equations of Section~\ref{sec:simplification},
\begin{align}
    \partial_{(AA'}A_{A_1\dots A_n)}{}^{A'}=0,\qquad \partial_{AA'}\psi^{(AA_1\dots A_n)}=0,
\end{align}
are Dirac equations. In each of them the first-order operator $\partial_{AA'}$ converts an unprimed spinor index into a primed one or vice versa, exactly as the Dirac operator does, while the remaining unprimed indices are spectators. In other words, these are Dirac equations for spinors with more than one spinor index, that is, for spinors twisted by a vector bundle: the bundle of symmetric products of unprimed spinors, further tensored with the adjoint bundle of the gauge group in the case of Yang--Mills theory. For instance, for SDYM ($n=1$) the operator $A_{AA'}\mapsto\partial_{(AA'}A_{B)}{}^{A'}$, supplemented by the gauge condition $\partial_{AA'}A^{AA'}=0$, is the well-known twisted Dirac operator governing the linearised self-duality equations. This is precisely the setting of Atiyah, Patodi and Singer \cite{AtiyahPatodiSinger:1975}. Near the boundary, such an operator takes the form $\partial_z+\mathcal B$, with $\mathcal B$ a self-adjoint first-order operator acting along the boundary, and the APS condition is formulated in terms of the spectral decomposition of $\mathcal B$: it prescribes the component of the boundary data in one spectral subspace and leaves the complementary one free. In our case $\mathcal B$ is the curl operator up to sign, which is the helicity operator on the boundary $\mathbb R^3$. Its eigenvalues are $\pm|\Vec k|$, and its eigenmodes evolve as $e^{\mp|\Vec k|z}$, so the APS spectral projection is exactly the helicity projection described above. The same remarks apply to self-dual gravity, where the fields carry three and four unprimed spinor indices (Section~\ref{sec:SDGR}). Adamo et al.\ show further that at the non-linear level the APS conditions still lead to non-trivial scattering in the self-dual theory, because the bulk interactions generate non-zero responses $a^-$ and $b^+$. They construct a non-linear modification of these conditions, a ``polarisation'' of the phase space, under which the self-dual sector becomes trivial and the MHV formalism in AdS$_4$ takes a simple form \cite{Adamo:2026mhv}.

The present paper computes precisely the interactions that this non-linear polarisation is designed to remove. The Berends--Giele current is the solution of the full non-linear self-dual equations generated by a collection of regular positive-helicity sources. Its behaviour at the boundary contains the responses generated by the bulk interactions, that is, the components of the boundary data outside the APS subspace. The correlators with a single negative-helicity $\psi$, computed in Section~\ref{sec:YM-correlator}, are the corresponding scattering coefficients. In flat space the analogous all-plus currents give vanishing on-shell amplitudes beyond three points, so that the self-dual sector does not scatter. In EAdS$_4$, by contrast, the correlators that we find are non-zero at all multiplicities, and they measure exactly the self-dual scattering that remains when only the linear APS conditions are imposed. Our all-multiplicity formulas therefore describe, explicitly, the interactions that the polarisation of \cite{Adamo:2026mhv} absorbs, and it would be interesting to use them to construct this polarisation order by order. 

In the present paper the external states are always the regular solutions, so that the sources are a positive-helicity gauge field and a negative-helicity $\psi$, in accordance with the APS split. The remaining freedom concerns how the responses generated by the interactions behave at the boundary. In the scalar formulation used below, this freedom is encoded in the boundary condition imposed on the propagator of the scalar $\phi$, which we discuss in Section~\ref{sec:YM-propagators}.

\subsection{Holomorphic gauge and the scalar potential}\label{sec:YM-gauge}

\paragraph{The gauge condition.}
We fix the gauge by the condition
\begin{align}\label{eq:hol-gauge}
    q^MA_{MM'}=0,
\end{align}
where $q_M$ is an arbitrary constant reference spinor. The geometric meaning of this condition is as follows. In four Euclidean dimensions, a constant unprimed spinor $q_M$ (defined up to scale) determines an orthogonal complex structure $J_q$ on $\mathbb R^4$. Because a complex structure of this type depends only on the conformal class of the metric, $J_q$ is equally a complex structure on the Poincar\'e patch of EAdS$_4$. The anti-holomorphic, or $(0,1)$, tangent vectors of $J_q$ are
\begin{align}\label{eq:01-vectors}
    V^{MM'}=q^M\mu^{M'},\qquad \mu^{M'}\ \text{arbitrary}.
\end{align}
They are null and mutually orthogonal, and at each point they span a totally null two-plane, which is anti-self-dual in our conventions. These planes are the $\alpha$-planes associated with the spinor $\lambda_A\propto q_A$, which correspond to points of twistor space. Since $V^{MM'}A_{MM'}=\mu^{M'}q^MA_{MM'}$, the condition \eqref{eq:hol-gauge} says precisely that the $(0,1)$-part of the connection vanishes, $A^{(0,1)}=0$. We therefore call \eqref{eq:hol-gauge} the \emph{holomorphic gauge}.

This gauge is available because of self-duality. The anti-self-dual part of the curvature, the one set to zero by the field $\psi$, is the part that, contracted with $q^Aq^B$, measures the curvature of $A$ along the planes \eqref{eq:01-vectors}:
\begin{align}
    F_{AA'BB'}\,q^A\mu^{A'}q^B\nu^{B'}=[\mu\nu]\,q^Aq^BF_{AB}.
\end{align}
Hence a self-dual connection is flat on every such plane, which is Ward's characterisation of self-dual fields \cite{Ward:1977ta}, and on each plane it can be gauged away. Formulations of self-dual Yang--Mills theory in complex coordinates adapted to such a complex structure go back to Yang \cite{Yang:1977zf}; see \cite{MasonWoodhouse:1996} for a review.

\paragraph{The scalar potential.}
The general solution of \eqref{eq:hol-gauge} is $A_{MM'}=q_M a_{M'}$, since a spinor annihilated by $q^M$ is proportional to $q_M$. Inserting this into the anti-self-dual part of the curvature, $F_{AB}=\partial_{(AA'}A_{B)}{}^{A'}+A_{(AA'}A_{B)}{}^{A'}$, we find:
\begin{itemize}
\item The component $q^Aq^BF_{AB}$ vanishes identically.
\item The mixed component, $q^Ao^BF_{AB}$ with $\braket{oq}\neq0$, is proportional to $\partial^{M'}a_{M'}$, where we have introduced the derivatives along the planes \eqref{eq:01-vectors},
\begin{align}\label{eq:del-primed}
    \partial_{M'}:=q^M\partial_{MM'},\qquad \partial^{M'}=\epsilon^{M'N'}\partial_{N'}.
\end{align}
\end{itemize}
The two operators $\partial_{M'}$ commute, so the condition $\partial^{M'}a_{M'}=0$ says that $a_{M'}$ is closed along the planes \eqref{eq:01-vectors}, and it is solved locally by $a_{M'}=\partial_{M'}\phi$. Altogether,
\begin{align}\label{eq:hol-ansatz}
    A_{MM'} = q_M\, \partial_{M'}\phi, \qquad \partial_{M'} := q^M\partial_{MM'},
\end{align}
where $\phi$ is a Lie-algebra-valued scalar. With this ansatz, all components of the self-duality equations except one are satisfied identically, and the problem reduces from a spinorial calculation to a scalar one. The scalar $\phi$ is the potential introduced by Leznov \cite{Leznov:1987}, and the remaining component of the self-duality equation is the scalar equation derived below. In gravity, the analogous parametrisation with $q_Aq_Bq_C\,\partial_{A'}\phi$ in place of $q_A\partial_{A'}\phi$ leads in flat space to Pleba\'nski's second heavenly equation \cite{Plebanski:1975wn}, and in the presence of a cosmological constant to its generalisation studied in \cite{Lipstein:2023pih,Krasnov:2024qkh}; see Section~\ref{sec:SDGR}.

Plugging the ansatz directly into the action \eqref{SDYM-Action}, we need two facts. First, since partial derivatives commute, $\partial_{AA'}\partial_{M}{}^{A'}$ is antisymmetric in $AM$, and one finds $\partial_{AA'}\partial_M{}^{A'}=\epsilon_{AM}\Box$. Hence
\begin{align}\label{eq:psi-box}
    \psi^{AB}\partial_{AA'}A_B{}^{A'}=\psi^{AB}q_B q^M\partial_{AA'}\partial_M{}^{A'}\phi = -\psi^{AB}q_Aq_B\,\Box\phi .
\end{align}
Second, $\psi^{AB}A_{AA'}A_B{}^{A'}=\psi^{AB}q_Aq_B\,\partial_{A'}\phi\, \partial^{A'}\phi$, where the product is a product of Lie-algebra-valued fields, so that only its commutator part survives. Only the component $\psi=\psi^{AB}q_Aq_B$ of the Lagrange multiplier appears, in agreement with the fact that the other components of the self-duality equations hold identically. Altogether the Lagrangian becomes $\psi(-\Box\phi+\partial_{M'}\phi\, \partial^{M'}\phi)$. The relative sign of the two terms is a matter of convention: it can be absorbed into the sign of the coupling constant, which we have set to one (equivalently, by $\phi\to-\phi$). With this choice, the SDYM action in the holomorphic gauge becomes
\begin{align}
    S_{SDYM}[\phi,\psi] = \int \psi \bigg(\Box \phi + \partial_{M'}\phi\, \partial^{M'}\phi \bigg), \quad\Box = \frac{1}{2} \partial_{AA'}\partial^{AA'} = \partial_z^2 + \partial^2_{\Vec{x}} ,
\end{align}
where $\psi = \psi^{AB}q_Aq_B$. This is the action of Chalmers and Siegel \cite{Chalmers:1996rq} (see also \cite{Parkes:1992rz}).
The vertex here can be viewed as the Poisson bracket
\begin{align}\label{eq:Poisson}
    \{f,g\} = \partial_{M'}f\, \partial^{M'}g ,
\end{align}
which is the kinematic algebra of SDYM in flat space \cite{Monteiro:2011pc}. It is antisymmetric, $\{f,g\}=-\{g,f\}$, because $\epsilon^{M'N'}$ is. The appearance of the flat-space structure is to be expected, since Yang--Mills theory in 4 dimensions is conformally invariant and the Poincar\'e patch is conformally flat. Since this action is equivalent to its flat-space counterpart, it is a fair assumption to expect the calculation to follow the flat-space one closely. The differences come only from the boundary.

\paragraph{Relation to light-cone gauge.}
If $q$ is fixed once and for all, coordinates can be chosen in which the two operators $\partial_{M'}$ are derivatives along two complex null directions. In Lorentzian signature, with $q$ chosen to correspond to a fixed real null direction, \eqref{eq:hol-gauge} becomes the usual light-cone gauge, and \eqref{eq:hol-ansatz} with the action above becomes the light-cone formulation of SDYM \cite{Chalmers:1996rq,Parkes:1992rz}. This explains the name ``light-cone gauge'' often used for this parametrisation, including in its recent applications to AdS$_4$ \cite{Lipstein:2023pih,Chowdhury:2024dcy,Gomez:2026sd}. For a particular choice of $q$, adapted to their light-cone coordinates, our parametrisation coincides with the one used in \cite{Chowdhury:2024dcy,Gomez:2026sd}; we have used this to compare our results with theirs. In the present paper, however, $q$ is left arbitrary. Only the fact that it is the same spinor for the whole calculation matters, not its particular value.

\paragraph{Relation to spinor-helicity reference spinors.}
In this respect $q$ plays the same role as the reference spinor of the spinor-helicity formalism. The positive-helicity polarisation $\epsilon^+_{MM'}=q_M\bar k_{M'}/\braket{qk}$ of \eqref{gauge-sol} satisfies $q^M\epsilon^+_{MM'}=0$. The holomorphic gauge is therefore precisely the gauge in which all positive-helicity states carry the same reference spinor $q$. This is the choice made by Berends and Giele in their computation of the all-plus current \cite{Berends:1987me}, where it eliminates most of the diagrams. Here it is made at the level of the field rather than the external states, and its effect is the same: it reduces the interactions to the single cubic vertex \eqref{eq:Poisson}. In flat space, physical quantities are independent of the choice of reference spinor. In our setup, the boundary condition will be imposed on the scalar $\phi$ rather than on a gauge-invariant quantity, and the correlators will in general depend on $q$; see Sections~\ref{sec:YM-correlator} and~\ref{sec:Discussion}.

\paragraph{Colour ordering.}\label{sec:YM-colour}
We expand the Lie-algebra-valued field in products of generators, $\phi=\sum_{W}T^{a_{w_1}}\cdots T^{a_{w_{|W|}}}\phi_W$, where the sum is over ordered ``words'' $W=(w_1\dots w_{|W|})$ of external labels. The colour-stripped coefficients $\phi_W$ are the colour-ordered BG currents. The commutator in the vertex then produces, for each word, a sum over its splittings into two consecutive non-empty subwords $W=UV$. The colour-ordered equation of motion obtained by varying $\psi$ reads
\begin{align}\label{eq:YM-EOM-colour}
    \Box\phi_W=-\sum_{W=UV}\{\phi_U,\phi_V\},
\end{align}
where we have absorbed the coupling constant into the normalisation of $\phi$. This is the equation whose perturbative solution we construct below.

\subsection{Propagators and boundary conditions}\label{sec:YM-propagators}
In AdS$_4$, we need a boundary condition to work out the explicit form of the propagators of the theory. Fortunately, we only have one type of bulk-to-bulk propagator, coming from the kinetic term $\psi\Box\phi$. The bulk-to-bulk propagator is determined by finding the inverse of the kinetic operator and imposing the boundary condition.
In other words, inverting the kinetic operator $\Box$ gives us the bulk-to-bulk propagator. After the Fourier transform, $\Box$ becomes $\partial_z^2-k^2$, and the propagator satisfies
\begin{align}
    \Box \braket{\psi(z) \phi(z')}(k) = -\delta(z-z') .
\end{align}
The inhomogeneous part of the propagator is given by Fourier transforming the flat-space propagator in the boundary directions
\begin{align}
    \braket{\psi(z) \phi(z')}(k) = \frac{1}{2k}e^{-k|z-z'|}, \qquad \Box \braket{\psi \phi} = -\delta(z-z').
\end{align}
We can add the homogeneous term
\begin{align}
    \frac{f(\Vec k)}{2k}e^{-k(z+z')}
\end{align}
for any function $f$. It is straightforward to see that this term vanishes under $\Box$, and that it decays in the interior. The general bulk-to-bulk propagator is therefore
\begin{align}\label{eq:G-f}
    G_f(z,z';\Vec k)=\frac{1}{2k}\Big(e^{-k|z-z'|}+f(\Vec k)\,e^{-k(z+z')}\Big).
\end{align}
For $z<z'$, it is proportional to $e^{kz}+f e^{-kz}$, so it obeys, at the boundary,
\begin{align}\label{eq:BC-f}
    (1+f)\,\partial_z G_f\big|_{z=0}=(1-f)\,k\, G_f\big|_{z=0},
\end{align}
and the same condition in $z'$. For the Dirichlet boundary condition $f = -1$, and $f = +1$ for the Neumann boundary condition. More generally, the Robin condition $\partial_z G=\lambda G$ at $z=0$ corresponds to $f=(k-\lambda)/(k+\lambda)$, which interpolates between Neumann ($\lambda=0$) and Dirichlet ($\lambda\to\infty$). The choice $f = 0$ corresponds to the non-local condition
\begin{align}
    (\partial_z - k)\braket{\psi (z)\phi(z')}|_{z=0} = (\partial_{z'} - k)\braket{\psi (z)\phi(z')}|_{z'=0} =0 .
\end{align}
It is the choice for which the propagator of $\phi$ in the holomorphic gauge coincides with the inhomogeneous part of the propagator in Feynman gauge, since no image term is present. In other words, $G_0$ is the restriction to the half-space $z>0$ of the Green's function on all of $\mathbb R^4$: the boundary does not reflect anything back into the bulk.

\paragraph{The basic $z$-integral.}
The boundary condition matters only through one integral, which is also the only bulk integral that we will need, in Yang--Mills theory as well as in gravity. In the recursion of Section~\ref{sec:YM-current}, the propagator acts on sources whose $z$-dependence is a single exponential $e^{-k_Iz'}$, at a fixed boundary momentum $\Vec k$, with $k=|\Vec k|$ the energy of the propagator. For $k_I\neq k$ we split the integration region at $z'=z$, where $|z-z'|$ changes sign:
\begin{align}
    \int_0^\infty dz'\, e^{-k_Iz'}\,G_f(z,z';\Vec k)
    &= \frac{1}{2k}\bigg(e^{-kz}\int_0^{z}dz'\,e^{-(k_I-k)z'}+e^{kz}\int_z^\infty dz'\,e^{-(k_I+k)z'}\bigg)\nonumber\\
    &\qquad+\frac{f}{2k}\,e^{-kz}\int_0^\infty dz'\,e^{-(k_I+k)z'}\nonumber\\
    &= \frac{1}{2k}\bigg(\frac{e^{-kz}-e^{-k_Iz}}{k_I-k}+\frac{e^{-k_Iz}}{k_I+k}+\frac{f\,e^{-kz}}{k_I+k}\bigg).
\end{align}
Here we used the elementary integrals
\begin{align}
    \int_0^{z}dz'\,e^{-(k_I-k)z'}=\frac{1-e^{-(k_I-k)z}}{k_I-k},\qquad \int_z^\infty dz'\,e^{-(k_I+k)z'}=\frac{e^{-(k_I+k)z}}{k_I+k},
\end{align}
and, for the image term, the second of these at $z=0$. Collecting the coefficients of the two exponentials, and using
\begin{align}
    \frac{1}{2k}\bigg(\frac{1}{k_I+k}-\frac{1}{k_I-k}\bigg)=-\frac{1}{k_I^2-k^2}
\end{align}
for the coefficient of $e^{-k_Iz}$, we obtain
\begin{align}\label{Master-Integral-f}
    \int_0^\infty dz'\, e^{-k_Iz'}\,G_f(z,z';\Vec k)= -\frac{e^{-k_Iz}}{k^2_I - k^2} + \frac{e^{-kz}}{2k(k_I - k)} +  f(\Vec k)\,\frac{e^{-kz}}{2k(k_I + k)},
\end{align}
where the delta function in the boundary momenta is implicit. The result has two parts:
\begin{itemize}
\item The first term keeps the $z$-dependence $e^{-k_Iz}$ of the source and is divided by $-(k_I^2-k^2)$. As we will see, $k_I^2-k^2$ is the flat-space $\Box$ of the source, so this term is the flat-space propagator. It does not depend on the boundary condition.
\item The second and third terms carry the $z$-dependence $e^{-kz}$ of a solution of the free equation with the boundary momentum $\Vec k$, and come from the boundary of the integration region. Only their coefficient depends on the boundary condition.
\end{itemize}
These will be the unmerged and merged terms, respectively. It is therefore easy to translate from one boundary condition to another: only the coefficient of $e^{-kz}$ changes. For example, for $f=0$
\begin{align}
    \frac{1}{2k}\int_0^\infty dz'\, e^{-k_Iz'} e^{-k|z-z'|} = -\frac{e^{-k_Iz}}{k^2_I - k^2} + \frac{e^{-kz}}{2k(k_I - k)},\label{Master-Integral}
\end{align}
while for the Dirichlet condition $f=-1$ the two boundary terms combine into $+1/(k_I^2-k^2)$, and
\begin{align}
    \frac{1}{2k}\int_0^\infty dz'\, e^{-k_Iz'} \big(e^{-k|z-z'|}  - e^{-k(z+z')}\big) = -\frac{e^{-k_Iz}-e^{-kz}}{k^2_I - k^2},
\end{align}
so that the propagated source vanishes at $z=0$, as it should.

\paragraph{The choice $f=0$ and the APS conditions.} The condition $f=0$ is closely related to the APS boundary conditions discussed in Section~\ref{sec:YM-linear} and in \cite{Adamo:2026mhv}. To see this, note that at fixed boundary momentum the free equation $(\partial_z^2-k^2)\phi=0$ has the two solutions $e^{\mp kz}$, and that
\begin{align}
    (\partial_z+k)\,e^{-kz}=0,\qquad (\partial_z-k)\,e^{+kz}=0.
\end{align}
In the holomorphic gauge these two modes are the two helicities. Indeed, choosing $p=q$ in \eqref{gauge-sol}, both $A^+$ and $A^-$ take the form $q_M\partial_{M'}\phi$, with $\phi\propto e^{-kz}$ for $A^+$ and $\phi\propto e^{+kz}$ for $A^-$. Likewise, the component $\psi=\psi^{AB}q_Aq_B$ is proportional to $e^{-kz}$ for $\psi^-$ and to $e^{+kz}$ for $\psi^+$ in \eqref{psi-YM-sol}. The boundary data of $\phi$ at $z=0$ therefore split into a positive-helicity part, annihilated by $\partial_z+k$, and a negative-helicity part, annihilated by $\partial_z-k$, and similarly for $\psi$ with the helicities interchanged. This is the spectral splitting on which the APS conditions are built.

Now consider the field produced by the propagator from a source in the bulk. For $z<z'$ the propagator $G_0$ is proportional to $e^{+kz}$, so near the boundary the response is a pure growing mode, and the condition $(\partial_z-k)G_0|_{z=0}=0$ says that it has no component along the decaying mode. The same holds for the sources of the recursion, which extend all the way to the boundary: by \eqref{Master-Integral}, the response to a source $e^{-k_Iz}$ is
\begin{align}
    R(z)=-\frac{e^{-k_Iz}}{k^2_I - k^2} + \frac{e^{-kz}}{2k(k_I - k)},\qquad (\partial_z-k)R\big|_{z=0}=\frac{k_I+k}{k_I^2-k^2}-\frac{1}{k_I-k}=0,
\end{align}
for any $k_I$. Since the external states $\phi(i)$ and $\psi(j)$ are pure decaying modes, it follows that in the full non-linear solution with $f=0$ the positive-helicity part of the boundary data of $\phi$, and the negative-helicity part of the boundary data of $\psi$ (by the same condition in $z'$), are exactly the external data. The interactions generate only the complementary components, the negative-helicity part of $\phi$ and the positive-helicity part of $\psi$. This is precisely the APS prescription of Section~\ref{sec:YM-linear}: $a^+$ and $b^-$ are prescribed, while $a^-$ and $b^+$ are responses. Like the APS conditions, the condition $f=0$ is non-local on the boundary, since it involves $k=|\Vec k|$.

For $f\neq0$, the image term $f\,e^{-k(z+z')}/2k$ adds a decaying mode to every response, so the interactions also change the positive-helicity data of $\phi$. For example, for the Dirichlet condition the reflected decaying mode is chosen so that the total response vanishes at $z=0$.

Two caveats are in order. First, the identification of the modes of $\phi$ with helicities relies on the holomorphic gauge, while in \cite{Adamo:2026mhv} the APS conditions are imposed on the boundary values of the gauge field and of the two-form $\psi$. At the linearised level the two formulations agree; beyond it they may differ by gauge transformations that are non-trivial at the boundary, and we have not compared them in detail. Second, as explained at the end of Section~\ref{sec:YM-linear}, the APS conditions do not make the self-dual sector trivial: the responses $a^-$ and $b^+$ are non-zero. Accordingly, the correlators that we compute for $f=0$ are non-zero.

In this paper we keep $f$ arbitrary. All our formulas hold for any $f(\Vec k)$, and the Dirichlet choice $f=-1$ gives the simplest ones. We stress that these are boundary conditions on the scalar $\phi$. Their relation to boundary conditions on the gauge field is discussed in Section~\ref{sec:Discussion}.

\paragraph{The merging weight.} It is convenient to write \eqref{Master-Integral-f} directly in terms of the plane waves of Section~\ref{sec:momentum}, using the notation for merged and unmerged energies introduced there. We first describe the sources that will appear.

In the recursion of Section~\ref{sec:YM-current}, the propagator acts on the current $\phi_P$ of a group of particles $P$, for instance $P=123$. All the particles in $P$ contribute to the boundary momentum, so the propagator carries
\begin{align}
    \Vec k=\Vec k_P=\sum_{i\in P}\Vec k_i,\qquad k=k_P=\Big|\sum_{i\in P}\Vec k_i\Big|.
\end{align}
That is, $k_P$ is the \emph{merged} energy of the whole group: the energy that a single on-shell particle with the total boundary momentum of $P$ would have. It is fixed by the external boundary momenta and is the same for every term of the source. The source, on the other hand, is a sum of terms with different $z$-dependence. As we will see, each term is a product of plane waves of several subgroups $P_1,\dots,P_N$ into which $P$ is divided, with $N\ge2$ (the reason for this restriction is explained below), each subgroup being either a single particle or a merged group. For $P=123$, the possible divisions are $(1,2,3)$, $(1,23)$ and $(12,3)$. We denote such a division by $(P_1,\dots,P_N)$, and use the subscript $N$ as a shorthand for it. The corresponding term of the source is proportional to the unmerged plane wave $\mathcal E_N\equiv\mathcal E_{P_1,\dots,P_N}$ of \eqref{eq:pw-groups}, with
\begin{align}
    \Vec k_N=\Vec k_P,\qquad k_N:=k_{P_1,\dots,P_N}=\sum_{i=1}^N k_{P_i}.
\end{align}
Its boundary momentum is the same as that of the propagator, but its rate of decay in $z$ is the sum $k_N$ of the energies of the subgroups, each of which is itself a merged energy. For example, for $P=123$ and the division $(1,23)$,
\begin{align}
    k_N=k_{1,23}=|\Vec k_1|+|\Vec k_2+\Vec k_3|,\qquad k_P=k_{123}=|\Vec k_1+\Vec k_2+\Vec k_3|.
\end{align}
As noted in Section~\ref{sec:momentum}, $k_N\ge k_P$.

The fully merged case, the division $(P)$ with $N=1$, a source proportional to $\mathcal E_P$ itself, is excluded here for a simple reason: it does not occur as a source. The cubic vertex makes the source of $\phi_P$ a sum of brackets $\{\phi_U,\phi_V\}$ with $P=UV$ and $U,V$ non-empty. Each of the two factors is a sum of plane waves of one or more subgroups of $U$ and of $V$, respectively, so their product always involves at least two subgroups of $P$. The merged plane wave $\mathcal E_P$ therefore appears in the current $\phi_P$, where it is produced by the propagator through \eqref{eq:prop-action}, but never in the source from which $\phi_P$ is computed. In the next step of the recursion $\mathcal E_P$ multiplies the plane wave of another group, and again enters the source only as one of at least two subgroups. This is how the recursion organises itself in Section~\ref{sec:YM-current}, and it is why only $N\ge2$ is needed in \eqref{eq:prop-action}.

We now apply \eqref{Master-Integral-f} with $k_I=k_N$ and $k=k_P$. The denominator of its first term is
\begin{align}
    k_N^2-k_P^2=(k_N-k_P)(k_N+k_P)=\Box_N,
\end{align}
the flat-space $\Box$ of the unmerged plane wave, by \eqref{eq:Box-forms}. Multiplying \eqref{Master-Integral-f} by $-\Box_N$ and by the common factor $e^{i\Vec k_N\cdot\Vec x}$, and recalling that $e^{i\Vec k_P\cdot\Vec x-k_Pz}=\mathcal E_P$, we find
\begin{align}\label{eq:prop-action}
    -\Box_N\,e^{i\Vec k_N\cdot\Vec x}\int_0^\infty dz'\,G_f(z,z';\Vec k_P)\,e^{-k_Nz'}=\mathcal E_{N}(x)+w_f(k_N,k_P)\,\mathcal E_{P}(x),
\end{align}
where the merging weight is the coefficient that multiplies the merged plane wave:
\begin{align}\label{boundary-condition-change-YM}
    w_f(k_N,k_P)&:=-\Box_N\bigg(\frac{1}{2k_P(k_N-k_P)} + \frac{f(\Vec k_P)}{2k_P(k_N+k_P)}\bigg)\nonumber\\
    &\phantom{:}=-\frac{(k_N+k_P)+f\,(k_N-k_P)}{2k_P}=-\frac{(1+f)\,k_N+(1-f)\,k_P}{2k_P}.
\end{align}
The first form comes from the second and third terms of \eqref{Master-Integral-f}, multiplied by $-\Box_N$; the second follows by cancelling the factors $k_N\mp k_P$ against $\Box_N=(k_N-k_P)(k_N+k_P)$. In particular
\begin{align}
    w_{-1}=-1\ \ (\text{Dirichlet}),\qquad w_{0}=-\frac{k_N+k_P}{2k_P}\ \ (f=0),\qquad w_{+1}=-\frac{k_N}{k_P}\ \ (\text{Neumann}).
\end{align}
Some remarks on this result:
\begin{itemize}
\item The weight depends on the division only through the unmerged energy $k_N$, and on $P$ only through the merged energy $k_P$ and, for general $f$, through $f(\Vec k_P)$. It is dimensionless, and for fixed $f$ it depends only on the ratio $k_N/k_P\geq 1$.
\item The weight is a polynomial in the energies divided by $k_P$. The apparent pole at $k_N=k_P$ cancels, so the merged terms are regular even for parallel boundary momenta, where the derivation above, which assumed $k_I\neq k$, can be extended by continuity.
\item The merged plane wave $\mathcal E_P$ is a solution of the free equation, $\Box\mathcal E_P=0$. It is the plane wave of a single on-shell particle with the total boundary momentum $\Vec k_P$, and its appearance is what we call \emph{merging}: after propagation, the group $P$ behaves in part as one particle. In the subsequent steps of the recursion it plays the role of a subgroup $P_i$ in the sense above.
\item For the Dirichlet condition the weight is $-1$ for all divisions, so the merged term is simply minus the value of the unmerged term at $z=0$, as required by $\phi|_{z=0}=0$.
\end{itemize}
In words, \eqref{eq:prop-action} says: the propagator turns an unmerged source plane wave $\mathcal E_N$ into the same plane wave divided by $-\Box_N$, plus the merged plane wave $\mathcal E_P$ with the same boundary momentum, weighted by $w_f(k_N,k_P)$. This is the only property of the propagator that we will need.

\paragraph{Notation for the weight.} The merging weight is fixed by the division of $P$ into the groups $P_1,\dots,P_N$: the unmerged energy is $k_{P_1,\dots,P_N}=\sum_sk_{P_s}$, while the merged energy $k_P=|\Vec k_P|$ and the function $f(\Vec k_P)$ depend only on the total boundary momentum of the groups. We will therefore write
\begin{align}\label{eq:w-short}
    w_f(P_1,\dots,P_N):=w_f\big(k_{P_1,\dots,P_N},k_P\big),
\end{align}
which is symmetric in the groups. Note that $w_f(P_1,\dots,P_N)$ depends on the spinors of the groups only through the unmerged energy $k_{P_1,\dots,P_N}$. This will be important in gravity, where differential operators that act on the spinors at fixed boundary momentum act on the weight only through $k_{P_1,\dots,P_N}$.

\paragraph{External states.} For the bulk-to-boundary propagators we take the regular solutions of the linearised equations of motion, \eqref{gauge-sol} and \eqref{psi-YM-sol}, directly. For a given boundary momentum the regular solution is unique up to normalisation, so all that needs to be specified is the normalisation, and we fix it, as in flat space, by requiring that each external state be the linearised solution $A^+$ or $\psi^-$ with unit amplitude. For particle $i$ the decaying plane wave is $\mathcal E_i$ of \eqref{eq:pw-single}, and using $q^Ai_A=-\braket{qi}$,
\begin{align}\label{eq:D-on-E}
    \partial_{M'}\mathcal E_i=q^M i_M\bar i_{M'}\,\mathcal E_i=-\braket{qi}\bar i_{M'}\,\mathcal E_i .
\end{align}
Hence $A_{MM'}=q_M\partial_{M'}\phi$ equals the solution $A^+_{MM'}=q_M\bar i_{M'}\mathcal E_i/\braket{qi}$ of \eqref{gauge-sol}, with reference spinor $q$, for $\phi=\mathcal E_i/(\braket{qi}\braket{iq})$. Likewise, the component $\psi=\psi^{AB}q_Aq_B$ of $\psi^-_{AB}=i_Ai_B\,\mathcal E_i$ is $\braket{qi}^2\mathcal E_i$. Thus the external states are
\begin{align}\label{eq:YM-external}
    \phi(i) = \Phi(i)\,\mathcal E_i,\quad \Phi(i)=\frac{1}{\braket{qi}\braket{iq}},\qquad\qquad \psi(j) = \braket{qj}^2\, \mathcal E_j .
\end{align}
This normalisation makes no reference to $f$. The external states, and with them the seeds $\Phi(i)$ of the recursion below, are therefore the same for all boundary conditions, and the whole dependence on $f$ sits in the internal propagators, through the weights $w_f$ of \eqref{boundary-condition-change-YM}. Note that the external states do not themselves satisfy \eqref{eq:BC-f}: substituting $e^{-kz}$ into $(1+f)\partial_z\phi=(1-f)k\phi$ gives $-(1+f)=1-f$, which holds for no finite $f$. This is as it should be. The boundary condition is imposed on the propagator, that is, on the responses generated by the interactions, while the external states carry the prescribed boundary data. As in a Dirichlet problem, the full perturbiner solution is the sum of the two: for $f=-1$ its boundary value is $\phi|_{z=0}=\sum_i\Phi(i)\,e^{i\Vec k_i\cdot\Vec x}$, exactly as for the free field, and for $f=0$ the positive-helicity part of its boundary data is fixed by the external states, as explained above. Our normalisation differs from a common convention in AdS/CFT, where the bulk-to-boundary propagator is obtained from the bulk-to-bulk one by taking the bulk point to the boundary. From \eqref{eq:G-f} this would give
\begin{align}
    G_f(z,0;\Vec k)=\frac{1+f}{2k}\,e^{-kz},\qquad \partial_{z'}G_f(z,z';\Vec k)\big|_{z'=0}=\frac{1-f}{2}\,e^{-kz},
\end{align}
that is, the same decaying plane wave with an $f$-dependent normalisation. The first choice is natural for the Neumann condition and vanishes for Dirichlet, while the second is natural for the Dirichlet condition, where it equals $e^{-kz}$. With such a convention each external leg would carry an extra factor depending on $f(\Vec k_i)$ and $k_i$, multiplying $\Phi(i)$ or $\braket{qj}^2$ in \eqref{eq:YM-external}. This changes the normalisation of the boundary operators, but not the structure of our results, and for the Dirichlet condition with the second choice the two conventions agree.

\subsection{SDYM current}\label{sec:YM-current}
With all the Feynman rules laid out, we can immediately calculate the tree-level current for the scalar field $\phi$. We are interested in the Berends--Giele current, defined as the sum of all tree-level Feynman diagrams with $n$ bulk-to-boundary propagators and one leg in the bulk. Equivalently, it is the coefficient $\phi_W$ of the perturbiner solution of \eqref{eq:YM-EOM-colour}.
In EAdS$_4$, the calculation is done by attaching the lower-point BG currents to the vertex, applying a bulk-to-bulk propagator and integrating over the bulk point of the vertex. Concretely, \eqref{eq:YM-EOM-colour} together with $\Box G_f=-\delta$ gives
\begin{align}\label{eq:YM-recursion-integral}
    \phi_W(z)=\int_0^\infty dz'\, G_f(z,z';\Vec k_W)\sum_{W=UV}\{\phi_U,\phi_V\}(z').
\end{align}

The simplification comes from the fact that we have only one type of vertex, $\psi \{\phi,\phi\}$, and one type of bulk-to-bulk propagator, $G_{\psi\phi}$. Hence, we are interested in calculations where $n$ $\phi$-fields interact and the final leg is a $\phi$-field.
This is analogous to the all-plus BG current calculated in flat space \cite{Berends:1987me}. The difference in the calculation comes from the integral over the bulk point in \eqref{eq:YM-recursion-integral}. Each term of the source $\sum_{W=UV}\{\phi_U,\phi_V\}$ is a plane wave $\mathcal E_N$ multiplied by a coefficient independent of $x$, and the integral is then given by \eqref{eq:prop-action}. It produces the flat-space term $-\mathcal E_N/\Box_N$, together with a merged plane wave $\mathcal E_P$ coming from the boundary, whose coefficient $w_f$ is the only place where the boundary condition enters. We keep $f$ general below.

\subsection{2-current}\label{sec:YM-2current}
The first calculation is the 2-current. We take two $\phi$ bulk-to-boundary propagators into the vertex, and then apply the final bulk-to-bulk propagator, integrating only over the bulk point of the vertex. The vertex of two $\phi$-fields is given by
\begin{align}
    V[\phi(1),\phi(2)] = \{\phi(1),\phi(2)\} = - X_{1|2}\frac{\mathcal E_{1}}{\braket{q1}\braket{1q}}\frac{\mathcal E_{2}}{\braket{q2}\braket{2q}},\label{YM-2-vertex}
\end{align}
where the derivative $\partial_{M'}$ acting on the plane wave gives $\partial_{M'}\mathcal E_{i} = -\braket{qi}\Bar{i}_{M'}\mathcal E_{i}$, see \eqref{eq:D-on-E}. Hence, using $\mathcal E_1\mathcal E_2=\mathcal E_{1,2}$, $\{\mathcal E_{1},\mathcal E_{2}\}=\braket{q1}\braket{q2}[12]\mathcal E_{1,2}=-X_{1|2}\mathcal E_{1,2}$, with
\begin{align}
    X_{i|j} = \braket{q|i|j|q}, \qquad X_{I|J} = \braket{q|I|J|q} =\sum_{i\in I, j \in J}  \braket{q|i|j|q}.
\end{align}
Here $I$ and $J$ may contain merged groups, in which case the sum runs over the corresponding null momenta. Note that $X_{I|J}=-X_{J|I}$ and that $X_{I|J}$ is linear in the momenta of $I$ and of $J$.

Using $X_{1|2}=\braket{q1}[12]\braket{2q}=\braket{q1}\braket{2q}\Box_{1,2}/\braket{12}$ and $\braket{1q}\braket{q2}=\braket{q1}\braket{2q}$, the vertex factor in \eqref{YM-2-vertex} can be recognised as
\begin{align}
    V[\phi(1),\phi(2)] = - \frac{\Box_{1,2}}{\braket{q1}\braket{12}\braket{2q}}\mathcal E_{1,2},
\end{align}
which is the flat-space all-plus BG 2-current multiplied by $\Box_{1,2} = \braket{12}[12]$. Then, attaching the bulk-to-bulk propagator and taking the integral, \eqref{eq:prop-action} gives the following 2-current 
\begin{align}\label{eq:YM-2current-f}
    \phi_{12}=\frac{1}{\braket{q1}\braket{12}\braket{2q}}\Big(\mathcal E_{1,2}+w_f(1,2)\,\mathcal E_{12}\Big).
\end{align}
In particular, for Dirichlet and for $f=0$,
\begin{align}
    \phi_{12}^{(f=-1)}=\frac{\mathcal E_{1,2}-\mathcal E_{12}}{\braket{q1}\braket{12}\braket{2q}},\qquad
    \phi_{12}^{(f=0)}=\frac{1}{\braket{q1}\braket{12}\braket{2q}}\Big(\mathcal E_{1,2}-\frac{k_{1,2}+k_{12}}{2k_{12}}\mathcal E_{12}\Big).
\end{align}

The first term is the flat-space current with the ``unmerged'' momenta, while in the second term the momenta have ``merged'', since $k_{12} = |\Vec{k}_1 + \Vec{k}_2|$. Since the only terms that depend on the spacetime variables are the plane waves, larger currents behave in the same way, with kinematic coefficients multiplying plane waves. We therefore write the current in terms of the plane waves that appear in it, $\phi_{12} = \phi(1,2) + \phi(12)$, where $\phi(1,2)\propto\mathcal E_{1,2}$ is the unmerged term and $\phi(12)\propto\mathcal E_{12}$ the merged one. Here and below, $\phi(\dots)$ with the groups listed in its argument denotes the term of the current proportional to the corresponding plane wave. For the merged terms we also use a capital letter for the coefficient of the plane wave,
\begin{align}\label{eq:Phi-def}
    \phi(P)=\Phi(P)\,\mathcal E_P,\qquad\text{so that}\qquad \Phi(12)=\frac{w_f(1,2)}{\braket{q1}\braket{12}\braket{2q}},
\end{align}
which extends the notation $\phi(i)=\Phi(i)\,\mathcal E_i$ of \eqref{eq:YM-external} for the external states.

\paragraph{Cancellation of the propagator.} Note how the 2-current \eqref{eq:YM-2current-f} came about. The vertex is proportional to $\Box_{1,2}$, while the propagator, by \eqref{eq:prop-action}, divides the unmerged plane wave by $-\Box_{1,2}$. The two factors cancel, and the result contains no propagator pole. This is the mechanism that makes the all-plus recursion solvable in flat space \cite{Berends:1987me}, and it continues to operate in EAdS$_4$. The bulk integral produces, for the unmerged term, exactly the factor $1/\Box_N$ of the flat-space propagator. For the merged term, the boundary contributions in \eqref{Master-Integral-f} combine with $\Box_N$ into the weight $w_f$, in which the factor
$\Box_N=(k_N-k_P)(k_N+k_P)$ cancel the denominators. Hence the propagator acting on a source $-\Box_N\,C\,\mathcal E_N$, with $C$ a constant, simply gives $C\,(\mathcal E_N+w_f\,\mathcal E_P)$, and no inverse powers of $\Box$ are left. At higher multiplicity the source is proportional to $\Box_N$ by the same identity as in flat space, \eqref{YM-identity} below, because the unmerged part of the recursion is identical to the flat-space one. This is why the recursion can be solved in closed form in EAdS$_4$, despite the presence of the merged terms.

\paragraph{The merged gluon.} The plane wave $\mathcal E_{12}$ solves the free equation, $\Box\mathcal E_{12}=0$, and by the construction of Section~\ref{sec:momentum} its derivative is $\partial_{M'}\mathcal E_{12}=-\braket{q|12}\,\overline{(12)}_{M'}\,\mathcal E_{12}$, exactly as in \eqref{eq:D-on-E} for a single particle. Hence $\phi(12)$ describes a free positive-helicity gluon with boundary momentum $\Vec k_1+\Vec k_2$ and energy $k_{12}$. At the next step of the recursion it enters the vertex together with other currents, and since the vertex acts on it only through $\partial_{M'}\mathcal E_{12}$, it interacts in exactly the same way as an external particle with the spinors $|12\rangle$, $|12]$. The unmerged part of the recursion is the flat-space one, which is solved by Parke--Taylor-type factors, and the merged gluon therefore enters the solution as an extra particle in the chain.

To write this compactly, we introduce the chain and the normalisations of the external states,
\begin{align}
    \chi(1,2):=Q_{1,2}^{-1}=\frac{\braket{q1}\braket{2q}}{\braket{12}},\qquad Q_{1,2}=\frac{\braket{12}}{\braket{q1}\braket{2q}},\qquad \hat\Phi(i):=\frac{1}{\braket{qi}\braket{iq}}=\Phi(i),
\end{align}
so that the Parke--Taylor-type factor of the 2-current is
\begin{align*}
    \frac{1}{\braket{q1}\braket{12}\braket{2q}}=\hat\Phi(1)\hat\Phi(2)\,\chi(1,2).
\end{align*} Since the recursion is linear in each external state, it is natural to normalise the coefficient of a merged plane wave by the normalisations of its constituents, and we write $\Phi(12)=\hat\Phi(1)\hat\Phi(2)\,S(12)$. The 2-current \eqref{eq:YM-2current-f} is then
\begin{align}\label{eq:YM-2current-a}
    \phi_{12}=\hat\Phi(1)\hat\Phi(2)\Big(\chi(1,2)\,\mathcal E_{1,2}+S(12)\,\mathcal E_{12}\Big),\qquad S(12)=w_f(1,2)\,\chi(1,2).
\end{align}
It is the sum over the two splits $(1,2)$ and $(12)$ of the word $12$, and the merged coefficient is the merging weight times the chain. This is the simplest instance of the ansatz \eqref{eq:YM-current-S} and of the recursion \eqref{eq:S-recursion} below.

\subsection{General solution}\label{sec:YM-general}
From the solution for the 2-current, the propagator integral produces two types of terms: the unmerged and the merged term. This integral happens at every vertex. A general current is therefore a sum of terms labelled by a \emph{split} of the word $W$ into consecutive non-empty groups $P_1,\dots,P_N$, each of which is either a single particle or a merged group. For example, for $W=123$ there are four splits: $(1,2,3)$, $(12,3)$, $(1,23)$ and $(123)$. Each term of the current is proportional to the unmerged plane wave $\mathcal E_{P_1,\dots,P_N}$ of a split, with the fully merged plane wave $\mathcal E_W$ for the split with $N=1$.

The fully merged term $\Phi(W)\,\mathcal E_W$ plays a different role from all the others. Its plane wave is the only one in $\phi_W$ that solves the free equation, it is the only term created by the boundary at this step of the recursion, and it is the only term that enters the subsequent steps as a single block. Moreover, as we will see, the coefficients of all the other terms are determined by the fully merged coefficients of shorter words: the coefficient of a split $(P_1,\dots,P_N)$ with $N\ge2$ is a Parke--Taylor-type factor times the merged coefficients of its groups. The fully merged coefficient is therefore the only new datum produced at each multiplicity.

One could write the current as a sum over splits with undetermined coefficients and substitute it into \eqref{eq:YM-EOM-colour}. Comparing the coefficients of each plane wave then gives recursion relations for these coefficients, which are, in our notation, the recursion relations set up in \cite{Gomez:2026sd}. Those for the unmerged coefficients have exactly the form of the flat-space Berends--Giele recursion, with the factor $1/\Box$ of the unmerged plane wave in place of the propagator, while those for the merged coefficients collect the boundary terms produced by all the unmerged ones, weighted by $w_f$. Rather than writing these recursions out, we solve the field equation directly. We make an ansatz for the current, suggested by the 2-current, and prove that it solves \eqref{eq:YM-EOM-colour} with the help of the same identity as in flat space.

\paragraph{The box identity.} In flat space, the all-plus recursion is solved with the help of the identity \cite{Berends:1987me}
\begin{align}
    \Box_{P_1,\dots,P_N} = \sum_{i=1}^{N-1} Q_{P_i,P_{i+1}}X_{P_1,\dots,P_i|P_{i+1},\dots,P_N}, \qquad Q_{P_i,P_j} = \frac{\braket{P_iP_j}}{\braket{q P_i}\braket{P_j q}},\label{YM-identity}
\end{align}
where $Q_{P_i,P_j}$ satisfies the Schouten identity $Q_{P_i,P_j} + Q_{P_j,P_k} = Q_{P_i,P_k}$.
To prove \eqref{YM-identity}, note first that $\braket{P_aP_b}[P_aP_b]=Q_{P_a,P_b}X_{P_a|P_b}$, and that the Schouten identity, applied repeatedly, gives $Q_{P_a,P_b}=\sum_{i=a}^{b-1}Q_{P_i,P_{i+1}}$. Inserting this into
\begin{align}
    \Box_{P_1,\dots,P_N}=\sum_{a<b}\braket{P_aP_b}[P_aP_b]=\sum_{a<b}Q_{P_a,P_b}X_{P_a|P_b},
\end{align}
and exchanging the order of summation, the pair $(a,b)$ contributes to every $i$ with $a\le i<b$, which reproduces $X_{P_1,\dots,P_i|P_{i+1},\dots,P_N}=\sum_{a\le i<b}X_{P_a|P_b}$. The proof uses only the Schouten identity, so \eqref{YM-identity} holds for any null momenta, in particular for merged groups with the spinors of Section~\ref{sec:momentum}. The inverse factors $Q^{-1}$ combine into chains. Generalising $\chi(1,2)$ of Section~\ref{sec:YM-2current}, we define for a list of groups
\begin{align}\label{eq:chi-def}
    \chi(P_1,\dots,P_N):=\prod_{i=1}^{N-1}Q^{-1}_{P_i,P_{i+1}},\qquad \chi(P)=1.
\end{align}
For single particles, the chain gives the Parke--Taylor-type factor of the flat-space all-plus current,
\begin{align}\label{eq:PT-chi}
    \chi(1,\dots,n)\prod_{i=1}^n\hat\Phi(i)=\frac{1}{\braket{q1}\braket{12}\cdots\braket{nq}},
\end{align}
as one checks from $Q^{-1}_{i,i+1}=\braket{qi}\braket{i+1\,q}/\braket{i\,i+1}$. This factor has the structure of the Parke--Taylor denominator, with the chain closed by the reference spinor $q$; it is not an amplitude, and it depends on $q$. The same holds with merged groups in place of single particles, with their own normalisations $1/(\braket{qP}\braket{Pq})$. By definition, the chains for $P_1,\dots,P_i$ and $P_{i+1},\dots,P_N$ combine into the chain for $P_1,\dots,P_N$ once the factor $Q^{-1}_{P_i,P_{i+1}}$ of the joining link is supplied:
\begin{align}\label{eq:PT-factorisation}
    \chi(P_1,\dots,P_i)\,\chi(P_{i+1},\dots,P_N)=Q_{P_i,P_{i+1}}\,\chi(P_1,\dots,P_N).
\end{align}
This is how the factors $Q$ of \eqref{YM-identity} arise.

\paragraph{The ansatz.} As for the 2-current, we normalise the coefficient of each merged plane wave by the normalisations of its constituents, and define the merged coefficients
\begin{align}\label{eq:S-def}
    S(P):=\frac{\Phi(P)}{\prod_{i\in P}\hat\Phi(i)},\qquad S(i)=1 .
\end{align}
We claim that the current has the form
\begin{align}\label{eq:YM-current-S}
    \phi_W=\prod_{i\in W}\hat\Phi(i)\sum_{\substack{\text{splits }(P_1,\dots,P_N)\\ N\ge1}}\chi(P_1,\dots,P_N)\prod_{j=1}^NS(P_j)\;\mathcal E_{P_1,\dots,P_N},
\end{align}
in which all the terms, including the fully merged one with $N=1$, take the same form. The whole current is thus the product of the normalisations of the external states and an expression built from chains of $Q^{-1}$ alone. The merged coefficients of the proper sub-words of $W$ appear in the terms with $N\ge2$, while the term with $N=1$ is $\prod_i\hat\Phi(i)\,S(W)\,\mathcal E_W=\Phi(W)\,\mathcal E_W$. The coefficient $S(W)$ is fixed by the recursion
\begin{align}\label{eq:S-recursion}
    S(W)=\sum_{\substack{\text{splits }(P_1,\dots,P_N)\\ N\ge2}}w_f(P_1,\dots,P_N)\,\chi(P_1,\dots,P_N)\prod_{j=1}^NS(P_j),
\end{align}
which involves only the merged coefficients of proper sub-words, so that, starting from $S(i)=1$, it determines all of them. In words, a merged group enters exactly like a single particle, inserted into the chain with its own spinors, and multiplied by its merged coefficient.

\paragraph{Proof.} We proceed by induction on the length of $W$. For a single particle, \eqref{eq:YM-current-S} is $\phi_i=\hat\Phi(i)\,\mathcal E_i$, the external state \eqref{eq:YM-external}. Assume now that \eqref{eq:YM-current-S} holds for all proper sub-words of $W$, and compute $\phi_W$ from \eqref{eq:YM-recursion-integral} in three steps.
\begin{enumerate}
\item \emph{The source.} Insert \eqref{eq:YM-current-S} for $\phi_U$ and $\phi_V$ into $\sum_{W=UV}\{\phi_U,\phi_V\}$. A split $(P_1,\dots,P_i)$ of $U$ and a split $(P_{i+1},\dots,P_N)$ of $V$ together form a split $(P_1,\dots,P_N)$ of $W$ with $N\ge2$, and conversely every split of $W$ with $N\ge2$, together with a position $1\le i\le N-1$, arises in this way from exactly one deconcatenation $W=UV$. The fully merged terms of $\phi_U$ and $\phi_V$ simply enter as blocks $P_1=U$ or $P_N=V$. The normalisations combine into $\prod_{i\in W}\hat\Phi(i)$, and the bracket of two plane waves is $\{\mathcal E_{P_1,\dots,P_i},\mathcal E_{P_{i+1},\dots,P_N}\}=-X_{P_1,\dots,P_i|P_{i+1},\dots,P_N}\,\mathcal E_{P_1,\dots,P_N}$, as for the 2-current. Hence the source is
\begin{align}
    \sum_{W=UV}\{\phi_U,\phi_V\}&=-\prod_{i\in W}\hat\Phi(i)\sum_{\substack{\text{splits}\\ N\ge2}}R_{P_1,\dots,P_N}\prod_{j=1}^NS(P_j)\;\mathcal E_{P_1,\dots,P_N},\\
    R_{P_1,\dots,P_N}&:=\sum_{i=1}^{N-1}X_{P_1,\dots,P_i|P_{i+1},\dots,P_N}\,\chi(P_1,\dots,P_i)\,\chi(P_{i+1},\dots,P_N).\nonumber
\end{align}
\item \emph{The box identity.} By \eqref{eq:PT-factorisation} and \eqref{YM-identity},
\begin{align}
    R_{P_1,\dots,P_N}&=\chi(P_1,\dots,P_N)\sum_{i=1}^{N-1}Q_{P_i,P_{i+1}}X_{P_1,\dots,P_i|P_{i+1},\dots,P_N}\nonumber\\
    &=\Box_{P_1,\dots,P_N}\,\chi(P_1,\dots,P_N).\label{eq:Sigma-box}
\end{align}
The source is therefore
\begin{align}
    \sum_{W=UV}\{\phi_U,\phi_V\}=\prod_{i\in W}\hat\Phi(i)\sum_{\substack{\text{splits}\\ N\ge2}}\big(-\Box_{P_1,\dots,P_N}\big)\,\chi(P_1,\dots,P_N)\prod_{j=1}^N S(P_j)\;\mathcal E_{P_1,\dots,P_N}.
\end{align}
As for the 2-current, each term is proportional to the $\Box$ of its own plane wave.
\item \emph{The propagator.} By \eqref{eq:prop-action}, the propagator maps $-\Box_N\,\mathcal E_N$ to $\mathcal E_N+w_f(P_1,\dots,P_N)\,\mathcal E_W$, so the factor $-\Box_N$ cancels, and
\begin{align}
    \phi_W=\prod_{i\in W}\hat\Phi(i)\sum_{\substack{\text{splits}\\ N\ge2}}\chi(P_1,\dots,P_N)\prod_{j=1}^N S(P_j)\,\Big(\mathcal E_{P_1,\dots,P_N}+w_f(P_1,\dots,P_N)\,\mathcal E_W\Big).
\end{align}
The unmerged terms reproduce all the terms of \eqref{eq:YM-current-S} with $N\ge2$. The merged terms all carry the same plane wave $\mathcal E_W$, and their sum is the term with $N=1$, with $S(W)$ given precisely by \eqref{eq:S-recursion}.
\end{enumerate}
This completes the induction. The proof makes clear why the ansatz is closed under the recursion: it relies on the box identity \eqref{YM-identity}, exactly as in flat space, and on the fact that the propagator maps $-\Box_N\,\mathcal E_N$ to $\mathcal E_N+w_f\,\mathcal E_W$, which is the only new feature of EAdS$_4$ (see the discussion of the cancellation of the propagator in Section~\ref{sec:YM-2current}). Note also that the boundary condition enters only through $w_f$ in \eqref{eq:S-recursion}, so that the solution for any boundary condition is obtained by inserting the corresponding weight \eqref{boundary-condition-change-YM}.

\paragraph{The full current.} Collecting the unmerged and merged terms produced by each split, as in the last step of the proof, the full $n$-current is
\begin{align}\label{eq:YM-full-current}
    \phi_{1\dots n} &= \sum_{\text{splits } (P_1,\dots,P_N)}\mathcal C(P_1,\dots,P_N) \Big(\mathcal E_{P_1,\dots,P_N} +w_f(P_1,\dots,P_N)\, \mathcal E_{1\dots n} \Big),\\
    \mathcal C(P_1,\dots,P_N)&=\prod_{i=1}^n\hat\Phi(i)\;\chi(P_1,\dots,P_N)\prod_{j=1}^NS(P_j),\nonumber
\end{align}
where the sum runs over the splits with $N\ge2$. For the Dirichlet boundary condition every term is of the form $\mathcal C\,(\mathcal E_{P_1,\dots,P_N}-\mathcal E_{1\dots n})$, and vanishes at $z=0$ separately. The merged coefficients are then simply minus the sums of the unmerged ones, and the recursion \eqref{eq:S-recursion} involves no energy-dependent weights: the merged coefficients are built from spinor brackets alone. The SDYM current in EAdS$_4$ does not contain any poles of the type $1/\Box$: all the denominators are spinor brackets, together with the factors $1/k_P$ in $w_f$, which never vanish. This feature is identical to the flat-space SDYM current.

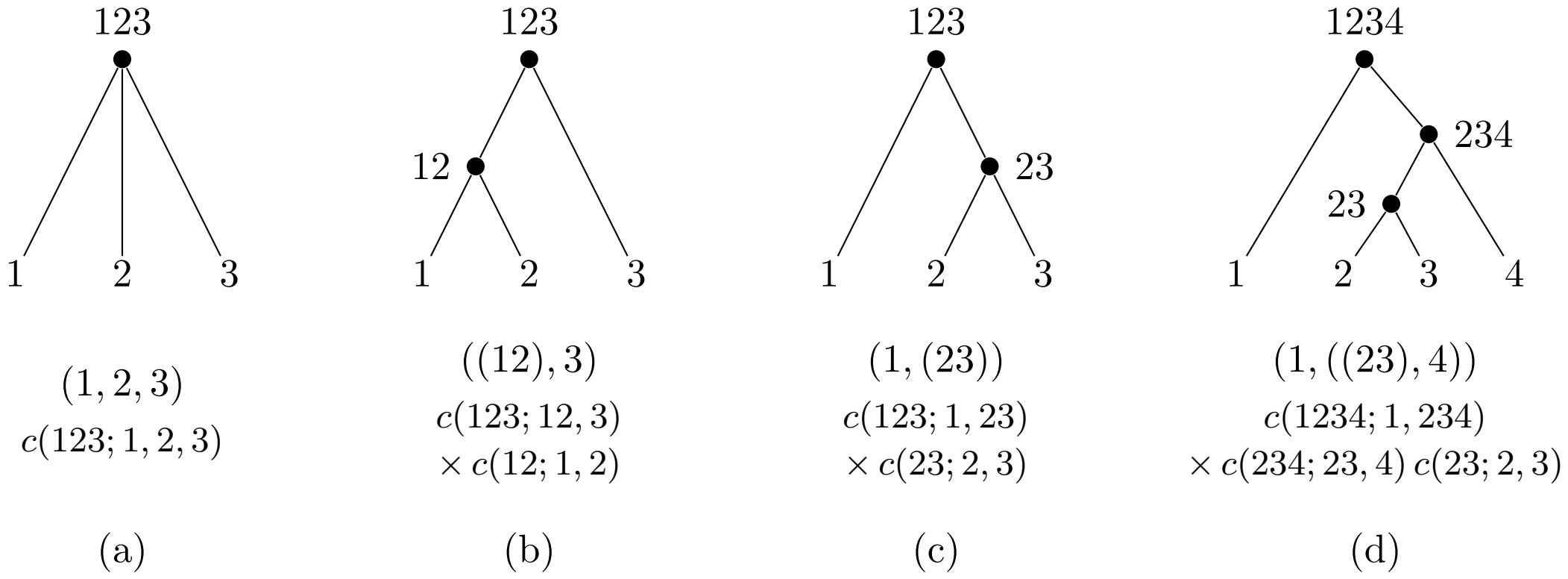
\begin{figure}[t]
\centering
\begin{tikzpicture}[
  int/.style={circle,fill=black,inner sep=1.6pt},
  leaf/.style={inner sep=1pt},
  lab/.style={font=\small},
  every node/.append style={font=\small},scale=0.95]
\begin{scope}[xshift=0cm]
  \node[int,label=above:{$123$}] (r) at (0,0) {};
  \node[leaf] (l1) at (-1,-2) {$1$};
  \node[leaf] (l2) at (0,-2) {$2$};
  \node[leaf] (l3) at (1,-2) {$3$};
  \draw (r)--(l1); \draw (r)--(l2); \draw (r)--(l3);
  \node[align=center] at (0,-3.3) {$(1,2,3)$\\[2pt] \footnotesize$c(123;1,2,3)$};
  \node at (0,-4.6) {(a)};
\end{scope}
\begin{scope}[xshift=3.8cm]
  \node[int,label=above:{$123$}] (r) at (0,0) {};
  \node[int,label=left:{$12$}] (v) at (-0.5,-1) {};
  \node[leaf] (l1) at (-1,-2) {$1$};
  \node[leaf] (l2) at (0,-2) {$2$};
  \node[leaf] (l3) at (1,-2) {$3$};
  \draw (r)--(v); \draw (v)--(l1); \draw (v)--(l2); \draw (r)--(l3);
  \node[align=center] at (0,-3.3) {$((12),3)$\\[2pt] \footnotesize$c(123;12,3)$\\ \footnotesize$\times\, c(12;1,2)$};
  \node at (0,-4.6) {(b)};
\end{scope}
\begin{scope}[xshift=7.6cm]
  \node[int,label=above:{$123$}] (r) at (0,0) {};
  \node[int,label=right:{$23$}] (v) at (0.5,-1) {};
  \node[leaf] (l1) at (-1,-2) {$1$};
  \node[leaf] (l2) at (0,-2) {$2$};
  \node[leaf] (l3) at (1,-2) {$3$};
  \draw (r)--(l1); \draw (r)--(v); \draw (v)--(l2); \draw (v)--(l3);
  \node[align=center] at (0,-3.3) {$(1,(23))$\\[2pt] \footnotesize$c(123;1,23)$\\ \footnotesize$\times\, c(23;2,3)$};
  \node at (0,-4.6) {(c)};
\end{scope}
\begin{scope}[xshift=11.6cm]
  \node[int,label=above:{$1234$}] (r) at (0,0) {};
  \node[int,label=right:{$234$}] (v1) at (0.6,-0.7) {};
  \node[int,label=left:{$23$}] (v2) at (0.25,-1.35) {};
  \node[leaf] (l1) at (-1.2,-2) {$1$};
  \node[leaf] (l2) at (-0.2,-2) {$2$};
  \node[leaf] (l3) at (0.6,-2) {$3$};
  \node[leaf] (l4) at (1.4,-2) {$4$};
  \draw (r)--(l1); \draw (r)--(v1); \draw (v1)--(v2); \draw (v1)--(l4);
  \draw (v2)--(l2); \draw (v2)--(l3);
  \node[align=center] at (0.1,-3.3) {$(1,((23),4))$\\[2pt] \footnotesize$c(1234;1,234)$\\ \footnotesize$\times\, c(234;23,4)\,c(23;2,3)$};
  \node at (0.1,-4.6) {(d)};
\end{scope}
\end{tikzpicture}
\caption{Planar rooted trees and the corresponding nested bracketings. Filled dots are internal vertices, each labelled by the consecutive group of leaves below it; the vertex at the top is the root. The children of a vertex are the vertices or leaves directly below it, and they form a split of its group. (a)--(c): the three trees in $\mathcal T(123)$, with the product of node factors that each contributes to $S(123)$ in \eqref{eq:S-trees}. In (b) the root $123$ has the children $(12,3)$, and the internal vertex $12$ has the children $(1,2)$: particles $1$ and $2$ first merge into a gluon $12$, which then merges with $3$. (d): one of the eleven trees in $\mathcal T(1234)$, illustrating deeper nesting.}
\label{fig:trees}
\end{figure}

\paragraph{Explicit solution: planar trees.} The recursion \eqref{eq:S-recursion} can be solved explicitly. Its solution is a sum over \emph{planar rooted trees} whose leaves are the particles of $P$ in their colour order, and whose internal vertices have at least two children each. Equivalently, such trees are the nested bracketings of the word $P$ into consecutive groups; examples are shown in Figure~\ref{fig:trees}. We denote the set of these trees by $\mathcal T(P)$, and the set of internal vertices of a tree $T$ by $T_{\rm int}$. Each internal vertex $v$ of a tree $T\in\mathcal T(P)$ corresponds to the consecutive group of leaves below it, which we also denote by $v$, and its children $v_1,\dots,v_m$, $m\geq2$, form a split of this group. The root corresponds to $P$ itself. To every internal vertex we assign the local factor
\begin{align}\label{eq:node-factor}
    c_T(v):=w_f(v_1,\dots,v_m)\,\chi(v_1,\dots,v_m),
\end{align}
the merging weight times the chain of its children, which depends only on the momenta of the group $v$ and of its children in $T$. The solution of \eqref{eq:S-recursion} is then
\begin{align}\label{eq:S-trees}
    S(P)=\sum_{T\in\mathcal T(P)}\ \prod_{v\in T_{\rm int}}c_T(v).
\end{align}
For a single particle, $\mathcal T(i)$ consists of the tree with one vertex and no internal vertices, and \eqref{eq:S-trees} gives $S(i)=1$ (the empty product). For a longer word we use induction on its length. We group the trees in $\mathcal T(P)$ according to the children $(P_1,\dots,P_N)$ of the root, which form a split of $P$ with $N\ge2$. The root contributes the factor $c_T(P)=w_f(P_1,\dots,P_N)\,\chi(P_1,\dots,P_N)$. The rest of the tree consists of an independent choice of a tree in each $\mathcal T(P_i)$, so by the induction hypothesis the product over the remaining internal vertices, summed over these choices, gives $\prod_i S(P_i)$. The sum over the splits then reproduces the right-hand side of \eqref{eq:S-recursion}, which proves \eqref{eq:S-trees}. In other words, each internal vertex of a tree records one application of the recursion.

Formula \eqref{eq:S-trees} gives the merged coefficients, and hence by \eqref{eq:YM-current-S} the full current, in closed form: each node factor $c_T(v)$ is an explicit function of the spinors and energies of the group $v$ and of its children, and $S(P)$ is a finite sum over a known set of trees. Inserting \eqref{eq:S-trees} into \eqref{eq:YM-current-S}, the full current becomes
\begin{align}\label{eq:YM-planar-trees}
    \phi_{1\dots n}=\prod_{i=1}^n\hat\Phi(i)\sum_{T\in\mathcal T(1\dots n)}\bigg(\prod_{v\neq\text{root}}c_T(v)\bigg)\,\chi(r_1,\dots,r_m)\Big(\mathcal E_{r_1,\dots,r_m}+w_f(r_1,\dots,r_m)\,\mathcal E_{1\dots n}\Big),
\end{align}
where $r_1,\dots,r_m$ are the children of the root. Each tree contributes one unmerged term, with the plane wave of the children of the root, and one share of the fully merged term, equal to $\prod_i\hat\Phi(i)\prod_{v}c_T(v)\,\mathcal E_{1\dots n}$, with the product now including the root.

Each internal vertex represents a merging event, in which a group of particles is replaced by a single on-shell gluon, and $c_T(v)$ is the amplitude of this event. The number of trees in $\mathcal T(1\dots n)$ is given by the little Schr\"oder numbers, $1,1,3,11,45,197$ for $n=1,\dots,6$. For the Dirichlet condition every node factor is $c_T(v)=-\chi(v_1,\dots,v_m)$, and for $f=0$ it is $-\chi(v_1,\dots,v_m)\,(k_{v_1,\dots,v_m}+k_v)/(2k_v)$. In flat space there is no boundary and hence no merging: only the tree with a single internal vertex is present, its merged term is absent, and \eqref{eq:YM-planar-trees} reduces to the flat-space all-plus current. We are not aware of a further resummation of \eqref{eq:S-trees}: since each merged group carries its own spinor $|P\rangle$, the chains at different vertices do not combine, even for the Dirichlet condition. For example, $S(12)=w_f(1,2)\,Q^{-1}_{1,2}$, and for the Dirichlet condition
\begin{align}
    S(123)=\big(-Q^{-1}_{1,2}Q^{-1}_{2,3}\big)+\big(-Q^{-1}_{1,2}\big)\big(-Q^{-1}_{12,3}\big)+\big(-Q^{-1}_{2,3}\big)\big(-Q^{-1}_{1,23}\big),
\end{align}
one term for each of the three trees of Figure~\ref{fig:trees}(a)--(c). The formula \eqref{eq:YM-planar-trees} is the colour-ordered counterpart of the spanning-tree formula for gravity in Section~\ref{sec:SDGR}: in both cases the current is a sum over trees with local weights.

\paragraph{Example: the 3-current.} To illustrate how this works, consider the word $123$. It has four splits, $(1,2,3)$, $(12,3)$, $(1,23)$ and $(123)$, and by \eqref{eq:YM-current-S} the current is
\begin{align}\label{eq:YM-3current}
    \phi_{123}=\hat\Phi(1)\hat\Phi(2)\hat\Phi(3)\Big(&\chi(1,2,3)\,\mathcal E_{1,2,3}+\chi(12,3)\,S(12)\,\mathcal E_{12,3}\nonumber\\
    &+\chi(1,23)\,S(23)\,\mathcal E_{1,23}+S(123)\,\mathcal E_{123}\Big).
\end{align}
The four plane waves carry the same boundary momentum $\Vec k_1+\Vec k_2+\Vec k_3$, but decay at four different rates,
\begin{align}
    k_{1,2,3}=k_1+k_2+k_3,\quad k_{12,3}=k_{12}+k_3,\quad k_{1,23}=k_1+k_{23},\quad k_{123}=|\Vec k_1+\Vec k_2+\Vec k_3|,
\end{align}
with $k_{1,2,3}\geq k_{12,3},k_{1,23}\geq k_{123}$ by the triangle inequality. The four terms have the following interpretation.
\begin{itemize}
\item The first term is the flat-space current: $\chi(1,2,3)\,\hat\Phi(1)\hat\Phi(2)\hat\Phi(3)$ is the Parke--Taylor-type factor, and it multiplies the product of the three external plane waves. It is the only term present in flat space.
\item In the second term, particles $1$ and $2$ have merged into a single gluon with momentum $\Vec k_1+\Vec k_2$ and energy $k_{12}$, which then interacts with particle $3$ exactly as an external particle would. The chain contains the spinors of the merged gluon,
\begin{align}
    \chi(12,3)=Q^{-1}_{12,3}=\frac{\braket{q|12}\braket{3q}}{\braket{12|3}},
\end{align}
and it is multiplied by the merged coefficient of the pair, which by the recursion \eqref{eq:S-recursion}, or directly from the 2-current \eqref{eq:YM-2current-a}, is
\begin{align}
    S(12)=w_f(1,2)\,\chi(1,2)=c(12;1,2).
\end{align}
Here and below we indicate the children of each vertex after a semicolon in the node factors \eqref{eq:node-factor}.
\item The third term is the same with particles $2$ and $3$ merged, and with the merged coefficient $S(23)=w_f(2,3)\,\chi(2,3)$, which is the node factor $c(23;2,3)$.
\item The last term is the fully merged gluon, created by the boundary at this step. By \eqref{eq:S-recursion}, its coefficient collects the boundary terms of the three preceding terms, each with its own weight:
\begin{align}
    S(123)&=w_f(1,2,3)\,\chi(1,2,3)+w_f(12,3)\,\chi(12,3)\,S(12)+w_f(1,23)\,\chi(1,23)\,S(23)\nonumber\\
    &=c(123;1,2,3)+c(123;12,3)\,c(12;1,2)+c(123;1,23)\,c(23;2,3).
\end{align}
\end{itemize}
The second line is \eqref{eq:S-trees}: its three terms correspond to the three trees in $\mathcal T(123)$, shown in Figure~\ref{fig:trees}(a)--(c), namely the tree whose root has the children $(1,2,3)$, and the two trees in which the root has the children $(12,3)$ or $(1,23)$, with one further internal vertex $12$ or $23$. Each term is the product of the node factors of the internal vertices of its tree. For the Dirichlet condition, where all the weights are $-1$, this gives the expression for $S(123)$ above, and the coefficient of the fully merged term in \eqref{eq:YM-3current} is minus the sum of the coefficients of the three unmerged terms. Since all four plane waves equal $e^{i(\Vec k_1+\Vec k_2+\Vec k_3)\cdot\Vec x}$ at $z=0$, the current then vanishes at the boundary, as it should.

\paragraph{Example: four particles.} For four particles there are eleven planar trees, corresponding to the nested bracketings
\begin{align*}
    &(1,2,3,4),\quad ((1,2),3,4),\quad (1,(2,3),4),\quad (1,2,(3,4)),\quad ((1,2,3),4),\quad (1,(2,3,4)),\\
    &((1,2),(3,4)),\quad (((1,2),3),4),\quad ((1,(2,3)),4),\quad (1,((2,3),4)),\quad (1,(2,(3,4))).
\end{align*}
Every pair of brackets is an internal vertex $v$. The group $v$ consists of all the particles inside the brackets, at any depth, while its children are the entries at the top level inside the brackets, separated by commas. Table~\ref{tab:YM-trees} lists, for four representative trees, the internal vertices, their children and the corresponding vertex factors in \eqref{eq:S-trees}. The weight of a tree is the product of its vertex factors; for instance, the last tree in the table contributes
\begin{align*}
    w_f(2,3)\,\chi(2,3)\;w_f(23,4)\,\chi(23,4)\;w_f(1,234)\,\chi(1,234)
\end{align*}
to $S(1234)$. Note that the children of the root of this tree are $(1,234)$ and not $(1,23,4)$. The group $23$ lies inside $234$, and it is a child of the middle vertex, not of the root.

\begin{table}[t]
\centering
\begin{tabular}{llll}
\hline
tree & internal vertex $v$ & children of $v$ & vertex factor\\
\hline
$(1,2,3,4)$ & $1234$ & $(1,2,3,4)$ & $w_f(1,2,3,4)\,\chi(1,2,3,4)$\\
\hline
$((1,2),3,4)$ & $12$ & $(1,2)$ & $w_f(1,2)\,\chi(1,2)$\\
 & $1234$ & $(12,3,4)$ & $w_f(12,3,4)\,\chi(12,3,4)$\\
\hline
$((1,2),(3,4))$ & $12$ & $(1,2)$ & $w_f(1,2)\,\chi(1,2)$\\
 & $34$ & $(3,4)$ & $w_f(3,4)\,\chi(3,4)$\\
 & $1234$ & $(12,34)$ & $w_f(12,34)\,\chi(12,34)$\\
\hline
$(1,((2,3),4))$ & $23$ & $(2,3)$ & $w_f(2,3)\,\chi(2,3)$\\
 & $234$ & $(23,4)$ & $w_f(23,4)\,\chi(23,4)$\\
 & $1234$ & $(1,234)$ & $w_f(1,234)\,\chi(1,234)$\\
\hline
\end{tabular}
\caption{Internal vertices, their children and the vertex factors of \eqref{eq:S-trees} for four of the eleven planar trees with leaves $1234$. For the Dirichlet condition all the weights are $w_f=-1$.}
\label{tab:YM-trees}
\end{table}

\subsection{Correlator}\label{sec:YM-correlator}
The process of turning the current into the correlator is equivalent to the LSZ reduction in flat space \cite{Gomez:2026sd}. We apply the appropriate kinetic operator $\Box$ to the current $\phi$, attach the final bulk-to-boundary propagator $\psi$, and finally integrate over the bulk point:
\begin{align}
    \mathcal{A}_{0;1\dots,n} = \int d^3\Vec x\int_0^\infty dz\,  \psi_0 \Box \phi_{1,\dots,n},
\end{align}
where we take the momentum of the $\psi$-leg to be $k_0$, with $\Vec k_0=-\sum_{i=1}^n\Vec k_i$ and $k_0=|\Vec k_0|=k_{1\dots n}$. The external $\phi$-legs describe positive-helicity gluons and the $\psi$-leg a negative-helicity one, so these are the analogues of the one-minus (all-but-one-plus) amplitudes.

\paragraph{Reduction of the current.} We use the current in the form \eqref{eq:YM-current-S}: the product of the normalisations of the external states times a sum over the splits of the word $1\dots n$, each term being a chain $\chi$ times the merged coefficients $S(P_j)$ of the blocks times a plane wave. The operator $\Box$ acts on each plane wave as multiplication by its invariant \eqref{eq:Box-def}. The fully merged term, with $N=1$, does not contribute, since its plane wave solves the free equation:
\begin{align}
    \Box\, \mathcal E_{1\dots n} = \Box_{1\dots n}\,\mathcal E_{1\dots n}=(k_{1\dots n}^2 - k_{1\dots n}^2)\,\mathcal E_{1\dots n} = 0,
\end{align}
just as the single-particle states do, its bispinor being null. Thus $\Box$ removes exactly the term created by the boundary at the last step, and only the unmerged terms, $N\ge2$, contribute; on these $\Box$ gives the factor $\Box_{P_1,\dots,P_N}$. With $\psi_0=\braket{q0}^2\mathcal E_0$, the product $\mathcal E_0\,\mathcal E_{P_1,\dots,P_N}=e^{i(\Vec k_0+\Vec k_N)\cdot\Vec x-(k_0+k_{P_1,\dots,P_N})z}$ is integrated over the bulk. The integral over $\Vec x$ gives the (omitted) delta function $\delta^3(\Vec k_0+\Vec k_N)$, and the integral over $z$ gives $\int_0^\infty dz\,e^{-(k_0+k_{P_1,\dots,P_N})z}=1/k_{0,P_1,\dots,P_N}$. The correlator is therefore
\begin{align}
    \mathcal{A}_{0;1\dots,n} = \braket{q0}^2\prod_{i=1}^n\hat\Phi(i)\sum_{\substack{\text{splits }(P_1,\dots,P_N)\\ N\ge2}} \frac{\Box_{P_1,\dots,P_N}}{k_{0,P_1,\dots,P_N}}\, \chi(P_1,\dots,P_N)\prod_{j=1}^N S(P_j).\label{YM-correlator}
\end{align}
Before simplifying this formula, let us note the meaning of its two factors. The denominator $k_{0,P_1,\dots,P_N}=k_0+k_{P_1,\dots,P_N}$ is the total energy of the term, the sum of the energy of the $\psi$-leg and the unmerged energy of the split. It comes from the integral over $z$, and it is the AdS remnant of the delta function of energy conservation of flat space. For the split into single particles it is the total energy $E_T:=k_{0,1,\dots,n}$, while for the splits with merged groups it is a partial energy, such as $k_0+k_{12}+k_3$. The numerator $\Box_{P_1,\dots,P_N}$ is the factor of LSZ reduction, the inverse of the last propagator. By \eqref{eq:Sigma-box}, it combines with the chain into $\Box_{P_1,\dots,P_N}\chi(P_1,\dots,P_N)=\sum_iX_{P_1,\dots,P_i|P_{i+1},\dots,P_N}\,\chi(P_1,\dots,P_i)\chi(P_{i+1},\dots,P_N)$, which is the vertex acting on the currents of the two parts of the split, that is, the flat-space current with its last propagator amputated. Written in this way, the term of the split into single particles contains an explicit factor $1/E_T$ multiplying a numerator that is regular at $E_T=0$, which makes this form convenient for the flat-space limit discussed below.

Since $k_0=k_{1\dots n}$ is the merged energy of all the $\phi$-legs, we have $\Box_{P_1,\dots,P_N}=(k_{P_1,\dots,P_N}-k_0)(k_{P_1,\dots,P_N}+k_0)$. The total-energy denominator $k_{0,P_1,\dots,P_N}=k_{P_1,\dots,P_N}+k_0$ therefore cancels in every term, and
\begin{align}\label{eq:YM-correlator-simple}
    \mathcal{A}_{0;1\dots,n} = \braket{q0}^2\prod_{i=1}^n\hat\Phi(i)\sum_{\substack{\text{splits }(P_1,\dots,P_N)\\ N\ge2}}\big(k_{P_1,\dots,P_N}-k_0\big)\,\chi(P_1,\dots,P_N)\prod_{j=1}^N S(P_j),
\end{align}
where $\prod_i\hat\Phi(i)\,\chi(P_1,\dots,P_N)\prod_jS(P_j)=\mathcal C(P_1,\dots,P_N)$ is the coefficient of the unmerged plane wave in \eqref{eq:YM-full-current}. This is the box cancellation of Section~\ref{sec:YM-2current} once more: the factor $\Box_N$ produced by $\Box$ acting on the current is cancelled, up to the factor $k_{P_1,\dots,P_N}-k_0$, by the $z$-integral of the final vertex.

\paragraph{Comparison with the merged amplitudes.} The formula \eqref{eq:YM-correlator-simple} has the same structure as the recursion \eqref{eq:S-recursion} for the merged coefficient $S(1\dots n)$ of the fully merged term:
\begin{align}
    S(1\dots n)&=\sum_{\substack{\text{splits }(P_1,\dots,P_N)\\ N\ge2}}w_f(P_1,\dots,P_N)\,\chi(P_1,\dots,P_N)\prod_{j=1}^NS(P_j),\nonumber\\
    \frac{\mathcal A_{0;1\dots n}}{\braket{q0}^2\prod_i\hat\Phi(i)}&=\sum_{\substack{\text{splits }(P_1,\dots,P_N)\\ N\ge2}}\big(k_{P_1,\dots,P_N}-k_0\big)\,\chi(P_1,\dots,P_N)\prod_{j=1}^NS(P_j).
\end{align}
The sums run over the same splits, with the same chains and the same products of merged coefficients of the blocks, and only the weight of each split is different: the merging weight $w_f(P_1,\dots,P_N)$ is replaced by $k_{P_1,\dots,P_N}-k_0$.
Both are obtained from the same unmerged terms of the current: the merged amplitude collects their boundary values at the last step of the recursion, while the correlator collects their overlap with the negative-helicity state $\psi_0$. In terms of the planar trees of Section~\ref{sec:YM-general}, inserting \eqref{eq:S-trees} for the blocks gives
\begin{align}\label{eq:YM-correlator-trees}
    \mathcal A_{0;1\dots n}=\braket{q0}^2\prod_{i=1}^n\hat\Phi(i)\sum_{T\in\mathcal T(1\dots n)}\big(k_{r_1,\dots,r_m}-k_0\big)\,\chi(r_1,\dots,r_m)\prod_{v\neq\text{root}}c_T(v),
\end{align}
where $r_1,\dots,r_m$ are the children of the root. The correlator is thus a sum over the same trees as the current, with the node factors $c_T(v)$ at all vertices other than the root, and with the root, where the $\psi$-leg is attached, carrying the factor $\braket{q0}^2(k_{r_1,\dots,r_m}-k_0)\,\chi(r_1,\dots,r_m)$ in place of $c_T(\text{root})$, and with the overall product of the normalisations of the external states. The dependence on the boundary condition enters only through the node factors below the root, that is, through the merged coefficients $S(P_j)$ of the blocks, which first appear at $n=3$.

\paragraph{Examples.} For $n=2$ there is a single tree, with no vertices below the root, and
\begin{align}
    \mathcal A_{0;12}=\braket{q0}^2\,\hat\Phi(1)\hat\Phi(2)\,\big(k_{1,2}-k_0\big)\,\chi(1,2)=\braket{q0}^2\,\frac{k_1+k_2-k_0}{\braket{q1}\braket{12}\braket{2q}},
\end{align}
for any $f$. For $n=3$ the three trees of Figure~\ref{fig:trees}(a)--(c) give
\begin{align}
    \mathcal A_{0;123}=\braket{q0}^2\,\hat\Phi(1)\hat\Phi(2)\hat\Phi(3)\Big(&\big(k_{1,2,3}-k_0\big)\,\chi(1,2,3)+\big(k_{12,3}-k_0\big)\,\chi(12,3)\,S(12)\nonumber\\
    &+\big(k_{1,23}-k_0\big)\,\chi(1,23)\,S(23)\Big),
\end{align}
with $S(12)=w_f(1,2)\,\chi(1,2)$ and $S(23)=w_f(2,3)\,\chi(2,3)$. The first term is the only one with a flat-space analogue; the other two describe a merged gluon $12$ or $23$ produced in the bulk, which then meets the remaining particle at the vertex where the $\psi$-leg is attached. For the Dirichlet boundary condition $S(12)=-Q^{-1}_{1,2}$, and the correlator is built from the factors $Q^{-1}$ alone,
\begin{align}
    \mathcal A_{0;123}\big|_{f=-1}=\braket{q0}^2\,\hat\Phi(1)\hat\Phi(2)\hat\Phi(3)\Big(&\big(k_{1,2,3}-k_0\big)\,Q^{-1}_{1,2}Q^{-1}_{2,3}-\big(k_{12,3}-k_0\big)\,Q^{-1}_{12,3}Q^{-1}_{1,2}\nonumber\\
    &-\big(k_{1,23}-k_0\big)\,Q^{-1}_{1,23}Q^{-1}_{2,3}\Big).
\end{align}
For the Dirichlet condition, \eqref{YM-correlator} reproduces the correlators of \cite{Gomez:2026sd}: we have checked agreement with their explicit four-point result numerically, at random kinematic points, with the reference spinor $q$ chosen to reproduce their light-cone gauge as described in the Introduction, and found agreement up to an overall sign convention.

\paragraph{Properties.} It is clear that the correlator \eqref{YM-correlator} does not vanish in general. This is in contrast to the vanishing amplitudes of flat-space SDYM. Another difference is that our correlator now contains merged momenta, instead of only the single momenta appearing in the flat-space solution. The correlator has singularities at vanishing partial energies, which come from the chains of merged blocks. For instance, by \eqref{eq:Box-forms} with $k_{1\dots n}=k_0$,
\begin{align}
    \braket{12|3}[12|3]=\Box_{12,3}=\big(k_{12,3}-k_0\big)\big(k_{12,3}+k_0\big),
\end{align}
so that, after analytic continuation of the energies, one of the brackets $\braket{12|3}$ or $[12|3]$ vanishes when the partial energy $k_{12}+k_3+k_0$ does. On the branch where $\braket{12|3}=0$, the chain $\chi(12,3)=\braket{q|12}\braket{3q}/\braket{12|3}$ in $\mathcal A_{0;123}$ has a simple pole. Finally, we note that because the boundary condition is imposed on the scalar $\phi$ rather than on a gauge-invariant quantity, the correlators \eqref{YM-correlator} depend on the reference spinor $q$; we return to this point in Section~\ref{sec:Discussion}.

\paragraph{Total-energy limit and single-minus amplitudes.} Flat-space amplitudes are encoded in the behaviour of the correlators at vanishing total energy $E_T=k_{0,1,\dots,n}$, which restores the conservation of the radial component of the momentum: the residue of the pole at $E_T=0$ gives the corresponding flat-space amplitude \cite{MaldacenaPimentel:2011,ArkaniHamed:2018boot,Heuveline:2026sdym}. The factor $k_{P_1,\dots,P_N}-k_0$ in \eqref{eq:YM-correlator-simple} is polynomial, but this does not mean that there is no such pole, because the spinor brackets also depend on the energies. The pole is made explicit by the form \eqref{YM-correlator}, in which the term of the split into single particles carries the factor $1/E_T$, with the numerator $\Box_{1,\dots,n}\,\chi(1,\dots,n)$ written as the amputated flat-space current as explained above. For $n=2$ this is the only term, its numerator is $\Box_{1,2}\,\chi(1,2)=X_{1|2}=\braket{q1}[12]\braket{2q}$, and \eqref{YM-correlator} gives directly the exact identity
\begin{align}\label{eq:A2-ET}
    \mathcal A_{0;12}=\braket{q0}^2\,\frac{k_1+k_2-k_0}{\braket{q1}\braket{12}\braket{2q}}=\frac{\braket{q0}^2\,[12]}{\braket{q1}\braket{2q}}\,\frac{1}{E_T}.
\end{align}
At $E_T=0$ the four-momentum is conserved, and for three null momenta either all the angle brackets or all the square brackets vanish. On the first branch the residue is non-zero: the spinors $|0\rangle,|1\rangle,|2\rangle$ are then proportional, the residue is independent of $q$, and up to an overall sign it equals $[12]^3/([20][01])$, the flat-space three-point amplitude with one negative-helicity gluon. On the second branch the residue vanishes. Both statements follow from momentum conservation exactly as in flat space. 

For $n\ge3$, the residue at $E_T=0$ vanishes for generic kinematics, in agreement with the vanishing of the flat-space single-minus amplitudes for generic momenta. We have checked this numerically for $n=3$ on complex kinematics: $E_T\,\mathcal A_{0;123}\to0$ linearly as $E_T\to0$, for several boundary conditions and for all choices of the branches of the merged energies $k_{12}$ and $k_{23}$. It has been shown recently, however, that the single-minus tree amplitudes are not zero but distributional: in Klein signature, or for complex momenta, they are supported on the half-collinear locus where $\braket{ij}=0$ for all pairs of particles, the support arising from the $i\epsilon$ prescriptions in the Parke--Taylor factors \cite{Guevara:2026gluon}; the same holds in gravity \cite{Guevara:2026graviton}. At three and four points, these amplitudes have been obtained from the total-energy limit of correlators of self-dual Yang--Mills theory in AdS$_4$ with Neumann boundary conditions, where the residue becomes singular on the half-collinear locus and must be regularised \cite{Heuveline:2026sdym}. Our correlators show the same phenomenon. For $n=3$, consider complex kinematics at a distance $\delta$ from the half-collinear locus, in the sense that all four spinors $|0\rangle,\dots,|3\rangle$ are within $O(\delta)$ of a common spinor. We find numerically that the value of $\mathcal A_{0;123}$ at $E_T=0$, which is finite for $\delta\neq0$, grows as $1/\delta$. The limits $E_T\to0$ and $\delta\to0$ therefore do not commute. In the double-scaling limit $E_T\to0$ with $E_T/\delta$ fixed, $E_T\,\mathcal A_{0;123}$ tends to a finite, non-zero value. Moreover, this value is independent of the boundary condition $f$ and of the reference spinor $q$, as befits flat-space data, although it depends on the branches chosen for the merged energies. Thus, while the pointwise flat-space limit of our correlators vanishes for $n\ge3$, their non-uniform behaviour near the half-collinear locus is the AdS counterpart of the distributional single-minus amplitudes. Extracting these amplitudes at all multiplicities from our closed-form correlators would require real kinematics of Klein type, with boundary momenta of signature $(1,2)$, and a careful treatment of the branches of the energies, which presumably supply the $i\epsilon$ prescriptions and sign functions of \cite{Guevara:2026gluon}. We leave this for future work.

\section{Self-dual gravity}\label{sec:SDGR}

\subsection{Action and field redefinition}\label{sec:GR-action}
We use the chiral, first-order formulation of self-dual gravity in which the basic field is an $SO(3)$ connection \cite{Krasnov:2016emc}. The action is
\begin{align}\label{SDGR-action-forms}
    S_{SDGR}[A,\psi] = \int \psi^{ij}\, F^i\wedge F^j ,\qquad F^i = dA^i + \frac{1}{2}\epsilon^{ijk}A^j \wedge A^k ,
\end{align}
where $A^i$, $i=1,2,3$, is an $SO(3)$ connection, $F^i$ is its curvature, and $\psi^{ij}$ is a symmetric traceless matrix of scalar fields, which plays the role of a Lagrange multiplier. Varying with respect to $\psi^{ij}$ gives the condition that the traceless part of $F^i\wedge F^j$ vanishes, $F^i\wedge F^j\propto\delta^{ij}$. For a non-degenerate connection this states that the curvature two-forms $F^i$ are, up to normalisation, a basis of the two-forms of one chirality for some metric, and that this metric is Einstein, with a non-zero cosmological constant, and has one of the two chiral halves of its Weyl curvature equal to zero. These are the self-dual Einstein metrics in the terminology of \cite{Krasnov:2016emc}. The action \eqref{SDGR-action-forms} is the self-dual truncation of the pure connection formulation of general relativity, in the same way as the SDYM action is a truncation of the Chalmers--Siegel action \cite{Krasnov:2016emc,Krasnov:2024qkh}.

\paragraph{Background and perturbation.} The theory \eqref{SDGR-action-forms} has no fixed background, and to set up perturbation theory we expand around EAdS$_4$. For this background the connection $A^i$ is the chiral (unprimed) part of the Levi-Civita spin connection, and its curvature is proportional to the two-forms $\Sigma^i$ of the corresponding chirality, $F^i=\Sigma^i$, with the normalisation of $\Sigma^i$ chosen so that the proportionality factor, set by the cosmological constant, is one (recall that we set the AdS radius to one). We write $A^i\to A^i+a^i$, so that
\begin{align}
    F^i \rightarrow \Sigma^i + d_A a^i + \frac{1}{2}\epsilon^{ijk} a^j \wedge a^k ,
\end{align}
where $d_A$ is the covariant exterior derivative with respect to the background connection. Inserting this into \eqref{SDGR-action-forms}, the term $\psi^{ij}\Sigma^i\wedge\Sigma^j$ vanishes, since $\Sigma^i\wedge\Sigma^j\propto\delta^{ij}$ and $\psi^{ij}$ is traceless, and we obtain
\begin{align}\label{SDGR-expanded-forms}
    S_{SDGR}[a,\psi] = \int \psi^{ij}\Big(&2\,\Sigma^i\wedge d_Aa^j + \epsilon^{jmn}\,\Sigma^i\wedge a^m\wedge a^n + d_Aa^i\wedge d_Aa^j\nonumber\\
    &+ \epsilon^{jmn}\,d_Aa^i\wedge a^m\wedge a^n+\frac14\epsilon^{imn}\epsilon^{jpq}a^m\wedge a^n\wedge a^p\wedge a^q\Big).
\end{align}
The first term is the kinetic term, and the others are interactions. The last, quintic, term vanishes identically. Indeed, the wedge product $a^m\wedge a^n\wedge a^p\wedge a^q$ involves four of the three one-forms $a^1,a^2,a^3$, so at least two of them coincide, and the product vanishes for any connection perturbation. The quartic term $\psi^{ij}\epsilon^{jmn}\,d_Aa^i\wedge a^m\wedge a^n$, on the other hand, does not vanish in general; it will vanish in the gauge that we use below.

\paragraph{Translation to spinor notation.} To use the spinor-helicity formalism, we need to translate \eqref{SDGR-expanded-forms} into spinor notation. Unlike in Yang--Mills theory, where the gauge index is unrelated to spacetime, this translation uses the background in an essential way. First, the background soldering form $e^{AA'}=e_\mu^{AA'}dx^\mu$ of Section~\ref{sec:Spinor-Helicity} allows us to decompose two-forms into the parts built from unprimed and from primed spinors,
\begin{align}\label{eq:2form-decomposition}
    e^{MM'}\wedge e^{NN'}&=\Sigma^{MN}\epsilon^{M'N'}+\bar\Sigma^{M'N'}\epsilon^{MN},\\
    \Sigma^{MN}&=\frac12\,e^{M}{}_{K'}\wedge e^{NK'},\qquad \bar\Sigma^{M'N'}=\frac12\,e_{K}{}^{M'}\wedge e^{KN'}.\nonumber
\end{align}
A general two-form $X=\frac12X_{MM'NN'}\,e^{MM'}\wedge e^{NN'}$ then decomposes as $X=X_{MN}\Sigma^{MN}+X_{M'N'}\bar\Sigma^{M'N'}$, with $X_{MN}=\frac12X_{MK'N}{}^{K'}$ and $X_{M'N'}=\frac12X_{KM'}{}^{K}{}_{N'}$. In our conventions the two-forms $\Sigma^{MN}$ are anti-self-dual and the $\bar\Sigma^{M'N'}$ are self-dual (Section~\ref{sec:YM-gauge}); in the gravity literature the roles are usually reversed, and the two-forms $\Sigma^i$ in \eqref{SDGR-action-forms} are called self-dual. To avoid confusion, we refer to the two parts as unprimed and primed. They are wedge-orthogonal, and
\begin{align}\label{eq:2form-wedge}
    X\wedge Y\propto\big(X_{MN}Y^{MN}-X_{M'N'}Y^{M'N'}\big)\,\mathrm{vol},
\end{align}
where the relative minus sign reflects the opposite signs of $\Sigma\wedge\Sigma$ and $\bar\Sigma\wedge\bar\Sigma$. Second, the background two-forms $\Sigma^i$ provide an isomorphism between the $SO(3)$ index and symmetric pairs of unprimed spinor indices: we identify $\Sigma^i$ with $\Sigma^{AB}$ of \eqref{eq:2form-decomposition}, and correspondingly
\begin{align}
    \psi^{ij}\ \rightarrow\ \psi^{ABCD}=\psi^{(ABCD)},\qquad a^i\ \rightarrow\ a^{AB}=a^{AB}{}_{MM'}\,e^{MM'},
\end{align}
where the tracelessness of $\psi^{ij}$ is the statement that $\psi^{ABCD}$ is totally symmetric, and the Lie bracket $\epsilon^{ijk}$ becomes the commutator of $2\times2$ matrices, $[a,a]^{AB}\propto a^{(A}{}_{E}\wedge a^{B)E}$. Third, since the background connection is the unprimed part of the spin connection, the covariant exterior derivative $d_A$ acting on $a^{AB}$ is the exterior derivative built from the Levi-Civita covariant derivative $\nabla$ of Section~\ref{sec:Spinor-Helicity}, acting on all the indices of $a^{AB}{}_{MM'}$: $(d_Aa)^{AB}{}_{MM'NN'}=2\nabla_{[MM'}a^{AB}{}_{NN']}$, where the antisymmetrisation is over the pairs of indices. Its unprimed and primed parts are
\begin{align}\label{eq:Da-parts}
    (d_Aa)^{AB}{}_{MN}=\nabla_{(M}{}^{K'}a^{AB}{}_{N)K'},\qquad (d_Aa)^{AB}{}_{M'N'}=\nabla_{K(M'}a^{AB\,K}{}_{N')},
\end{align}
up to signs fixed by the conventions.

We can now translate each term of \eqref{SDGR-expanded-forms}. In the kinetic term, $\Sigma^{AB}\wedge d_Aa^{CD}$ picks out the unprimed part of $d_Aa^{CD}$ by \eqref{eq:2form-wedge}, and contracting with $\psi_{ABCD}$ gives $\psi^{ABCD}\nabla_{AA'}a_{BCD}{}^{A'}$. Since $\psi$ is totally symmetric, only the totally symmetric part $a_{(BCD)A'}$ of the connection perturbation enters the kinetic term. This is the case $n=3$ of Section~\ref{sec:simplification}. In the same way, the second term gives a cubic vertex without derivatives, $\psi_{ABCD}\Sigma^{AB}\wedge[a,a]^{CD}$, and the third term gives a cubic vertex with two derivatives, $\psi_{ABCD}\,d_Aa^{AB}\wedge d_Aa^{CD}$, which by \eqref{eq:2form-wedge} involves both the unprimed and the primed parts \eqref{eq:Da-parts}. The fourth term of \eqref{SDGR-expanded-forms} is a quartic vertex, and the quintic term vanishes, as we have seen. The quartic vertex is proportional to $\psi_{ABCD}\,d_Aa^{AB}\wedge[a,a]^{CD}$, and it vanishes in the holomorphic gauge of Section~\ref{sec:GR-gauge}, since $[a,a]^{CD}\propto a^{(C}{}_{E}\wedge a^{D)E}$ contains the contraction $q_Eq^E=0$ when all the unprimed indices of $a$ are aligned with $q$. Since we will only work in this gauge, we drop the quartic vertex from now on. Altogether, up to normalisation constants that can be absorbed into $\psi$ and into the coupling constant, which we set to one,
\begin{align}\label{SDGR-action-spinor}
    S_{SDGR}[a,\psi] = \int \sqrt{g}\, \psi^{ABCD}\bigg(\nabla_{AA'}a_{BCD}{}^{A'} + \frac{1}{2}V_{ABCD}[a,a]\bigg),
\end{align}
where the cubic vertex is
\begin{align}\label{SDGR-vertex-spinor}
    V_{ABCD}[a,a]\propto (d_Aa)_{AB}{}^{M'N'}(d_Aa)_{CDM'N'}-(d_Aa)_{AB}{}^{MN}(d_Aa)_{CDMN}+c\,[a,a]_{ABCD},
\end{align}
with a constant $c$ fixed by the normalisations. Here $[a,a]_{ABCD}$ denotes the unprimed part of the two-form $[a,a]_{AB}$, and the quartic vertex has been dropped, as explained above. As we will see, in the gauge that we use the last term of \eqref{SDGR-vertex-spinor} vanishes, and the first two combine into a simple scalar vertex.

\paragraph{Field redefinition.} The kinetic term in \eqref{SDGR-action-spinor} is of the form \eqref{Action-partial-sqrtg} with $n=3$. The field redefinition \eqref{Field-redefinition} therefore reads
\begin{align}
    \Omega^{3}\psi^{ABCD}\rightarrow\psi^{ABCD},\qquad a_{(ABC)A'}\rightarrow a_{(ABC)A'},
\end{align}
that is, the connection perturbation is not rescaled. The action becomes
\begin{align}\label{SDGR-action-redefined}
    S_{SDGR}[a,\psi]=\int \psi^{ABCD}\bigg(\partial_{AA'}a_{BCD}{}^{A'} + \frac{\Omega}{2} V_{ABCD}[a,a]\bigg),
\end{align}
where the factor $\Omega$ is $\sqrt g\,\Omega^{-3}=\Omega^4\Omega^{-3}$. Unlike in Yang--Mills theory, the vertex is not invariant under the field redefinition. It acquires the explicit factor $\Omega$, and in addition it contains the covariant derivatives \eqref{eq:Da-parts}, which by \eqref{Cov-unprimed} and \eqref{Cov-primed} are $\Omega^{-1}\partial$ plus terms proportional to $\Upsilon$. This reflects the fact that self-dual gravity, unlike SDYM, is not conformally invariant. The kinetic term, on the other hand, is identical to the flat-space one, so that the free theory, and in particular the propagators, are as simple as in the Yang--Mills case.

\subsection{Linearised solutions}\label{sec:GR-linear}
The equations of motion of the kinetic term are
\begin{align}
    \partial_{(AA'}a_{BCD)}{}^{A'} = 0, \qquad \partial_{AA'}\psi^{(ABCD)} = 0 .
\end{align}
As in the Yang--Mills case, for each boundary momentum $\Vec k$ there are two modes, $e^{\pm kz}$.

\paragraph{Polarisations.} The solutions are
\begin{align}
    a_{ABCA'}^+ = \frac{q_Aq_Bq_C \Bar{k}_{A'}}{\braket{qk}^3}\,e^{i\Vec k\cdot\Vec x-kz},\qquad a_{ABCA'}^- = \frac{p_A p_Bp_Ck_{A'}}{\bra{p|\Upsilon}k]^3}\,e^{i\Vec k\cdot\Vec x+kz},\label{connection-sol}
    \\
    \psi_{ABCD}^- = k_Ak_Bk_Ck_D\,e^{i\Vec k\cdot\Vec x-kz}, \qquad \psi_{ABCD}^+ = \Bar{k}_A\Bar{k}_B\Bar{k}_C\Bar{k}_D\,e^{i\Vec k\cdot\Vec x+kz},\label{psi-GR-sol}
\end{align}
for any constant spinors $q_A$ and $p_A$, with the spinors of the growing modes defined as in Section~\ref{sec:YM-linear}. For instance, $\partial_{(A}{}^{A'}a^+_{BCD)A'}\propto k_{(A}q_Bq_Cq_{D)}\,\bar k^{A'}\bar k_{A'}=0$. Changing $q$ or $p$ changes $a^\pm$ by a linearised gauge transformation. The solutions \eqref{connection-sol} and \eqref{psi-GR-sol} are the gravitational counterparts of \eqref{gauge-sol} and \eqref{psi-YM-sol}: the decaying modes are the positive-helicity connection perturbation $a^+$ and the field $\psi^-$, which has the form of the unprimed part $\Psi_{ABCD}$ of the Weyl curvature of a negative-helicity graviton, while the opposite helicities are carried only by the growing modes. With the convention of Section~\ref{sec:YM-linear}, $a^+$ scales as $t^{-4}$ and $\psi^-$ as $t^{4}$ under the little-group rescaling, as states of helicity $+2$ and $-2$. The decaying modes coincide with the flat-space states of self-dual gravity in this formalism \cite{Krasnov:2016emc}. The discussion of the boundary value problem in Section~\ref{sec:YM-linear} applies without change: the operator in the linearised equations is a Dirac operator twisted by the bundle of symmetric products of three unprimed spinors, and the well-posed linear problem prescribes the positive-helicity part of the boundary data of $a$ and the negative-helicity part of that of $\psi$, in accordance with the APS conditions.

\subsection{Holomorphic gauge}\label{sec:GR-gauge}
As in the Yang--Mills case, we fix the gauge so that the connection perturbation is aligned with the reference spinor $q$. In the gravitational case all the indices of $a^{AB}{}_{MM'}$ are aligned:
\begin{align}\label{eq:GR-hol-ansatz}
    a^{AB}{}_{MM'} = q^Aq^Bq_M\,\partial_{M'}\phi,\qquad \text{equivalently}\qquad a_{(ABC)A'} = q_Aq_Bq_C\,\partial_{A'}\phi ,
\end{align}
where $\partial_{M'}=q^M\partial_{MM'}$ is the derivative \eqref{eq:del-primed} along the $\alpha$-planes of $q$, and $\phi$ is a scalar. The form index $M$ of the perturbation is proportional to $q_M$, so that, as in \eqref{eq:hol-gauge}, its $(0,1)$-part with respect to the complex structure $J_q$ vanishes, and the $SO(3)$ indices $AB$ are aligned with $q$ as well. The perturbation \eqref{eq:GR-hol-ansatz} is automatically totally symmetric in its unprimed indices, and its trace part vanishes. As in Section~\ref{sec:YM-gauge}, the parametrisation uses part of the gauge freedom, here the $SO(3)$ gauge transformations together with diffeomorphisms, and part of the field equations, which fix the remaining primed spinor $a_{M'}$ in $q_Aq_Bq_C\,a_{M'}$ to be of the form $\partial_{M'}\phi$. An equivalent parametrisation was used in \cite{Krasnov:2024qkh} to derive the version of Pleba\'nski's second heavenly equation that describes self-dual Einstein metrics with a cosmological constant from the action \eqref{SDGR-action-forms}. In flat space, it reduces to Pleba\'nski's original equation \cite{Plebanski:1975wn}. The positive-helicity polarisation \eqref{connection-sol} is of the form \eqref{eq:GR-hol-ansatz}, with all three reference spinors equal to $q$.

\paragraph{The action in the holomorphic gauge.} In the gauge \eqref{eq:GR-hol-ansatz}, the action \eqref{SDGR-action-redefined} simplifies considerably. The background enters through the spin connection in \eqref{Cov-unprimed} and \eqref{Cov-primed}, and $\Upsilon$ appears contracted with $q$ into
\begin{align}
    \Upsilon_{M'}:=q^M\Upsilon_{MM'},
\end{align}
in analogy with the notation $\partial_{M'}=q^M\partial_{MM'}$ of \eqref{eq:del-primed}.
\begin{itemize}
\item Exactly as in \eqref{eq:psi-box} for Yang--Mills theory, the kinetic term becomes
\begin{align*}
    \psi^{ABCD}\partial_{AA'}a_{BCD}{}^{A'}=-\psi\,\Box\phi .
\end{align*} Only the component $\psi=\psi^{ABCD}q_Aq_Bq_Cq_D$ of the Lagrange multiplier appears. The relative sign of the kinetic and interaction terms can again be absorbed into the sign of the coupling.
\item All the terms containing $[a,a]^{AB}\propto a^{(A}{}_{E}\wedge a^{B)E}$ vanish, since they contain the contraction $q_Eq^E=0$. This removes the last term of \eqref{SDGR-vertex-spinor}, and justifies dropping the quartic vertex in \eqref{SDGR-action-spinor}.
\item In the unprimed parts \eqref{eq:Da-parts} of $d_Aa$, the term with partial derivatives is proportional to $q^Aq^Bq_Mq_N\,\Box\phi$, by the same identity as in the kinetic term, and it drops out of the contraction $(d_Aa)_{AB}{}^{MN}(d_Aa)_{CDMN}$. The connection terms of the unprimed parts do not drop out, however. They are linear in $\Upsilon$ and in $\partial\phi$, and their contraction gives a term proportional to $(\Upsilon_{M'}\partial^{M'}\phi)^2$.
\item The primed parts are $(d_Aa)^{AB}{}_{M'N'}=q^Aq^B\,\big(\Omega^{-1}\partial_{M'}\partial_{N'}\phi+\dots\big)$, where the dots stand for terms linear in $\Upsilon_{M'}$. Their contraction gives the vertex \eqref{SDGR-vertex-phi} below, together with the same term $(\Upsilon_{M'}\partial^{M'}\phi)^2$ with the same coefficient. This term therefore cancels in the difference \eqref{SDGR-vertex-spinor}, and the vertex contains no term quadratic in $\Upsilon$.
\end{itemize}
Altogether, the action in the holomorphic gauge is
\begin{align}\label{SDGR-action-phi}
    S_{SDGR}[\phi,\psi] = \int \psi \bigg(\Box \phi + \frac{\Omega}{2} V[\phi,\phi]\bigg),\qquad \psi = \psi^{ABCD}q_Aq_Bq_Cq_D ,
\end{align}
with the vertex
\begin{align}\label{SDGR-vertex-phi}
    V[\phi,\phi] = \Omega^{-2}\,\partial_{M'}\partial_{N'}\phi\, \partial^{M'}\partial^{N'}\phi + 2 \Omega^{-1}\big(\Upsilon_{M'}\partial_{N'}\phi\, \partial^{M'}\partial^{N'}\phi + \partial_{M'}\partial_{N'}\phi\, \Upsilon^{M'}\partial^{N'}\phi\big).
\end{align}
The background enters the vertex only through the conformal factor $\Omega=1/z$ and the constant primed spinor $\Upsilon_{M'}$, and the flat-space limit is obtained for $\Omega\to1$ and $\Upsilon\to0$, where \eqref{SDGR-action-phi} becomes the flat-space action whose equation of motion is Pleba\'nski's second heavenly equation \cite{Plebanski:1975wn}. Since $\Omega V/2=\frac{z}{2}\,\partial\partial\phi\,\partial\partial\phi+(\text{terms without }z)$, the vertex is linear in $z$. This explicit dependence on $z$ is the main new feature of self-dual gravity compared to SDYM, and it is responsible for the powers of $z$ that appear in the currents below.

\paragraph{Relation to previous work.} The equation of motion following from \eqref{SDGR-action-phi} is the version of Pleba\'nski's second heavenly equation with a cosmological constant derived in \cite{Krasnov:2024qkh}, here written in the holomorphic gauge and in spinor notation. The vertex can also be written as a Poisson bracket dressed by the conformal factor,
\begin{align}
    V[\phi,\phi] = \Omega^{-6} \{\Omega^{2} \partial_{M'}\phi, \Omega^{2} \partial^{M'}\phi\},
\end{align}
with the bracket \eqref{eq:Poisson} of Section~\ref{sec:YM-gauge}, which makes the double-copy relation to the SDYM vertex manifest \cite{Lipstein:2023pih}. This form also fixes the vertex completely: the intermediate signs and normalisation constants in \eqref{eq:Da-parts} and \eqref{SDGR-vertex-spinor} play no role in what follows, and \eqref{SDGR-vertex-phi} agrees with the scalar equation of \cite{Krasnov:2024qkh}, up to the normalisation of the coupling constant. In flat space this reduces to the familiar form of the self-dual gravity vertex as the Poisson bracket of $\partial_{M'}\phi$ with $\partial^{M'}\phi$, the gravitational counterpart of $\{\phi,\phi\}=\partial_{M'}\phi\,\partial^{M'}\phi$ in SDYM \cite{Monteiro:2011pc}. Light-cone actions for self-dual gravity in AdS$_4$ were studied in \cite{Lipstein:2023pih,Chowdhury:2024dcy}, and the equation of motion used in \cite{Gomez:2026sd} is of the same form as the one following from \eqref{SDGR-action-phi}.

\subsection{Propagator and external states}\label{sec:GR-propagator}
The kinetic term in \eqref{SDGR-action-phi} is the same as in the Yang--Mills case, $\psi\,\Box\phi$, and we use the same holomorphic gauge. The bulk-to-bulk propagator is therefore the propagator $G_f$ of \eqref{eq:G-f}, with the same family of boundary conditions \eqref{eq:BC-f} imposed on the scalar $\phi$, and everything said about the boundary conditions in Section~\ref{sec:YM-propagators} applies here as well.

The only new feature is that, because the vertex \eqref{SDGR-vertex-phi} is linear in $z$, the sources on which the propagator acts contain powers of $z$ multiplying the plane waves. One way to deal with them is to compute the corresponding integrals directly, or equivalently to trade the powers of $z$ for derivatives with respect to the energies as is done in \cite{Gomez:2026sd}. We proceed differently. In Section~\ref{sec:GR-edge} we introduce an edge operator. It is a first-order differential operator in the spinor variables, which generates the powers of $z$ by acting on the plane waves. It changes the momenta only in the radial direction, so it leaves the boundary momentum, and hence the propagator $G_f(z,z';\Vec k)$, unchanged, and it commutes with the integral over $z$. As a result, the only integral that we need in gravity is again the basic one, in the form \eqref{eq:prop-action}.

\paragraph{External states.} As in Section~\ref{sec:YM-propagators}, the bulk-to-boundary propagators are the regular solutions \eqref{connection-sol} and \eqref{psi-GR-sol}, and only their normalisation needs to be fixed. For particle $i$, using \eqref{eq:D-on-E},
\begin{align}
    q_Aq_Bq_C\,\partial_{A'}\mathcal E_i=-\braket{qi}\,q_Aq_Bq_C\,\bar i_{A'}\,\mathcal E_i ,
\end{align}
so that the gauge \eqref{eq:GR-hol-ansatz} with $\phi\propto\mathcal E_i/\braket{qi}^4$ reproduces the polarisation $a^+$ of \eqref{connection-sol}, and the component $\psi=\psi^{ABCD}q_Aq_Bq_Cq_D$ of $\psi^-_{ABCD}=i_Ai_Bi_Ci_D\,\mathcal E_i$ is $\braket{qi}^4\mathcal E_i$. We take the external states to be
\begin{align}\label{eq:GR-external}
    \phi(i) = \Phi(i)\,\mathcal E_i,\quad \Phi(i)=\frac{1}{\braket{qi}^4}, \qquad\qquad \psi(j) = \braket{qj}^4\, \mathcal E_j .
\end{align}
With this normalisation $q_Aq_Bq_C\partial_{A'}\phi(i)=-a^+_{ABCA'}$. The overall sign is a convention: since the currents are multilinear in the external states, it only changes the $n$-current by $(-1)^n$, and we choose it so as to simplify the formulas below. As in the Yang--Mills case, the external states do not depend on $f$. All of the dependence on the boundary condition sits in the internal propagators. The external states carry the prescribed boundary data, while the responses generated by the interactions obey the boundary condition.

\subsection{Edge operator}\label{sec:GR-edge}
The vertex \eqref{SDGR-vertex-phi} contains an explicit factor of $z$, and as a result the currents of self-dual gravity contain powers of $z$ multiplying the plane waves. Powers of $z$ are awkward to carry through the recursion, because $z$ does not commute with the derivatives in the vertex, and because the integrals of the propagator against $z^m$ times a plane wave are more complicated than \eqref{Master-Integral-f}. The central idea of this section is to generate the powers of $z$ instead by a differential operator that acts only on the kinematic data. Such an operator commutes with all the operations in spacetime, and in particular with the integral over $z$, so that powers of $z$ never have to be integrated explicitly.

\paragraph{Definition.} To motivate the definition, recall that in flat space the factors that appear in the gravitational currents, along the edges of spanning trees, are the square brackets $[ij]$ \cite{Hasuwannakit:2025gmv}. In EAdS$_4$, the corresponding factor is accompanied by $z$. Now $z$ appears in the plane waves only through the energies, $\mathcal E=e^{i\Vec k\cdot\Vec x-k_{1,2,\dots}z}$, so a power of $z$ can be produced by differentiating with respect to the energies, provided that the boundary momentum is kept fixed. For a pair of particles $i,j$ we define the \emph{edge operator}
\begin{align}
    D_{i,j} = \Upsilon_{AA'}\Bar{j}^{A'} \frac{\partial}{\partial{i_A}} - \Upsilon_{AA'}\Bar{i}^{A'} \frac{\partial}{\partial{j_A}} = u_j \cdot \partial_i - u_i\cdot \partial_j ,\qquad u_{jA}:=\Upsilon_{AA'}\bar j^{A'}.\label{edge-operator}
\end{align}
It acts on functions of the unprimed spinors of particles $i$ and $j$, and it moves $i_A$ in the direction $u_{jA}$ and $j_A$ in the direction $-u_{iA}$, while the primed spinors $\bar i_{A'}$, $\bar j_{A'}$ are kept fixed. In particular, $D_{i,j}$ does not act on square brackets. The edge operator is antisymmetric, $D_{j,i}=-D_{i,j}$. Different edge operators commute with one another since the coefficients $u_i$ depend only on the primed spinors, on which no edge operator acts. When some of the particles are merged groups, the edge operator is defined in the same way, with the spinors $|P\rangle$, $|P]$ of the merged groups treated as independent variables.

\paragraph{Action on momenta.} Under $D_{i,j}$, the sum of the two null momenta changes by
\begin{align}
    D_{i,j}\big(i_A\bar i_{A'}+j_A\bar j_{A'}\big)=\Upsilon_{AB'}\big(\bar j^{B'}\bar i_{A'}-\bar i^{B'}\bar j_{A'}\big)\propto[ij]\,\Upsilon_{AA'},
\end{align}
where we used the Schouten identity for the antisymmetric combination in the primed indices. The change is along $\Upsilon$, that is, in the radial direction only. Thus the edge operator leaves the boundary momentum $\Vec k_i+\Vec k_j$ unchanged, and it changes only the sum of the energies. This is the key property. The rules for the action of $D_{i,j}$ on the basic objects are
\begin{align}
    &D_{i,j} \braket{q i} = \bra{q|\Upsilon}j],\qquad D_{i,j} \braket{q j} = -\bra{q|\Upsilon}i],\nonumber
    \\
    &D_{i,j}\bra{i|\Upsilon}i]  = D_{i,j}\bra{j|\Upsilon}j] = - [ij],\qquad
    D_{i,j}\braket{ij} = -\bra{i|\Upsilon}i] - \bra{j|\Upsilon}j] ,\label{D-rules}
\end{align}
and since $\bra{i|\Upsilon}i] = -2k_i$, we have $D_{i,j}k_i=D_{i,j}k_j=\frac12[ij]$, so that $D_{i,j}k_{i,j}=[ij]$. Acting on a plane wave $\mathcal E_{P_1,\dots,P_N}$ of a split, for two of its groups $P_i,P_j$, the edge operator therefore produces exactly one factor of $z$:
\begin{align}
    D_{P_i,P_j}\, \mathcal E_{P_1,\dots,P_N} = -z\,[P_iP_j]\, \mathcal E_{P_1,\dots,P_N}.\label{D-expo}
\end{align}
Let us spell out how the factor of $z$ arises. The plane wave of the split is
\begin{align*}
    \mathcal E_{P_1,\dots,P_N}=\exp\Big(i\Vec k_N\cdot\Vec x-k_{P_1,\dots,P_N}\,z\Big),\qquad k_{P_1,\dots,P_N}=\sum_{s=1}^Nk_{P_s},
\end{align*}
so it depends on the kinematic data only through the total boundary momentum $\Vec k_N$ and the unmerged energy. The coordinates $\Vec x$ and $z$ are not touched by the edge operator, which acts only on the spinors. Since $D_{P_i,P_j}$ does not change the total boundary momentum, as shown above, it does not act on the phase $e^{i\Vec k_N\cdot\Vec x}$. It also does not act on the energies of the other groups, which do not depend on the spinors of $P_i$ and $P_j$. It acts only on the energies $k_{P_i}$ and $k_{P_j}$. Writing these energies in spinor form, $k_{P}=-\frac12\bra{P|\Upsilon}P]$, the rules \eqref{D-rules} give $D_{P_i,P_j}k_{P_i}=D_{P_i,P_j}k_{P_j}=\frac12[P_iP_j]$. These follow from $D_{i,j}i_A=\Upsilon_{AA'}\bar j^{A'}$ and $D_{i,j}j_A=-\Upsilon_{AA'}\bar i^{A'}$, together with the fact that the contraction of two copies of $\Upsilon$ over the unprimed index is proportional to $\epsilon_{A'B'}$. Hence $D_{P_i,P_j}k_{P_1,\dots,P_N}=[P_iP_j]$, and since the edge operator is a first-order differential operator, the chain rule gives
\begin{align*}
    D_{P_i,P_j}\,e^{-k_{P_1,\dots,P_N}z}=-z\,\big(D_{P_i,P_j}k_{P_1,\dots,P_N}\big)\,e^{-k_{P_1,\dots,P_N}z}=-z\,[P_iP_j]\,e^{-k_{P_1,\dots,P_N}z},
\end{align*}
which is \eqref{D-expo}. In other words, the factor $z$ is the coefficient of the energy in the exponent of the plane wave, and the edge operator differentiates with respect to the energy at fixed boundary momentum. This is the precise sense in which $D_{i,j}$ replaces the factor $[ij]$ of flat space, together with the accompanying factor of $-z$. Note also that $D_{P_i,P_j}$ does not act on a merged plane wave $\mathcal E_P$ of a group $P$ containing $P_i$ and $P_j$, since $k_P=|\Vec k_P|$ depends only on the boundary momentum.

\paragraph{Commutation with the operations in spacetime.} Since the edge operator acts only on the kinematic data, it commutes with the derivatives $\partial_{MM'}$ and with multiplication by $z$. Moreover, since it does not change the boundary momentum, it does not act on the propagator $G_f(z,z';\Vec k)$, nor on the merged energy $k_P=|\Vec k_P|$ of any group containing both $i$ and $j$, nor on the merged plane wave $\mathcal E_P$. Hence it commutes with the integral over $z$:
\begin{align}\label{eq:D-commutes}
    D_{i,j}\int_0^\infty dz'\,G_f(z,z';\Vec k)\,F(z')=\int_0^\infty dz'\,G_f(z,z';\Vec k)\,D_{i,j}F(z').
\end{align}
As a consequence, if a source is written as a product of edge operators acting on plane waves with coefficients, the propagator can be applied first, using only \eqref{eq:prop-action}, and the edge operators afterwards. This is how we avoid integrating powers of $z$.

\paragraph{Relation to twistor theory.} The edge operator can be motivated by twistor theory, where the background enters through the infinity twistor, and the primed spinors and the derivatives with respect to the unprimed spinors are naturally combined into derivatives with respect to the twistor variables. A closely related operator appears in the formula of Adamo and Mason for the MHV graviton amplitudes with a cosmological constant \cite{AdamoMason:2013}. There, the matrix-tree theorem expresses the amplitude through a Hodges-type matrix whose off-diagonal entries, which in flat space contain the square brackets $[ij]$, become differential operators acting on the external wavefunctions, built from the infinity twistor contracted with derivatives with respect to the twistor variables. Our edge operators play the same role: they replace the square brackets on the edges of the spanning trees in flat space, and they reduce to multiplication by $[ij]$, up to the factor $-z$, on plane waves, by \eqref{D-expo}. We do not pursue the twistor description further here.

\paragraph{Relation to BCFW shifts.} The edge operator is the generator of a deformation of the kinematic data similar to the shifts used in the BCFW recursion \cite{Britto:2004ap,Britto:2005fq}. Since the coefficients $u_i,u_j$ in \eqref{edge-operator} depend only on the primed spinors, on which $D_{i,j}$ does not act, the flow it generates is exactly linear in its parameter $\varepsilon$:
\begin{align}\label{eq:D-shift}
    e^{\varepsilon D_{i,j}}:\qquad i_A\to i_A+\varepsilon\,\Upsilon_{AA'}\bar j^{A'},\qquad j_A\to j_A-\varepsilon\,\Upsilon_{AA'}\bar i^{A'},\qquad \bar i_{A'},\ \bar j_{A'}\ \text{fixed}.
\end{align}
As in BCFW, two particles are deformed linearly, and both remain on shell, since each momentum remains a product of an unprimed and a primed spinor. By the computation above, the sum of their momenta changes by a multiple of $\varepsilon[ij]\,\Upsilon$. The total boundary momentum $\Vec k_i+\Vec k_j$ is preserved, although the individual boundary momenta change. The energies are shifted as $k_{i,j}\to k_{i,j}+\varepsilon[ij]$. On a plane wave the finite shift is $e^{\varepsilon D_{i,j}}\mathcal E=e^{-\varepsilon z[ij]}\mathcal E$, a translation of the unmerged energy. There are two differences from the BCFW shift $|i]\to|i]+w|j]$, $|j\rangle\to|j\rangle-w|i\rangle$. First, the BCFW shift preserves the total four-momentum, while \eqref{eq:D-shift} preserves only the boundary momentum and changes the total energy. Second, the BCFW shift deforms one spinor of each chirality, while \eqref{eq:D-shift} deforms the unprimed spinors of both particles. The bispinor $\Upsilon$ provides the map from primed to unprimed spinors that makes this possible, the spinor $\Upsilon|j]$ playing the role of $|j\rangle$ in the BCFW shift. It is also different from the BCFW-type shifts used for AdS correlators in \cite{Raju:2012flat}, which deform the boundary momenta along null polarisation vectors and keep the energies fixed. Finally, the two constructions use the shift differently. The BCFW recursion uses the finite shift and Cauchy's theorem to reconstruct amplitudes from their factorisation poles, while we only use the infinitesimal generator to produce the powers of $z$. Since the finite shift \eqref{eq:D-shift} moves the total energy at fixed boundary momenta, it would be interesting to see whether the deformed correlators $e^{\varepsilon D_{i,j}}\mathcal A$ lead to a recursion of BCFW type for AdS$_4$ correlators.

\subsection{2-current}\label{sec:GR-2current}
\paragraph{The vertex on plane waves.} Inserting the perturbiner expansion into the equation of motion that follows from \eqref{SDGR-action-phi}, the current of a set of particles $W$ is
\begin{align}\label{eq:GR-recursion-integral}
    \phi_W(z)=\int_0^\infty dz'\,G_f(z,z';\Vec k_W)\sum_{\{U,V\}}\mathcal V[\phi_U,\phi_V](z'),
\end{align}
where the sum runs over the unordered splittings of $W$ into two non-empty subsets, $W=U\cup V$, and $\mathcal V$ is the symmetrised vertex $\Omega V$ of \eqref{SDGR-vertex-phi}. Unlike in Yang--Mills theory there is no colour ordering, so all subsets appear. On plane waves, the vertex is evaluated using \eqref{eq:D-on-E}, and one finds
\begin{align}\label{eq:GR-vertex-pw}
    \mathcal V[\mathcal E_I,\mathcal E_J]=X_{I|J}\big(zX_{I|J}+2(Y_I-Y_J)\big)\,\mathcal E_{I,J},\qquad Y_I=\sum_{i\in I}Y_i,\quad Y_i:=\braket{qi}\bra{q|\Upsilon}i] ,
\end{align}
where $\mathcal E_I$ and $\mathcal E_J$ may be plane waves of splits, in which case the sums run over their groups. Let us explain where the two terms come from. By \eqref{eq:D-on-E}, each $\partial_{M'}$ acting on a plane wave gives a primed spinor,
\begin{align}
    \partial_{M'}\mathcal E_I=-\kappa_{I\,M'}\,\mathcal E_I,\qquad \kappa_{I\,M'}:=\sum_{i\in I}\braket{qi}\,\bar i_{M'},
\end{align}
and the contraction of two such spinors is $\kappa_{I\,M'}\kappa_J{}^{M'}=\pm X_{I|J}$, by the definition of $X_{I|J}$, with a sign fixed by the conventions. The first term of \eqref{SDGR-vertex-phi} contains four derivatives, two acting on each plane wave, contracted pairwise between them, so it gives $(\kappa_{I\,M'}\kappa_J{}^{M'})^2=X_{I|J}^2$. It comes with the factor $\Omega^{-2}$ in \eqref{SDGR-vertex-phi}, and the vertex enters the action \eqref{SDGR-action-phi} multiplied by $\Omega$. Hence, the net factor is $\Omega\cdot\Omega^{-2}=\Omega^{-1}=z$. This is the origin of the factor of $z$ in \eqref{eq:GR-vertex-pw}: in flat space, where $\Omega=1$, the same term gives the flat-space vertex $X_{I|J}^2$. In EAdS$_4$, the conformal factors do not cancel because self-dual gravity is not conformally invariant, and the term in the vertex with the highest number of derivatives is multiplied by $z$. The terms with $\Upsilon_{M'}$ in \eqref{SDGR-vertex-phi} contain one derivative less. They come with the factor $\Omega^{-1}$, which cancels against the overall $\Omega$, so they contain no $z$. Each of them contains one contraction $\kappa_{I\,M'}\kappa_J{}^{M'}\propto X_{I|J}$ and one contraction of $\Upsilon_{M'}$ with $\kappa_I$ or $\kappa_J$, which gives $Y_I$ or $Y_J$ since $\Upsilon_{M'}\kappa_I{}^{M'}=\sum_{i\in I}\braket{qi}\,q^M\Upsilon_{MM'}\bar i^{M'}$ is $\sum_{i\in I}\braket{qi}\bra{q|\Upsilon}i]=Y_I$ up to a sign. After symmetrisation in $I$ and $J$, these terms give $2(Y_I-Y_J)X_{I|J}$. The vertex is symmetric under $I\leftrightarrow J$, since both $X_{I|J}$ and $Y_I-Y_J$ change sign under swapping.

\paragraph{The source as an edge operator.} For two particles, the source is $\mathcal V[\phi(1),\phi(2)]=X_{1|2}\big(zX_{1|2}+2(Y_1-Y_2)\big)\Phi(1)\Phi(2)\,\mathcal E_{1,2}$. The crucial observation is that it can be written as an edge operator acting on an expression without any $z$:
\begin{align}\label{eq:GR-2source-D}
    X_{1|2}\big(zX_{1|2}+2(Y_1-Y_2)\big)\Phi(1)\Phi(2)\,\mathcal E_{1,2}=-D_{1,2}\Big[\braket{q1}\braket{2q}X_{1|2}\,\Phi(1)\Phi(2)\,\mathcal E_{1,2}\Big].
\end{align}
To check this, note that $\braket{q1}\braket{2q}X_{1|2}\Phi(1)\Phi(2)=[12]/(\braket{q1}^2\braket{q2}^2)$. By \eqref{D-expo}, the edge operator acting on the plane wave gives $-z[12]$, which reproduces the term $zX_{1|2}^2\Phi(1)\Phi(2)$. By \eqref{D-rules}, acting on the prefactor it gives
\begin{align*}
    D_{1,2}\,\frac{1}{\braket{q1}^{2}\braket{q2}^{2}}=-\frac{2}{\braket{q1}^{2}\braket{q2}^{2}}\bigg(\frac{\bra{q|\Upsilon}2]}{\braket{q1}}-\frac{\bra{q|\Upsilon}1]}{\braket{q2}}\bigg),
\end{align*}
which reproduces the term with $2(Y_1-Y_2)$.

\paragraph{From $X$ to $\Box$.} The next step is the same as in Yang--Mills theory: we trade $X_{1|2}$ for $\Box_{1,2}$. Since $X_{1|2}=\braket{q1}[12]\braket{2q}$ and $\Box_{1,2}=\braket{12}[12]$, we have
\begin{align}
    X_{1|2}=\frac{\Box_{1,2}}{Q_{1,2}},\qquad Q_{1,2}=\frac{\braket{12}}{\braket{q1}\braket{2q}},
\end{align}
which is the two-particle case of the box identity \eqref{YM-identity}. The edge operator in \eqref{eq:GR-2source-D} comes with the extra factor $\braket{q1}\braket{2q}$, so that
\begin{align}\label{eq:GR-W12}
    \braket{q1}\braket{2q}\,X_{1|2}=W_{12}\,\Box_{1,2},\qquad W_{12}:=\frac{\braket{q1}\braket{2q}}{Q_{1,2}}=\frac{\braket{q1}^2\braket{2q}^2}{\braket{12}} .
\end{align}
The edge factor $W_{12}$ thus records the inverse factor $1/Q_{1,2}$ that is left behind when $X$ is replaced by $\Box$, dressed by the factors $\braket{q1}\braket{2q}$ supplied by the gravitational vertex. The source is
\begin{align}
    \mathcal V[\phi(1),\phi(2)]=D_{1,2}\Big[W_{12}\,\big(-\Box_{1,2}\big)\,\Phi(1)\Phi(2)\,\mathcal E_{1,2}\Big].
\end{align}
This is exactly the structure that we met in Yang--Mills theory, where $X_{1|2}=\Box_{1,2}\,\chi(1,2)$, with the chain $\chi(1,2)=Q^{-1}_{1,2}$. There the factor $1/Q_{1,2}$ is recorded by the chain $\chi(1,2)$, and here it is recorded by $W_{12}=\braket{q1}\braket{2q}\,\chi(1,2)$, which differs from the chain only by the factors $\braket{q1}\braket{2q}$. In both cases the source is proportional to $\Box_{1,2}$, in gravity inside an edge operator.

\paragraph{The 2-current.} By \eqref{eq:D-commutes}, we can apply the propagator first, using \eqref{eq:prop-action}, and the edge operator afterwards. The factor $-\Box_{1,2}$ cancels as in Yang--Mills theory, and
\begin{align}\label{eq:GR-2current}
    \phi_{12}=D_{1,2}\Big[W_{12}\,\Phi(1)\Phi(2)\,\Big(\mathcal E_{1,2}+w_f(1,2)\,\mathcal E_{12}\Big)\Big].
\end{align}
Here the edge operator acts on $w_f$ through the unmerged energy $k_{1,2}$, but not on $k_{12}$ or on $\mathcal E_{12}$, which depend only on the boundary momentum. Evaluating the edge operator with \eqref{D-rules} and using $W_{12}\Phi(1)\Phi(2)=1/(\braket{12}\braket{q1}^2\braket{q2}^2)$, the unmerged term is
\begin{align}
    \phi(1,2)=\frac{1}{\braket{12}\braket{q1}^2\braket{q2}^2}\bigg(-z[12]-\frac{2k_{1,2}}{\braket{12}}+\frac{2(Y_1-Y_2)}{\braket{q1}\braket{q2}}\bigg)\mathcal E_{1,2},
\end{align}
which contains the first power of $z$, while the merged term,
\begin{align}
    \phi(12)=\Phi(12)\,\mathcal E_{12},\qquad \Phi(12)=D_{1,2}\Big[W_{12}\,\Phi(1)\Phi(2)\,w_f(1,2)\Big],
\end{align}
contains no power of $z$. The merged term is therefore again a free positive-helicity solution, the plane wave of a single particle with momentum $\Vec k_1+\Vec k_2$ multiplied by a constant, exactly as in Yang--Mills theory. Equivalently, one can compute the 2-current by integrating the source with the explicit factor of $z$ directly and the result is the same.

\paragraph{Form of the 2-current.} In Yang--Mills theory we normalised the merged coefficients by the normalisations of their constituents. In gravity it is more convenient to separate the single-particle normalisation of the merged graviton from its amplitude, for a reason explained in Section~\ref{sec:GR-general}. We write $\hat\Phi(P):=1/\braket{qP}^4$ for the normalisation \eqref{eq:GR-external} of an external state with momentum $P$, and define the relative amplitude $a(P):=\braket{qP}^4\,\Phi(P)$, with $a(i)=1$. Then
\begin{align}\label{eq:GR-2current-a}
    \phi_{12}&=D_{1,2}\Big[W_{12}\,\hat\Phi(1)\hat\Phi(2)\,\mathcal E_{1,2}\Big]\,a(1)\,a(2)+\hat\Phi(12)\,a(12)\,\mathcal E_{12},\\
    a(12)&=\braket{q|12}^4\,D_{1,2}\Big[W_{12}\,\hat\Phi(1)\hat\Phi(2)\,w_f(1,2)\Big].\nonumber
\end{align}
This is the gravitational counterpart of \eqref{eq:YM-2current-a}: the chain $\chi(1,2)$ is replaced by the edge factor $W_{12}$ with the edge operator $D_{1,2}$ acting on it, and the merged graviton enters with its single-particle normalisation and a relative amplitude. The two particles $1,2$ are the vertices of the only tree with two vertices, and $\langle 1,2\rangle$ is its edge. This suggests the general form of the solution.

\paragraph{The relative amplitude of a merged pair.} The edge operator in $a(12)$ is easily evaluated. It acts on $W_{12}\hat\Phi(1)\hat\Phi(2)=1/(\braket{12}\braket{q1}^2\braket{q2}^2)$ as computed above for the unmerged term. On the weight through the unmerged energy we have $D_{1,2}w_f(1,2)=-(1+f)[12]/(2k_{12})$, since $D_{1,2}k_{1,2}=[12]$ and $k_{12}$ is not affected. Hence, the coefficient $a(12)$ is
\begin{align}\label{eq:GR-a12}
    a(12)=\frac{\braket{q|12}^4}{\braket{12}\braket{q1}^2\braket{q2}^2}\bigg[w_f(1,2)\bigg(\frac{2(Y_1-Y_2)}{\braket{q1}\braket{q2}}-\frac{2k_{1,2}}{\braket{12}}\bigg)-\frac{(1+f)\,[12]}{2k_{12}}\bigg].
\end{align}
For the Dirichlet condition the last term is absent and $w_f(1,2)=-1$, so that
\begin{align}
    a(12)\big|_{f=-1}=\frac{2\braket{q|12}^4}{\braket{12}\braket{q1}^2\braket{q2}^2}\bigg(\frac{k_{1,2}}{\braket{12}}-\frac{Y_1-Y_2}{\braket{q1}\braket{q2}}\bigg).
\end{align}
Unlike its Yang--Mills counterpart, $a(12)$ is not simply the weight times the flat-space coefficient. The edge operator also produces the terms with $k_{1,2}$ and $Y_i$, which are the curvature corrections of EAdS$_4$, and a term from the derivative of the weight for $f\neq-1$.

\subsection{General solution}\label{sec:GR-general}
\paragraph{Splits and trees.} In gravity there is no colour ordering. A split of a set of particles $W$ is a partition of $W$ into non-empty groups $P_1,\dots,P_N$, each of which is either a single particle or a merged group, and the order of the groups does not matter. For example, the set $\{1,2,3\}$ has five splits: $(1,2,3)$, $(12,3)$, $(13,2)$, $(23,1)$ and $(123)$. For a split $(P_1,\dots,P_N)$ we consider the spanning trees $T$ on the $N$ groups, that is, the connected graphs without cycles whose vertices are the groups; there are $N^{N-2}$ of them. To a tree we assign, generalising \eqref{eq:GR-W12}, the edge factor and the product of edge operators
\begin{align}\label{eq:GR-edge-factors}
    W_T:=\prod_{\langle m,n\rangle\in T}\frac{\braket{qP_m}\braket{P_nq}}{Q_{P_m,P_n}}=\prod_{\langle m,n\rangle\in T}\frac{\braket{qP_m}^2\braket{P_nq}^2}{\braket{P_mP_n}},\qquad D_T:=\prod_{\langle m,n\rangle\in T}D_{P_m,P_n}.
\end{align}
The edge factor is thus the product of the inverse factors $1/Q$ over the edges of the tree, dressed by the factors $\braket{qP_m}\braket{P_nq}$ that each vertex supplies. The edge factor $W_T$ is the gravitational counterpart of the chain $\chi(P_1,\dots,P_N)$ of Yang--Mills theory \eqref{eq:chi-def}, with the chain of factors $Q^{-1}$ replaced by a tree, and $W_T\prod_s\hat\Phi(P_s)$ plays the role of $\chi(P_1,\dots,P_N)\prod_s\hat\Phi(P_s)$.
Each edge factor is antisymmetric in $m,n$, as is the edge operator, so the product of the two does not depend on the orientation of the edge. In flat space, the gravitational current is a sum over such trees, with the factor $[P_mP_n]$ on each edge \cite{Hasuwannakit:2025gmv}; in EAdS$_4$ these factors are replaced by the edge operators.

\paragraph{The ansatz.} Motivated by \eqref{eq:GR-2current-a}, we claim that the current has the form
\begin{align}\label{eq:GR-current-a}
    \phi_W=\sum_{\substack{\text{splits }(P_1,\dots,P_N)\\ N\ge1}}\ \sum_{T}\ D_T\Big[W_T\prod_{s=1}^N\hat\Phi(P_s)\;\mathcal E_{P_1,\dots,P_N}\Big]\,\prod_{t=1}^Na(P_t),
\end{align}
where the second sum is over the spanning trees on the groups of the split. The edge operators act on everything inside the square brackets, as differential operators in the unprimed spinors of the groups, with the spinors $|P_s\rangle$ of merged groups treated as independent variables; the result is then evaluated at the physical kinematics. The relative amplitudes $a(P_t)$ are the constant coefficients of merged plane waves produced at earlier steps of the recursion, which factor out of every subsequent step, and they are not differentiated. This is also what the identity \eqref{eq:GR-vertex-lemma} below requires, since its proof uses the homogeneity of $H$ in the spinors of the groups. For $N=1$ there is a single tree, without edges, and the term is the fully merged one, $\hat\Phi(W)\,a(W)\,\mathcal E_W=\Phi(W)\,\mathcal E_W$. As in Yang--Mills theory, all the terms, including the fully merged one, take the same form, and the relative amplitude $a(W)$ is the only new datum at each multiplicity. It is fixed by the recursion
\begin{align}\label{eq:GR-aW-recursion}
    a(W)=\braket{qW}^4\sum_{\substack{\text{splits }(P_1,\dots,P_N)\\ N\ge2}}\ \sum_{T}\ D_T\Big[W_T\prod_{s=1}^N\hat\Phi(P_s)\;w_f(P_1,\dots,P_N)\Big]\,\prod_{t=1}^Na(P_t),
\end{align}
in which the edge operators act on the weight $w_f$ through the unmerged energy $k_{P_1,\dots,P_N}$.

\paragraph{The tree identity.} The flat-space identity \eqref{YM-identity} has a version for trees. For any spanning tree $T$ on the groups of a split,
\begin{align}
    \Box_{P_1,\dots,P_N} =\sum_{\langle P_i,P_j\rangle\in T} Q_{P_i,P_j}X_{I|J},\label{GR-identity}
\end{align}
where removing the edge $\langle P_i,P_j\rangle$ splits $T$ into two trees, with the sets of groups $I\ni P_i$ and $J\ni P_j$. To prove it, write $\Box_{P_1,\dots,P_N}=\sum_{a<b}\braket{P_aP_b}[P_aP_b]=\sum_{a<b}Q_{P_a,P_b}X_{P_a|P_b}$, as in the proof of \eqref{YM-identity}. For each pair $a,b$, there is a unique path in $T$ from $P_a$ to $P_b$, and the Schouten identity gives $Q_{P_a,P_b}=\sum Q_{P_i,P_j}$ over the edges of this path, oriented from $P_a$ to $P_b$. Exchanging the order of summation, each edge collects the pairs $a,b$ whose path passes through it, that is, the pairs with $P_a\in I$ and $P_b\in J$, which gives $X_{I|J}$. For a tree that is a chain, \eqref{GR-identity} reduces to \eqref{YM-identity}.

\paragraph{The vertex as an edge operator.} The generalisation of \eqref{eq:GR-2source-D} is the following identity. Let $I$ and $J$ be the sets of groups of two splits, with spanning trees $T_I$ and $T_J$, and let
\begin{align}
    H=W_{T_I}W_{T_J}\prod_{s\in I\cup J}\hat\Phi(P_s).
\end{align}
Then
\begin{align}\label{eq:GR-vertex-lemma}
    X_{I|J}\big(zX_{I|J}+2(Y_I-Y_J)\big)\,H\,\mathcal E_{I,J}=-\sum_{i\in I,\,j\in J}D_{i,j}\Big[\braket{qi}\braket{jq}\,X_{I|J}\,H\,\mathcal E_{I,J}\Big],
\end{align}
where $i$ and $j$ run over the groups of $I$ and $J$. The proof uses the following homogeneity property. Let $G$ be a function of the spinors of the groups in $J$ that depends on them only through the brackets $\braket{qj}$ and $\braket{jk}$, with $j,k\in J$, and that is homogeneous of total degree $h_J$ in these spinors. Then, for any spinor $u$,
\begin{align}\label{Lemma-2-identity}
    \sum_{j\in J} \braket{qj}\, u \cdot \partial_j\, G = h_J \braket{qu}\, G .
\end{align}
Indeed, since $u\cdot\partial_j\braket{qj}=\braket{qu}$, the operator on the left-hand side maps $\braket{qj}$ to $\braket{qu}\braket{qj}$, and by the Schouten identity it maps $\braket{jk}$ to $\braket{qj}\braket{uk}+\braket{qk}\braket{ju}=\braket{qu}\braket{jk}$. It thus acts on each bracket as multiplication by $\braket{qu}$, and on a product of brackets as $\braket{qu}$ times the total degree. Now consider the three places where the edge operators in \eqref{eq:GR-vertex-lemma} can act:
\begin{enumerate}
\item On the plane wave, by \eqref{D-expo}, they give $-z\sum_{i,j}\braket{qi}[ij]\braket{jq}=-zX_{I|J}$, which reproduces the term $zX_{I|J}^2$.
\item On the prefactor, by \eqref{D-rules}, $D_{i,j}\big[\braket{qi}\braket{jq}\big]=Y_i-Y_j$, and the sum over $i,j$ gives $|J|\,Y_I-|I|\,Y_J$, where $|I|$ is the number of groups in $I$.
\item On $X_{I|J}H$, which is homogeneous of degree $h_J=3(|J|-1)-4|J|+1=-|J|-2$ in the spinors of $J$ (from the edges of $T_J$, the normalisations $\hat\Phi$ and $X_{I|J}$), and similarly for $I$. Writing $D_{i,j}=u_j\cdot\partial_i-u_i\cdot\partial_j$ and using \eqref{Lemma-2-identity} with $\braket{qu_j}=\bra{q|\Upsilon}j]$, they give $\big(h_JY_I-h_IY_J\big)X_{I|J}H$.
\end{enumerate}
The terms with $Y$ combine into $(|J|+h_J)Y_I-(|I|+h_I)Y_J=-2(Y_I-Y_J)$, and \eqref{eq:GR-vertex-lemma} follows. The prefactor $\braket{qi}\braket{jq}$ is $Q_{i,j}$ times the edge factor $\braket{qi}\braket{jq}/Q_{i,j}$ of the new edge, so that, by the definition \eqref{eq:GR-edge-factors},
\begin{align}\label{eq:GR-edge-join}
    \braket{qi}\braket{jq}\,W_{T_I}W_{T_J}=Q_{i,j}\,W_{T},
\end{align}
where $T$ is the tree obtained by joining $T_I$ and $T_J$ by the edge $\langle i,j\rangle$. This is where the factor $Q_{i,j}$ needed for the tree identity \eqref{GR-identity} comes from, exactly as the factor $Q_{P_i,P_{i+1}}$ in \eqref{eq:PT-factorisation} comes from joining two chains $\chi$ in Yang--Mills theory.

\paragraph{Proof.} We proceed by induction on the number of particles in $W$, as in Section~\ref{sec:YM-general}. For a single particle, \eqref{eq:GR-current-a} is $\phi_i=\hat\Phi(i)\,\mathcal E_i=\Phi(i)\,\mathcal E_i$, the external state \eqref{eq:GR-external}. Assume that \eqref{eq:GR-current-a} holds for all proper subsets of $W$.
\begin{enumerate}
\item \emph{The source.} Insert \eqref{eq:GR-current-a} for $\phi_U$ and $\phi_V$ into $\sum_{\{U,V\}}\mathcal V[\phi_U,\phi_V]$. The relative amplitudes $a(P_t)$ of the groups do not depend on $\Vec x$ or $z$, so they factor out of the vertex. As stated after \eqref{eq:GR-current-a}, they are not acted on by the edge operators. Since the edge operators commute with the derivatives and with $z$, and act on disjoint sets of variables, the edge operators $D_{T_U}$ and $D_{T_V}$ can be taken outside the vertex, and the vertex acts on the plane waves by \eqref{eq:GR-vertex-pw}. A split of $U$ and a split of $V$ together form a split of $W$ with $N\ge2$, and the fully merged terms of $\phi_U$ and $\phi_V$ simply enter as single groups.
\item \emph{The vertex as an edge operator.} By \eqref{eq:GR-vertex-lemma} and \eqref{eq:GR-edge-join}, the source becomes
\begin{align}
    -\sum_{\{U,V\}}\sum_{T_U,T_V}D_{T_U}D_{T_V}\sum_{i\in I,\,j\in J}D_{i,j}\Big[Q_{i,j}\,X_{I|J}\,W_T\prod_s\hat\Phi(P_s)\,\mathcal E_{P_1,\dots,P_N}\Big]\prod_ta(P_t).
\end{align}
The data $\{U,V\}$, $T_U$, $T_V$ and the edge $\langle i,j\rangle$ are in one-to-one correspondence with a spanning tree $T$ on the groups of the split of $W$ together with one of its edges: removing the edge from $T$ recovers $T_U$, $T_V$ and the splitting $W=U\cup V$. Since the edge operators commute, $D_{T_U}D_{T_V}D_{i,j}=D_T$ for every edge of $T$.
\item \emph{The tree identity.} The sum over the edges of $T$ is then performed inside $D_T$, and by \eqref{GR-identity} it gives $\Box_{P_1,\dots,P_N}$. The source is
\begin{align}
    \sum_{\{U,V\}}\mathcal V[\phi_U,\phi_V]=\sum_{\substack{\text{splits}\\ N\ge2}}\sum_T D_T\Big[W_T\prod_s\hat\Phi(P_s)\,\big(-\Box_{P_1,\dots,P_N}\big)\,\mathcal E_{P_1,\dots,P_N}\Big]\prod_ta(P_t).
\end{align}
As in Yang--Mills theory, each term is proportional to the $\Box$ of its own plane wave.
\item \emph{The propagator.} By \eqref{eq:D-commutes}, the propagator can be applied inside $D_T$, and by \eqref{eq:prop-action} it maps $-\Box_N\,\mathcal E_N$ to $\mathcal E_N+w_f(P_1,\dots,P_N)\,\mathcal E_W$. The unmerged terms reproduce all the terms of \eqref{eq:GR-current-a} with $N\ge2$. The merged terms all carry the plane wave $\mathcal E_W$, on which the edge operators do not act, and their sum is the term with $N=1$, with $a(W)$ given by \eqref{eq:GR-aW-recursion}.
\end{enumerate}
This completes the induction. As in Yang--Mills theory, the ansatz closes under the recursion because of a flat-space identity \eqref{GR-identity}, and because of the action of the propagator \eqref{eq:prop-action}. The new ingredient in gravity is the edge operator, which turns the $z$-dependent vertex into the form \eqref{eq:GR-vertex-lemma}, and which commutes with the propagator. The boundary condition enters only through $w_f$ in \eqref{eq:GR-aW-recursion}.

\paragraph{Explicit solution.} As in Yang--Mills theory, the recursion \eqref{eq:GR-aW-recursion} can be solved explicitly. The relative amplitude $a(P)$ is a sum over rooted trees whose leaves are the particles of $P$ and whose internal vertices have at least two children each, now without any ordering of the children; equivalently, over the nested partitions of $P$. Each internal vertex $v$, identified with the group of leaves below it, carries the local factor
\begin{align}\label{eq:GR-node-factor}
    c(v):=\braket{qv}^4\sum_{T}D_T\Big[W_T\prod_{s}\hat\Phi(v_s)\;w_f(v_1,\dots,v_m)\Big],
\end{align}
where $v_1,\dots,v_m$ are its children and the sum is over the spanning trees on them. Denoting by $\mathcal N(P)$ the set of nested partitions of $P$, viewed as rooted trees, and by $\nu_{\rm int}$ the set of internal vertices of $\nu\in\mathcal N(P)$, the relative amplitudes are
\begin{align}\label{eq:GR-a-trees}
    a(P)=\sum_{\nu\in\mathcal N(P)}\ \prod_{v\in\nu_{\rm int}}c(v),
\end{align}
the gravitational counterpart of \eqref{eq:S-trees}. The proof is the same: grouping the nested partitions according to the children of the root, the root contributes the summand of \eqref{eq:GR-aW-recursion} for the corresponding split and tree sum, and the independent choices of nested partitions of the children give $\prod_ta(P_t)$ by induction. Since the edge operators in $c(v)$ act only on the spinors and energies of $v_1,\dots,v_m$, each node factor is an explicit function of the momenta of the group $v$ and of its children, and \eqref{eq:GR-a-trees} gives $a(P)$, and hence by \eqref{eq:GR-current-a} the full current, in closed form. The node factor of a vertex with two children is the relative amplitude of a merged pair, $c(12;1,2)=a(12)$, given explicitly by \eqref{eq:GR-a12}. In the merged term $\hat\Phi(P)\,a(P)\,\mathcal E_P$ of the current, the factor $\braket{qP}^4$ of the root cancels against the normalisation $\hat\Phi(P)$, so that the coefficient of the merged plane wave is given by the same sum with the product of $\braket{qv}^4$ taken over the internal vertices other than the root.

Note that the weight $w_f$ must be kept inside the square brackets, since the edge operators act on it through the unmerged energy $k_{v_1,\dots,v_m}$. Only for the Dirichlet condition, where $w_f=-1$, can it be taken out, and then $c(v)=-\braket{qv}^4\sum_TD_T\big[W_T\prod_s\hat\Phi(v_s)\big]$. Table~\ref{tab:GR-partitions} lists the nested partitions of $\{1,2,3\}$ and several of those of $\{1,2,3,4\}$, with their internal vertices, the children of each vertex, and the number of spanning trees in the corresponding node factor.

\begin{table}[t]
\centering
\begin{tabular}{lllcl}
\hline
nested partition & internal vertex $v$ & children of $v$ & trees & node factor\\
\hline
$(1,2,3)$ & $123$ & $(1,2,3)$ & $3$ & $c(123;1,2,3)$\\
\hline
$((1,2),3)$ & $12$ & $(1,2)$ & $1$ & $c(12;1,2)=a(12)$\\
 & $123$ & $(12,3)$ & $1$ & $c(123;12,3)$\\
\hline
\hline
$(1,2,3,4)$ & $1234$ & $(1,2,3,4)$ & $16$ & $c(1234;1,2,3,4)$\\
\hline
$((1,2),3,4)$ & $12$ & $(1,2)$ & $1$ & $c(12;1,2)$\\
 & $1234$ & $(12,3,4)$ & $3$ & $c(1234;12,3,4)$\\
\hline
$((1,2,3),4)$ & $123$ & $(1,2,3)$ & $3$ & $c(123;1,2,3)$\\
 & $1234$ & $(123,4)$ & $1$ & $c(1234;123,4)$\\
\hline
$(((1,2),3),4)$ & $12$ & $(1,2)$ & $1$ & $c(12;1,2)$\\
 & $123$ & $(12,3)$ & $1$ & $c(123;12,3)$\\
 & $1234$ & $(123,4)$ & $1$ & $c(1234;123,4)$\\
\hline
$((1,2),(3,4))$ & $12$ & $(1,2)$ & $1$ & $c(12;1,2)$\\
 & $34$ & $(3,4)$ & $1$ & $c(34;3,4)$\\
 & $1234$ & $(12,34)$ & $1$ & $c(1234;12,34)$\\
\hline
$((1,3),(2,4))$ & $13$ & $(1,3)$ & $1$ & $c(13;1,3)$\\
 & $24$ & $(2,4)$ & $1$ & $c(24;2,4)$\\
 & $1234$ & $(13,24)$ & $1$ & $c(1234;13,24)$\\
\hline
\end{tabular}
\caption{Nested partitions in gravity. Top: the nested partitions of $\{1,2,3\}$, where $((1,2),3)$ stands also for its two relabellings $((1,3),2)$ and $((2,3),1)$. Bottom: six of the $26$ nested partitions of $\{1,2,3,4\}$. The contribution of a nested partition to $a(P)$ in \eqref{eq:GR-a-trees} is the product of the node factors \eqref{eq:GR-node-factor} of its internal vertices, and the node factor of a vertex with $m$ children contains a sum over the $m^{m-2}$ spanning trees on them, whose number is given in the fourth column. The last nested partition has no planar counterpart, since its groups are not consecutive.}
\label{tab:GR-partitions}
\end{table} 

\paragraph{Relation to Yang--Mills theory.} The gravitational solution has the same structure as the Yang--Mills one, with the chains $\chi$ replaced by sums over spanning trees with edge factors $W_T$ and edge operators $D_T$. The merging hierarchy is described by nested partitions instead of planar trees, since there is no colour ordering. The numbers of nested partitions are $1,1,4,26,236,2752$ for $n=1,\dots,6$, compared with $1,1,3,11,45,197$ planar trees in Yang--Mills theory. Thus the currents of self-dual gravity are given by two levels of trees: nested partitions describe the merging of groups of particles, and spanning trees with edge operators describe the interactions of the groups at each level as in flat space.

In Yang--Mills theory, the normalisation of a block enters the recursion only as a multiplicative factor, so that the normalisations can be separated from the chains by normalising the merged coefficients by the normalisations of their constituents, \eqref{eq:S-def}, which leads to the simple node factors \eqref{eq:node-factor}. In gravity this is not possible directly. The normalisation $\hat\Phi(v)=1/\braket{qv}^4$ of a child appears inside the square brackets of the parent, where the edge operators act on it, while the factor $\braket{qv}^4$ of the vertex itself appears outside. The normalisations must be inside the square brackets, since the proof of \eqref{eq:GR-vertex-lemma} uses their homogeneity. The analogue of the Yang--Mills simplification is nevertheless obtained by conjugating the edge operators by the normalisations. We define the merged coefficients $S(P)$ as in \eqref{eq:S-def}, now with $\hat\Phi(i)=1/\braket{qi}^4$, and
\begin{align}\label{eq:GR-Dtilde}
    \tilde D_{P_m,P_n}:=\big(\hat\Phi(P_m)\hat\Phi(P_n)\big)^{-1}\circ D_{P_m,P_n}\circ\hat\Phi(P_m)\hat\Phi(P_n)=D_{P_m,P_n}+\frac{4\,(Y_{P_m}-Y_{P_n})}{\braket{qP_m}\braket{qP_n}},
\end{align}
with $Y_P=\braket{qP}\bra{q|\Upsilon}P]$ as in \eqref{eq:GR-vertex-pw}, and $\tilde D_T:=\prod_{\langle m,n\rangle\in T}\tilde D_{P_m,P_n}$. Substituting $a(P_t)=S(P_t)\prod_{i\in P_t}\hat\Phi(i)/\hat\Phi(P_t)$, the normalisations of the groups combine with the edge operators into $\tilde D_T$, and \eqref{eq:GR-current-a}, \eqref{eq:GR-aW-recursion} become
\begin{align}
    \phi_W&=\prod_{i\in W}\hat\Phi(i)\sum_{\substack{\text{splits }(P_1,\dots,P_N)\\ N\ge1}}\ \sum_T\tilde D_T\Big[W_T\,\mathcal E_{P_1,\dots,P_N}\Big]\prod_{t=1}^NS(P_t),\nonumber\\
    S(W)&=\sum_{\substack{\text{splits }(P_1,\dots,P_N)\\ N\ge2}}\ \sum_T\tilde D_T\Big[W_T\,w_f(P_1,\dots,P_N)\Big]\prod_{t=1}^NS(P_t),
\end{align}
the exact counterparts of \eqref{eq:YM-current-S} and \eqref{eq:S-recursion}. The explicit solution is then
\begin{align}
    S(P)=\sum_{\nu\in\mathcal N(P)}\ \prod_{v\in\nu_{\rm int}}\tilde c(v),\qquad \tilde c(v)=\sum_T\tilde D_T\Big[W_T\,w_f(v_1,\dots,v_m)\Big],
\end{align}
with node factors that contain no factors $\braket{qv}^4$, and the correlator \eqref{eq:GR-correlator} becomes the product of $\braket{q0}^4\prod_i\hat\Phi(i)$ with the same sum as in the recursion for $S$, the weight $w_f$ being replaced by $k_{P_1,\dots,P_N}-k_0$. In this form the gravitational formulas are obtained from the Yang--Mills ones by replacing the chain $\chi(P_1,\dots,P_N)$ by $\sum_T\tilde D_T[W_T\,\cdots]$. The conjugated operators are still first order, commute with one another, and commute with the propagator, since the added terms depend only on the spinors. However, they are no longer pure derivatives, and the identity \eqref{eq:GR-vertex-lemma} is most naturally stated with $D_T$. For this reason we have used the relative amplitudes $a(P)$ and the operators $D_T$ in the proof, and regard the form with $S(P)$ and $\tilde D_T$ as a reformulation.

\paragraph{Remarks.} Since each edge operator produces at most one factor of $z$, the unmerged term of a split with $N$ groups is a polynomial in $z$ of degree $N-1$ times the plane wave, while the merged terms contain no powers of $z$: each merged group is again a free positive-helicity solution. The current contains no poles of the type $1/\Box$. For the Dirichlet condition the weights $w_f=-1$ are constant, so that the edge operators act only on the spinor brackets in \eqref{eq:GR-aW-recursion}. 

\paragraph{Example: the 3-current.} To illustrate the structure, consider three particles $1,2,3$. There are five splits, and for each split the spanning trees on its groups:
\begin{itemize}
\item The split $(1,2,3)$ into single particles has three spanning trees, the three paths of length two, labelled by their middle vertex. For instance, the tree with middle vertex $2$ has the edges $\langle1,2\rangle$ and $\langle2,3\rangle$.
\item Each of the splits $(12,3)$, $(13,2)$ and $(23,1)$ into a merged pair and a single particle has a single tree, with one edge, between the merged group and the remaining particle.
\item The split $(123)$ has a single tree, without edges.
\end{itemize}
By \eqref{eq:GR-current-a}, the 3-current is therefore
\begin{align}\label{eq:GR-3current}
    \phi_{123}&=\sum_{T}D_T\big[W_T\,\hat\Phi(1)\hat\Phi(2)\hat\Phi(3)\,\mathcal E_{1,2,3}\big]\nonumber\\
    &\quad+D_{12,3}\Big[W_{12,3}\,\hat\Phi(12)\hat\Phi(3)\,\mathcal E_{12,3}\Big]\,a(12)+D_{13,2}\Big[W_{13,2}\,\hat\Phi(13)\hat\Phi(2)\,\mathcal E_{13,2}\Big]\,a(13)\nonumber\\
    &\quad+D_{23,1}\Big[W_{23,1}\,\hat\Phi(23)\hat\Phi(1)\,\mathcal E_{23,1}\Big]\,a(23)+\hat\Phi(123)\,a(123)\,\mathcal E_{123},
\end{align}
where the sum in the first line is over the three spanning trees on the particles $1,2,3$, with edges $\{12,23\}$, $\{12,13\}$ and $\{13,23\}$; for the first, $D_T[W_T\,\cdots]=D_{1,2}D_{2,3}[W_{12}W_{23}\,\cdots]$. Here $W_{ij}=\braket{qi}^2\braket{jq}^2/\braket{ij}$ is the edge factor \eqref{eq:GR-W12}, and $D_{12,3}$ and $W_{12,3}$ are the edge operator and the edge factor for the edge between the merged group $12$ and particle $3$, built from the spinors of $12$ and of $3$. The relative amplitudes of the merged pairs are given by the 2-current \eqref{eq:GR-2current-a}, for instance $a(12)=\braket{q|12}^4D_{1,2}\big[W_{12}\hat\Phi(1)\hat\Phi(2)\,w_f(1,2)\big]$, evaluated explicitly in \eqref{eq:GR-a12}. The relative amplitude of the fully merged graviton is given by \eqref{eq:GR-aW-recursion}, which collects the boundary terms of all the preceding terms, each with its own weight:
\begin{align}
    a(123)=\braket{q|123}^4\bigg(&\sum_{T}D_T\Big[W_T\,\hat\Phi(1)\hat\Phi(2)\hat\Phi(3)\,w_f(1,2,3)\Big]\nonumber\\
    &+D_{12,3}\Big[W_{12,3}\,\hat\Phi(12)\hat\Phi(3)\,w_f(12,3)\Big]\,a(12)\nonumber\\
    &+D_{13,2}\Big[W_{13,2}\,\hat\Phi(13)\hat\Phi(2)\,w_f(13,2)\Big]\,a(13)\nonumber\\
    &+D_{23,1}\Big[W_{23,1}\,\hat\Phi(23)\hat\Phi(1)\,w_f(23,1)\Big]\,a(23)\bigg),
\end{align}
where the first sum runs over the three trees of the split $(1,2,3)$. The four terms correspond to the four nested partitions of $\{1,2,3\}$: the one in which the three particles merge at once, and the three in which a pair merges first. In the notation \eqref{eq:GR-node-factor}, $a(123)=c(123;1,2,3)+c(123;12,3)\,c(12;1,2)+c(123;13,2)\,c(13;1,3)+c(123;23,1)\,c(23;2,3)$.

The powers of $z$ are generated by the edge operators acting on the plane waves. The terms of the split $(1,2,3)$ contain two edge operators, and hence powers of $z$ up to $z^2$, the terms of the splits with a merged pair contain one edge operator and powers up to $z$, and the fully merged term contains none. The highest power of $z$ in each unmerged term comes from all the edge operators acting on the plane wave, each producing $-z$ times a square bracket by \eqref{D-expo}. For the split $(1,2,3)$ this gives
\begin{align}
    z^2\,\Big(W_{12}W_{23}\,[12][23]+W_{12}W_{13}\,[12][13]+W_{13}W_{23}\,[13][23]\Big)\,\hat\Phi(1)\hat\Phi(2)\hat\Phi(3)\,\mathcal E_{1,2,3},
\end{align}
which is $z^2$ times the flat-space spanning-tree expression for the 3-current \cite{Hasuwannakit:2025gmv}. The lower powers of $z$ come from the edge operators acting on the edge factors and on the normalisations, and they are the corrections due to the curvature of EAdS$_4$. For the Dirichlet condition all the weights are $-1$, so that the edge operators do not act on them, and the coefficient of $\mathcal E_{123}$ is minus the sum of the values at $z=0$ of the coefficients of the unmerged plane waves. Since all the plane waves are equal at $z=0$, and the powers of $z$ vanish there, the current \eqref{eq:GR-3current} vanishes at the boundary, as it should.

\subsection{Correlator}\label{sec:GR-correlator}
As in Yang--Mills theory, the correlator with $n$ positive-helicity gravitons and one negative-helicity graviton is obtained by applying the kinetic operator to the current, attaching the bulk-to-boundary propagator of $\psi$, and integrating over the bulk point
\begin{align}
    \mathcal{A}_{0;1,\dots,n} = \int d^3\Vec x\int_0^\infty dz\,\psi_0\,\Box\,\phi_{1,\dots,n},\qquad \psi_0=\braket{q0}^4\,\mathcal E_0 ,
\end{align}
where the $\psi$-leg has the boundary momentum $\Vec k_0=-\sum_{i=1}^n\Vec k_i$ and the energy $k_0=|\Vec k_0|=k_{1\dots n}$.

\paragraph{Reduction of the current.} We use the current in the form \eqref{eq:GR-current-a}. Since the edge operators act only on the kinematic data, they commute with $\Box$, which acts on each plane wave inside the square brackets as multiplication by its invariant, $\Box\,\mathcal E_{P_1,\dots,P_N}=\Box_{P_1,\dots,P_N}\,\mathcal E_{P_1,\dots,P_N}$. As in Yang--Mills theory, the fully merged term, with $N=1$, does not contribute, since $\Box\,\mathcal E_{1\dots n}=0$. The edge operators also commute with the integral over $z$, by the argument of \eqref{eq:D-commutes}: they do not change the boundary momenta, and so they do not act on $\psi_0$ or on $k_0$. The integral over $z$ can therefore be done inside the square brackets, where it gives $\int_0^\infty dz\,e^{-(k_0+k_{P_1,\dots,P_N})z}=1/k_{0,P_1,\dots,P_N}$. Hence
\begin{align}
    \mathcal{A}_{0;1\dots n} = \braket{q0}^4\sum_{\substack{\text{splits }(P_1,\dots,P_N)\\ N\ge2}}\ \sum_T\ D_T\bigg[W_T\prod_{s=1}^N\hat\Phi(P_s)\;\frac{\Box_{P_1,\dots,P_N}}{k_{0,P_1,\dots,P_N}}\bigg]\prod_{t=1}^Na(P_t).\label{eq:GR-correlator-box}
\end{align}
As in Yang--Mills theory, the denominator of each term is its total energy, equal to $E_T$ for the split into single particles, and this form is the natural one for the total-energy limit. Each edge operator acting on $1/E_T$ raises the order of the pole by one, $D_e(1/E_T)=-[e]/E_T^2$.
Since $k_0$ is the merged energy of all the positive-helicity legs, $\Box_{P_1,\dots,P_N}=(k_{P_1,\dots,P_N}-k_0)(k_{P_1,\dots,P_N}+k_0)$. This relation holds not only at the physical values of the momenta but also along the deformations generated by the edge operators, since these do not change the boundary momentum. The total-energy denominator therefore cancels inside the square brackets, and
\begin{align}\label{eq:GR-correlator}
    \mathcal{A}_{0;1\dots n} = \braket{q0}^4\sum_{\substack{\text{splits }(P_1,\dots,P_N)\\ N\ge2}}\ \sum_T\ D_T\bigg[W_T\prod_{s=1}^N\hat\Phi(P_s)\;\big(k_{P_1,\dots,P_N}-k_0\big)\bigg]\prod_{t=1}^Na(P_t).
\end{align}
This is the box cancellation of Section~\ref{sec:YM-2current} once more, and \eqref{eq:GR-correlator} is the gravitational counterpart of \eqref{eq:YM-correlator-simple}. The edge operators can be evaluated further. By \eqref{D-rules}, an edge operator acting on $k_{P_1,\dots,P_N}-k_0$ gives the square bracket of its edge, $D_e(k_{P_1,\dots,P_N}-k_0)=[e]$, on which no further edge operator acts. Therefore
\begin{align}\label{eq:GR-correlator-expanded}
    D_T\Big[G\,\big(k_{P_1,\dots,P_N}-k_0\big)\Big]=\big(k_{P_1,\dots,P_N}-k_0\big)\,D_TG+\sum_{e\in T}[e]\,D_{T\setminus e}G,\qquad G=W_T\prod_s\hat\Phi(P_s),
\end{align}
where $D_{T\setminus e}$ is the product of the edge operators of all the edges except $e$. The correlator is thus linear in the unmerged energies of the splits, with coefficients obtained by acting with edge operators on the edge factors and normalisations.

\paragraph{Comparison with the merged amplitudes.} As in Yang--Mills theory, the formula \eqref{eq:GR-correlator} has the same structure as the recursion \eqref{eq:GR-aW-recursion} for the relative amplitude $a(1\dots n)$ of the fully merged graviton. The sums run over the same splits and trees, with the same edge factors and relative amplitudes, and only the weight of each split differs:
\begin{align*}
    a(1\dots n):\quad \braket{q|1\dots n}^4\,w_f(P_1,\dots,P_N),\qquad\qquad \mathcal A_{0;1\dots n}:\quad \braket{q0}^4\,\big(k_{P_1,\dots,P_N}-k_0\big).
\end{align*} In terms of the nested partitions of Section~\ref{sec:GR-general}, the correlator is therefore the sum over the nested partitions of $\{1,\dots,n\}$ of the products of the node factors $c(v)$ \eqref{eq:GR-node-factor} over the internal vertices below the root, with the root, where the $\psi$-leg is attached, carrying in place of $c(\text{root})$ the factor
\begin{align*}
    \braket{q0}^4\sum_TD_T\Big[W_T\prod_s\hat\Phi(r_s)\,\big(k_{r_1,\dots,r_m}-k_0\big)\Big],
\end{align*}
where $r_1,\dots,r_m$ are the children of the root. The boundary condition enters only through the node factors below the root, which first appear at $n=3$.

\paragraph{Examples.} For $n=2$ there is a single split with $N\ge2$ and a single tree, and \eqref{eq:GR-correlator-expanded} gives
\begin{align}\label{eq:GR-A3}
    \mathcal A_{0;12}=\frac{\braket{q0}^4}{\braket{12}\braket{q1}^2\braket{q2}^2}\bigg([12]+\big(k_{1,2}-k_0\big)\Big(-\frac{2k_{1,2}}{\braket{12}}+\frac{2(Y_1-Y_2)}{\braket{q1}\braket{q2}}\Big)\bigg),
\end{align}
for any boundary condition. Here we used the action of the edge operator $D_{1,2}$ on the product $W_{12}\hat\Phi(1)\hat\Phi(2)$, found in Section~\ref{sec:GR-2current}. For $n=3$, the splits and trees are those of \eqref{eq:GR-3current}, and
\begin{align}
    \mathcal A_{0;123}=\braket{q0}^4\bigg(&\sum_TD_T\Big[W_T\,\hat\Phi(1)\hat\Phi(2)\hat\Phi(3)\,\big(k_{1,2,3}-k_0\big)\Big]\nonumber\\
    &+D_{12,3}\Big[W_{12,3}\,\hat\Phi(12)\hat\Phi(3)\,\big(k_{12,3}-k_0\big)\Big]\,a(12)\nonumber\\
    &+D_{13,2}\Big[W_{13,2}\,\hat\Phi(13)\hat\Phi(2)\,\big(k_{13,2}-k_0\big)\Big]\,a(13)\nonumber\\
    &+D_{23,1}\Big[W_{23,1}\,\hat\Phi(23)\hat\Phi(1)\,\big(k_{23,1}-k_0\big)\Big]\,a(23)\bigg),
\end{align}
where the first sum runs over the three trees of the split $(1,2,3)$, and the relative amplitudes $a(ij)$ of the merged pairs are given explicitly in \eqref{eq:GR-a12}. For the Dirichlet condition, $a(12)=-\braket{q|12}^4D_{1,2}\big[W_{12}\hat\Phi(1)\hat\Phi(2)\big]$.

\paragraph{Comparison with \cite{Gomez:2026sd}.} For the Dirichlet condition, the three- and four-point correlators of self-dual gravity in AdS$_4$ were computed explicitly in \cite{Gomez:2026sd} (their equations (4.14) and (4.16)), in terms of energy derivatives and with energy denominators up to $1/E_{1,2,3,4}^3$. As explained in the Introduction, our correlators \eqref{eq:GR-A3} and $\mathcal A_{0;123}$ above agree with them, after removing the normalisations of the external states, $\braket{q0}^4$ and $\prod_i\braket{qi}^{-4}$, up to an overall sign, the same at three and four points. The agreement is non-trivial: our formula contains no energy denominators, and the poles of \cite{Gomez:2026sd} at vanishing total energy are hidden in the spinor brackets of the merged and unmerged momenta, as we now explain.

\paragraph{Total-energy limit.} As in Yang--Mills theory, the factors $k_{P_1,\dots,P_N}-k_0$ do not mean that the correlator has no pole at vanishing total energy $E_T=k_{0,1,\dots,n}$, since the brackets also depend on the energies. The poles are made explicit by the form \eqref{eq:GR-correlator-box}. For $n=2$, using $W_{12}\hat\Phi(1)\hat\Phi(2)\,\Box_{1,2}=[12]/(\braket{q1}^2\braket{q2}^2)$, the edge operator $D_{1,2}$ acts on the factor $1/(\braket{q1}^2\braket{q2}^2)$, as in Section~\ref{sec:GR-2current}, and on $1/E_T$, which gives
\begin{align}\label{eq:GR-A3-ET}
    \mathcal A_{0;12}=\frac{\braket{q0}^4\,[12]}{\braket{q1}^2\braket{q2}^2}\bigg(-\frac{[12]}{E_T^2}+\frac{2(Y_1-Y_2)}{\braket{q1}\braket{q2}}\,\frac{1}{E_T}\bigg),
\end{align}
an exact identity equivalent to \eqref{eq:GR-A3}. The double pole at $E_T=0$ comes from the edge operator acting on $1/E_T$, in agreement with the highest pole $1/E_T^2$ found in \cite{Gomez:2026sd} at three points. Its coefficient is minus the square of the coefficient of $1/E_T$ in the Yang--Mills correlator \eqref{eq:A2-ET}. Hence, on the branch where the angle brackets vanish at $E_T=0$, it is independent of $q$ and equal to $[12]^6/([20]^2[01]^2)$ up to an overall sign. This is the flat-space three-point amplitude of self-dual gravity with one negative-helicity graviton, which is the square of the Yang--Mills one. More generally, in the term of the split into single particles the $n-1$ edge operators of a tree can all act on $1/E_T$, which gives poles up to $1/E_T^{n}$. This agrees with the highest pole $1/E_T^3$ at four points implied by the agreement with \cite{Gomez:2026sd}. The flat-space amplitudes with $n\ge3$ positive-helicity gravitons vanish for generic momenta, and the comments made for Yang--Mills theory at the end of Section~\ref{sec:YM-correlator}, about their distributional support on the half-collinear locus, apply here as well \cite{Guevara:2026graviton}. Finally, as in Yang--Mills theory, because the boundary condition is imposed on the scalar $\phi$, the correlators depend on the reference spinor $q$.

\section{Discussion}\label{sec:Discussion}

\paragraph{Solvability in AdS$_4$.} The main lesson of this paper is that the perturbative solvability of the self-dual theories survives in AdS$_4$, and that it survives in a remarkably literal sense. In flat space, the Berends--Giele recursion for the currents with all external particles of positive helicity can be solved because of a cancellation: at each step of the recursion, the numerator produced by the vertex is proportional to the $\Box$ of the current, and it cancels the propagator that is attached. This is the content of the identity \eqref{YM-identity} in Yang--Mills theory and of its tree version \eqref{GR-identity} in gravity. In AdS$_4$ the propagator is different, momentum is not conserved in the radial direction, and each propagator produces, besides the flat-space terms, merged terms coming from the boundary. Nevertheless, the same identities, without any modification, are what makes the recursions solvable. The bulk integral reproduces exactly the factor $1/\Box$ of the flat-space propagator, which is cancelled by the vertex as in flat space, while the merged terms are multiplied by weights that are polynomial in the energies, divided by the merged energy. As a result, the currents of both theories are given in closed form, at all multiplicities and for any linear boundary condition on the scalar, by sums over the ways of grouping the particles into merged groups, with Parke--Taylor-type chains in Yang--Mills theory and spanning trees in gravity. The relative amplitudes of the merged groups are themselves given explicitly by sums over trees, describing the hierarchy of merging events.

For Yang--Mills theory this is perhaps not surprising, since the theory is conformally invariant, and in the holomorphic gauge its action is literally the flat-space one on a half-space. All the AdS physics then comes from the boundary. Self-dual gravity, on the other hand, is not conformally invariant, and its vertex depends explicitly on the radial coordinate. That its currents are nevertheless given by closed formulas, which differ from the flat-space ones only by the replacement of the square brackets on the edges of the spanning trees by edge operators, and by the appearance of merged groups, is in our view remarkable. It is made possible by the fact that the powers of the radial coordinate can be generated by commuting differential operators acting only on the kinematic data, which commute with the propagator and so do not interfere with the cancellation mechanism. We regard this as the perturbative manifestation of the integrability of self-dual gravity with a cosmological constant, expressed by Penrose's non-linear graviton construction \cite{Penrose}, just as the solvability of the flat-space recursions is the perturbative manifestation of the integrability of the flat-space self-dual theories. We comment on the relation to the twistor description of gravity with a cosmological constant below. It would also be interesting to understand the structures found here from the point of view of the double copy \cite{Lipstein:2023pih,Gomez:2026sd}: the Parke--Taylor-type chains of Yang--Mills theory are replaced in gravity by spanning trees, as in flat space, and the merging hierarchy is the same in the two theories, apart from colour ordering.

A natural continuation of this work concerns the Berends--Giele currents with negative-helicity particles, and the correlators with more than one of them. These are beyond the reach of the self-dual theories. The all-plus currents are the only Berends--Giele currents that the self-dual theory computes, and the correlators with a single negative-helicity particle obtained in this paper follow from them by attaching the $\psi$-leg. As soon as a negative-helicity particle is present in the current, the full theory is needed. In flat space, the current with all but one positive-helicity particles is computed in the full theory, written in the Chalmers--Siegel form \cite{Chalmers:1996rq} for Yang--Mills theory and in Pleba\'nski's chiral formulation \cite{Plebanski:1977zz} for gravity. One sets up the helicity states of the full theory and performs the computation there, and it simplifies drastically when the reference spinor of the positive-helicity states is chosen to be the momentum spinor of the negative-helicity particle. In this way the current gives the Parke--Taylor formula for the MHV amplitudes in Yang--Mills theory \cite{Berends:1987me}, and the MHV graviton amplitudes in gravity \cite{Hasuwannakit:2025gmv}. In AdS$_4$ the natural starting points are again the Chalmers--Siegel action for Yang--Mills theory, which is conformally invariant, and, for gravity, the chiral pure connection action of general relativity with a cosmological constant \cite{Krasnov:2011pp,Krasnov:2016emc}. The latter has the same structure as the action \eqref{SDGR-action-forms} considered here, but contains in addition terms of higher order in $\psi$. It is possible that, with the reference spinor chosen as in flat space, the current with all but one positive-helicity particles in AdS$_4$ can be computed in closed form with the techniques of this paper, the cancellation mechanism and the edge operator, as was done in flat space in \cite{Hasuwannakit:2025gmv}. We leave this to future work.

\paragraph{Relation to the twistor approach of Adamo and Mason.} The closest precursor of our gravitational formulas is the work of Adamo and Mason \cite{AdamoMason:2013}, who derived the MHV amplitude of Einstein gravity with a cosmological constant from a twistor action. Their computation is, in effect, a computation on a self-dual background: the MHV amplitude is obtained from a vertex with the two negative-helicity gravitons, evaluated on the fully non-linear self-dual space-time, which is constructed perturbatively by a diagrammatic expansion on the twistor lines. The positive-helicity part of their calculation is therefore the twistor counterpart of the all-plus current computed here, although it is not given in closed form there. The tree diagrams are summed with the matrix-tree theorem, and the result is a reduced determinant of a Hodges-type matrix, together with additional terms proportional to $\Lambda$ coming from the contact structure. The off-diagonal entries of this matrix, which in flat space are the square brackets $[ij]$ divided by angle brackets, become differential operators: the infinity twistor contracted with the derivatives with respect to the twistor coordinates of the wavefunctions of particles $i$ and $j$. This is the same phenomenon as in our formulas, where the square brackets on the edges of the spanning trees are replaced by the edge operators, which reduce to $[ij]$, up to the factor $-z$, on plane waves. There are, however, important differences. The operators of \cite{AdamoMason:2013} are second order, with one derivative acting on each of two wavefunctions, while our edge operators are first order in the unprimed spinors of the two particles and act at fixed boundary momentum. For momentum eigenstates the twistor operators act on the momentum-conserving delta function and produce its derivatives, as in their three-point example. By contrast, our edge operators do not change the boundary momentum, so that only the boundary delta function appears. They commute with the propagator, and the integral over the radial coordinate is done once and for all. The observables are also different. The amplitudes of \cite{AdamoMason:2013} are meta-observables, obtained by integrating over the whole of de Sitter space with twistor wavefunctions and without boundary conditions. Our correlators are boundary correlators in the Poincar\'e patch of EAdS$_4$, with plane waves of fixed boundary momentum and a general linear boundary condition, and the boundary is responsible for the merged terms, which have no analogue in the twistor formulas. Finally, \cite{AdamoMason:2013} treats the MHV amplitude with two negative-helicity gravitons, while we compute the all-plus currents and the correlators with a single negative-helicity graviton, and also the corresponding quantities in Yang--Mills theory. It would be very interesting to derive the edge operator directly from the twistor description, to understand the role of the Poincar\'e patch and of the boundary conditions there, and conversely to use the edge operator to obtain the MHV correlators in AdS$_4$ in momentum space.

\paragraph{Relation to the full theories.} The relation between these self-dual computations and the full Yang--Mills and Einstein theories in (A)dS$_4$ is more subtle than in flat space. In flat space, writing Yang--Mills theory in Chalmers--Siegel form \cite{Chalmers:1996rq} shows, by counting helicities, that the tree-level all-plus currents, and the tree-level amplitudes with at most one external gluon of negative helicity, are computed entirely by the self-dual theory. This underlies the MHV formalism \cite{CSW:2004,GorskyRosly:2005,Mansfield:2005}. In (A)dS$_4$ the same counting applies in the bulk, but the boundary conditions intervene. The standard holographic boundary condition, and the one appropriate to the Bunch--Davies wavefunction in de Sitter space, fixes the boundary value of the gauge field or of the metric. This Dirichlet condition cannot be expressed as a boundary condition on the scalar $\phi$ of the holomorphic gauge. Moreover, as emphasised recently by Adamo, Opreij, Skinner and Surubaru \cite{Adamo:2026mhv}, generic Dirichlet data admit no regular extension into the bulk that solves the self-dual equations, so Dirichlet Yang--Mills theory does not admit a perturbative expansion around its self-dual sector. Dirichlet, Neumann and mixed boundary conditions for (self-dual) Yang--Mills theory in AdS$_4$ have been analysed in detail in \cite{Skvortsov:2026dnm1,Skvortsov:2026dnm2,Heuveline:2026sdym}. As a result, the all-plus wavefunction coefficients of Dirichlet Yang--Mills theory are non-zero \cite{He:2026allplus,Nabavi:2026gluon}, whereas they vanish in the self-dual theory. Likewise, the coefficients with one external gluon of negative helicity contain exchanges of the opposite helicity that the self-dual theory cannot produce. Unlike in flat space, therefore, the self-dual computations of this paper do not compute a subsector of the Dirichlet correlators of the full theories. They are better viewed as exact results for the self-dual theories with boundary conditions adapted to them.

Several recent works nevertheless organise the full theory around its self-dual sector, and their structures are strikingly close to ours. With the non-linear boundary conditions of Adamo et al.\ \cite{Adamo:2026mhv}, described in Section~\ref{sec:YM-linear}, under which the self-dual sector becomes trivial, MHV correlators take a Parke--Taylor form at all multiplicities and are sewn together by MHV rules in AdS. Dirichlet correlators are then recovered through multi-particle boundary mergers and a boundary sewing vertex. In de Sitter space, He, Mei and Mo \cite{He:2026allplus} compared the physical Dirichlet problem with a formal self-dual reference solution. The difference of the two Green functions factorises, which gives a sewing representation of the all-plus Yang--Mills wavefunction at all multiplicities, and a proposal for gravity that includes a local gravitational Chern--Simons term. Huang, Kuo, Liu and Mei \cite{Huang:2026sde} expanded the Yang--Mills wavefunction around a generalised self-dual solution. They obtained closed expressions for the chiral contacts through a field redefinition that linearises the self-dual evolution, and a de Sitter counterpart of the CSW expansion. See also \cite{HeMeiMo:2026cuts,Nabavi:2026gluon} for other recent all-multiplicity constructions of de Sitter gluon wavefunctions, and \cite{MelvillePajer:2021,Goodhew:2021cut,Raju:2012flat} for the cutting rules and the flat-space limit that constrain them. Groups of external particles that behave as a single on-shell particle, analogous to our merged blocks, appear in all of these constructions. We hope that the explicit all-multiplicity structures found here, the merged-block expansion and in particular the commuting edge operator of self-dual gravity, will prove useful as building blocks for the full theories. A natural place to apply them is the gravitational analogue of the constructions of \cite{Adamo:2026mhv,Huang:2026sde}. There, as \cite{He:2026allplus} notes, the sewing relations for the all-plus sector do not close within it and require further input.

\paragraph{Dependence on the reference spinor.} Our correlators depend on the reference spinor $q$. In flat space $q$ is a gauge choice: the holomorphic gauges for different $q$ are related by gauge transformations, and the amplitudes do not depend on it. In EAdS$_4$ the gauge transformations that relate the holomorphic gauges for different $q$ do not vanish at the boundary, and the boundary condition that we impose on the scalar $\phi$ is not invariant under them. Different choices of $q$ therefore correspond to different boundary conditions on the gauge field, and the dependence of the correlators on $q$ reflects this, rather than a gauge artefact of the bulk computation. The dependence disappears in the flat-space limit, as it should: the residue of the three-point correlators at vanishing total energy is independent of $q$, in both theories. A formulation with correlators independent of $q$ would require boundary conditions imposed on gauge-invariant boundary data, such as the APS conditions on the boundary values of the gauge field and of $\psi$ discussed in Section~\ref{sec:YM-linear}, or the Dirichlet condition on the gauge field. As explained above, these do not reduce to local linear boundary conditions on $\phi$, and the corresponding correlators of the full theories contain, in addition, exchanges of the opposite helicity that the self-dual theory does not produce. Relating our correlators to these gauge-invariant boundary problems is an interesting open question.

\paragraph{Relation to single-minus amplitudes.} Our results also bear on a question in flat space. It has recently been shown that the tree-level single-minus amplitudes of Yang--Mills theory and gravity, usually said to vanish, are in fact non-zero distributions, supported on the half-collinear locus where all the angle brackets vanish, and given by remarkably simple piecewise-constant expressions \cite{Guevara:2026gluon,Guevara:2026graviton}. At three and four points, these amplitudes have been obtained from the total-energy limit of correlators of self-dual Yang--Mills theory in AdS$_4$ \cite{Heuveline:2026sdym}. Our correlators provide the natural setting in which to extend this link to all multiplicities. They are the AdS counterparts of the single-minus amplitudes. They are known in closed form for any number of particles in both theories, and they are perfectly regular functions of the kinematic data. We have seen in Sections~\ref{sec:YM-correlator} and \ref{sec:GR-correlator} that their total-energy limit reproduces the flat-space three-point amplitudes. At higher multiplicity the residue at vanishing total energy vanishes for generic momenta, as it should, but the limit is not uniform near the half-collinear locus. For the four-point Yang--Mills correlator, numerical evidence indicates that there the limits of vanishing total energy and of vanishing angle brackets do not commute. It also indicates that in a double-scaling limit the product of the total energy and the correlator has a finite, non-zero limit, which is independent of the boundary condition and of the reference spinor, as befits flat-space data. In this way the AdS correlators regularise the distributional flat-space amplitudes: the energy non-conservation in the radial direction plays the role of the $i\epsilon$ prescriptions in the Parke--Taylor factors that produce the distributional support in flat space.

These observations suggest a concrete programme. Our formulas should allow one to derive the single-minus amplitudes of both Yang--Mills theory and gravity at all multiplicities from a limit of AdS correlators, and to understand their structure, such as the sign functions and the chambers in the space of momenta, from the AdS point of view. Presumably these arise from the choices of the branches of the energies, once the boundary momenta are continued to real kinematics of Klein type. The edge operator, which in flat space reduces to the square brackets, should then give the gravitational amplitudes in a form directly parallel to the gauge-theory ones. Conversely, the single-minus amplitudes are the flat-space shadow of the self-dual scattering in AdS$_4$ that the non-linear boundary conditions of \cite{Adamo:2026mhv} are designed to remove, and the link may shed light on these constructions as well. We hope to return to these questions in a future publication.

\paragraph{Higher-spin self-dual theories.} Finally, the methods of this paper should extend to the higher-spin generalisations of the self-dual theories. Chiral higher-spin gravity, originally found in the light-cone gauge \cite{Ponomarev:2016lrm,Skvortsov:2018jea}, is a local theory of interacting massless higher-spin fields in four dimensions, the maximal one among the self-dual higher-spin theories, and it admits two contractions that are higher-spin extensions of self-dual Yang--Mills theory and self-dual gravity \cite{Ponomarev:2017nrr,Krasnov:2021nsq}. Covariant actions for these contractions were constructed in \cite{Krasnov:2021nsq}, see also \cite{Krasnov:2021cva} for the closely related flat self-dual gravity, and their twistor description was given in \cite{Herfray:2022prf}. Importantly, these theories exist not only in flat space but also in (anti-)de Sitter space \cite{Krasnov:2021nsq,Sharapov:2022awp,Sharapov:2022nps}. In the light-cone gauge they are again theories of scalar-like fields with cubic vertices, of the same type as those studied here, dressed by factors depending on the helicities. In flat space, the corresponding Berends--Giele currents have been computed, and the tree-level amplitudes analysed, in \cite{Ponomarev:2017nrr,Guarini:2026chiral,Serrani:2026sd}. The results of this paper strongly suggest that the Berends--Giele currents of the higher-spin self-dual theories in AdS$_4$ can also be computed in closed form: the cancellation of the final propagator rests on the same flat-space identities, and the explicit dependence of the vertices on the radial coordinate should again be generated by edge operators that commute with the propagator. It would be interesting to carry this out, and to compare the resulting correlators with the holographic expectations for chiral higher-spin gravity \cite{Sharapov:2022nps}. We leave this for future work.

\acknowledgments
We are grateful to Arthur Lipstein and the members of the Durham group for several useful video call conversations, which helped us to understand their results. KK was partially supported by the Science and Technology Facilities Council, through grant ST/C004235/1. CH is supported by the Royal Thai Government Scholarship. The AI system Claude (Anthropic) was used in writing up the paper and in simplifying the proofs. The numerical checks cited in the main text were carried out by Claude and have not been independently verified by the authors.

\end{document}